\documentclass[11pt]{article}
\usepackage{hyperref}
\pdfoutput=1
\usepackage[utf8]{inputenc}
\usepackage{cite}
\usepackage{epigraph}
\usepackage{verbatim}
\usepackage[dvipsnames]{xcolor}
\usepackage{amsmath,amssymb,amsbsy,amstext,amsthm,simplewick,amsfonts,mathrsfs}
\usepackage{graphicx}
\usepackage{wrapfig}
\usepackage{upgreek}
\usepackage{cancel}
\usepackage{bm} 
\usepackage{framed}
\usepackage{bbm}
\usepackage{textcomp}
\usepackage{tikz}
\usepackage{pifont}
\usetikzlibrary{matrix,shapes,fit,tikzmark,calc}
\usepackage{tikzlines}
\usepackage{tkz-euclide}
\usepackage{tikz-cd}
\usepackage[labelfont=bf]{caption}
\usepackage{adjustbox}
\usepackage{makecell}
\usepackage{bbold}
\usepackage{tcolorbox}
\usepackage{physics}
\usepackage{wrapfig}
\usepackage{empheq}
\usepackage[normalem]{ulem}
\usepackage{enumitem}
\usepackage{braket} 
\usepackage{array}
\usepackage{dsfont}
\usepackage{ulem}
\usetikzlibrary {decorations.markings,fpu}
\usepackage{enumitem}
\usepackage{slashed}
\usepackage{titlesec}
\titleformat{\section}{\normalfont\fontsize{12}{16}\bfseries}{\thesection}{1em}{}
\numberwithin{equation}{section}

\def\be{\begin{equation}}
\def\ee{\end{equation}}

\def\d{\delta}

\def\ba{\begin{eqnarray}}
\def\ea{\end{eqnarray}}

\def\n{\nu}

\def\ie{{\it i.e.\,}}
\def\eg{{\it e.g.\,}}

\usepackage{caption}
\usepackage{subcaption}

\definecolor{blue3}{RGB}{31,119,180}
\definecolor{red3}{RGB}{214,39,40}
\definecolor{orange3}{RGB}{255,127,14}
\definecolor{green3}{RGB}{44,160,44}
\definecolor{mmaGrey}{RGB}{127, 127, 127}
\definecolor{mmaBlue}{RGB}{93, 129, 180}
\definecolor{mmaYellow}{RGB}{224, 155, 36}
\definecolor{figure-purple}{RGB}{203,194,244}
\definecolor{figure-green}{RGB}{47,199,190}

\newmuskip\pFqmuskip
\def\pFqcomma{\mathchar"002C\mskip\pFqmuskip}
\newcommand*\pFq[6][8]{%
	\begingroup 
	\pFqmuskip=#1mu\relax
	\mathcode`\,=\string"8000
	\begingroup\lccode`\~=`\,
	\lowercase{\endgroup\let~}\pFqcomma
	{}_{#2}{\rm{F}}_{#3}{\left[\genfrac..{0pt}{}{#4}{#5};#6\right]}%
	\endgroup
}

\newcommand*\pregFq[6][8]{%
	\begingroup 
	\pFqmuskip=#1mu\relax
	\mathcode`\,=\string"8000
	\begingroup\lccode`\~=`\,
	\lowercase{\endgroup\let~}\pFqcomma
	{}_{#2}\tilde{{\rm{F}}}_{#3}{\left[\genfrac..{0pt}{}{#4}{#5};#6\right]}%
	\endgroup
}

\usepackage{colortbl}
\definecolor{lightgreen}{cmyk}{0.2, 0, 0.2, 0.2}
\definecolor{lightgray}{cmyk}{0.1,0.2,0,0.1}
\definecolor{lightgray2}{cmyk}{0.1,0.1,0,0.1}
\definecolor{pygreen}{RGB}{30, 100, 64}

\definecolor{myblue}{RGB}{0, 100, 200}

\usepackage{hyperref}
\hypersetup{colorlinks=true,linkcolor=blue3,linktocpage=true,citecolor=red3,urlcolor=green3,pdfencoding=auto}

\makeatletter
\newlength{\apb@width}
\newcommand{\autoparbox}[2][c]{\settowidth{\apb@width}{#2}\parbox[#1]{\apb@width}{#2}}

\makeatother


\def\d{{\rm d}}
\def\eu{{\rm e}}
\def\iu{{\rm i}}

\def\n{{\bm n}}

\def\Tr{{\rm Tr}}

\def\nn{\nonumber}
\def\eps{\boldsymbol\epsilon}

\def\beq{\begin{equation}}
\def\eeq{\end{equation}}

\def\bgm{\begin{matrix}}
\def\edm{\end{matrix}}

\newmdenv[backgroundcolor=gray!10,%
skipabove=5pt,%
skipbelow=5pt,%
leftmargin=2pt,%
rightmargin=2pt,%
innertopmargin=-6pt,%
innerbottommargin=5pt,%
innerleftmargin=5pt,%
innerrightmargin=5pt,%
splittopskip=0pt,%
splitbottomskip=0pt,%
linewidth=0pt,%
nobreak=true]%
{keyeqn}

\graphicspath{{paper/Fig/}}

\allowdisplaybreaks[1]
\begin{document}

\begin{titlepage}
\setcounter{page}{1} \baselineskip=15.5pt

\thispagestyle{empty}

\renewcommand*{\thefootnote}{\fnsymbol{footnote}}

\begin{center}
{\fontsize
{15}{15} \bf EFTs in de Sitter: \\ Limits on Locality and a Path towards Positivity}\\ 
\end{center}

\vskip 18pt
\begin{center}
\noindent
{\fontsize{12}{18}\selectfont 
Mariana Carrillo Gonzalez$^{a,b}$, Claudia de Rham$^{a}$,\\ Sadra Jazayeri$^{c,a}$
and Andrew J.~Tolley$^{a}$
}
\end{center}

\begin{center}
\vskip 12pt
\textit{$^{a}$Abdus Salam Centre for Theoretical Physics, Imperial College, London, SW7 2AZ, UK}
\\ [5pt]
\textit{$^{b}$ School of Physics \& Astronomy, University of Southampton,
Highfield, Southampton, SO17 1BJ, UK}\\ [5pt]
\textit{$^{c}$ Higgs Centre for Theoretical Physics, School of Physics and Astronomy,
The University of Edinburgh, Edinburgh EH9 3FD, Scotland, UK}
\end{center}

\vskip 20pt

	
\noindent\rule{\textwidth}{0.4pt}
\noindent \textbf{Abstract:}
The physical requirements of unitarity and causality place powerful constraints on the space of consistent quantum effective field theories (EFTs). 
The direct extension of one such class of constraints, positivity bounds, from Minkowski to de Sitter space is challenged by the different notions of decoupling and locality that arise due to the time dependence of the de Sitter background carried by $H$. For instance, integrating out heavy physics at mass scale $\Lambda$ generates effects in the effective action that are non-perturbative in $H/\Lambda$, with no analogue in Minkowski space. These effects are particularly transparent in the computation of loops via the heat-kernel representation, where the semiclassical expansion receives contributions from multiple worldline saddles and naturally acquires a trans-series structure. The issue for positivity arguments is that even in the presence of a large microscopic mass gap $\Lambda$, the analytic structure of de Sitter correlation functions contains non-perturbative branch-cut contributions at scales of order $H$, leading to a restricted notion of locality.   
Despite this, the usual rules of EFT can be understood to apply order by order, but with a limitation. For $\Lambda\gg H$, the non-perturbative effects are exponentially suppressed, and local EFT observables provide controlled approximations provided the derivative expansion is truncated at order $N_*\lesssim \pi \Lambda/( 2 H \ln (2 \Lambda/(d H)))$, in $(d+1)$ dimensions. Beyond this order, the derivative expansion of the EFT is no longer an expansion in $1/\Lambda$ but becomes an expansion in $1/H$, which is of limited use. This places a fundamental limit on the attainable accuracy of a local EFT in de Sitter that is absent in Minkowski space. We illustrate these features through computations of scalar and vector two-point functions, emphasizing spectral and heat-kernel methods. Finally, accounting for these results, we propose an extension of EFT power counting to de Sitter, or the Euclidean sphere.

\end{titlepage}

\setcounter{tocdepth}{2}
{
\tableofcontents
}

\renewcommand*{\thefootnote}{\arabic{footnote}}
\setcounter{footnote}{0}

\newpage
\section{Introduction}

The proper use of quantum effective field theories (EFTs) typically relies on the decoupling that occurs between high and low energy modes in a local quantum field theory. At energy scales parametrically smaller than some cutoff $\Lambda$, the low-energy physics should be largely insensitive to physics that enters at energy scales at or above that cutoff. More precisely, the effect of high-energy physics can be encoded in a tower of local operators suppressed by increasing powers of the cutoff scale $\Lambda$. In this sense, any EFT is a perturbative expansion in $1/\Lambda$, and part of that expansion is a derivative expansion in $\nabla/\Lambda$ which controls locality within the EFT.

These EFT expansions are {\it asymptotic}, and the absence of convergence is not an uncommon phenomenon. In quantum field theory, it is familiar that expansions in coupling constants are frequently asymptotic and not necessarily convergent. The most famous example is QED, where at any fixed order, the perturbative expansion becomes more and more precise as the coupling constant takes smaller values. However at any fixed (small but non-zero) value of the coupling constant, the infinite perturbative expansion does not necessarily converge. Indeed, for QED, its asymptotic behaviour \cite{Dyson:1952tj,Itzykson:1977mf} has been observed directly in the factorial growth of perturbative observables \cite{Lautrup:1977hs,Balian:1977mk}. Additionally, another such asymptotic behaviour arises when integrating out massive charged particles in QED, yielding the Euler-Heisenberg action. The EFT is an expansion in $ F/m^{2}$ and in derivatives $\nabla/m$, where $F$ is the Faraday tensor and $m$ is the mass of the heavy charged particle. It is known that the coefficients in these expansions grow factorially at high orders \cite{Dunne:2004nc,Dunne:1999uy}. In particular, for a constant electric background, this can be directly associated with the non-perturbative Schwinger effect \cite{Schwinger:1951nm}. In other words, the inverse-mass expansion is asymptotic. More generally, for a broad range of field theories, it has been shown that the large-mass expansion of the one-loop effective action is an asymptotic expansion \cite{Vassilevich:2003xt}.

In contrast, scattering amplitudes are famously analytic functions of complex momenta, modulo physical poles and branch cuts, and as such admit convergent expansions in suitable windows of analyticity. This means that the EFT expansion at the level of scattering amplitudes is generically \textit{not} asymptotic; it is convergent in a finite domain. The latter result is used extensively in the development of S-matrix positivity bounds since unitarity constraints on the amplitude expansion coefficients can be used directly to infer constraints on the Wilsonian EFT that leads to them. 

Quantum field theory on a time-dependent curved spacetime exhibits features similar to QFT in background electromagnetic fields, most notably particle creation. Indeed, it is well known that the Schwinger effect can be understood in a way which is closely analogous to the creation of cosmological particles \cite{Garriga:1994bm,Martin:2007bw}. Just as the effective action obtained by integrating out physics at mass scale $\Lambda$ can contain effects non-perturbative in $F/\Lambda^2$, in a cosmological spacetime we  expect analogous contributions that are non-perturbative in $H^2/\Lambda^2$.  A particularly nice way to see the emergence of such effects is by performing computations on the Euclidean sphere and analytically continuing back to de Sitter (dS). In a semi-classical or worldline representation, the propagators on the sphere exhibit saddle-point contributions from configurations that wind the sphere, leading to explicit non-perturbative effects. 
\begin{figure}
    \centering
    \includegraphics[width=0.5\linewidth]{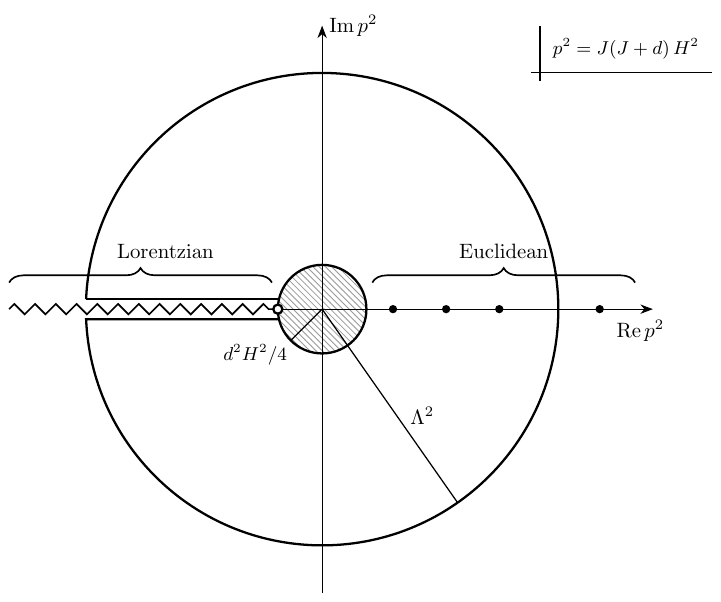}
    \caption{Illustration of the analytic structure of the pole subtracted scalar partial wave coefficients $[G_\phi]_J$ as a function of the squared-momentum $p^2=J(J+d)H^2$. Physical configurations on the sphere correspond to the discrete points $J\in \mathbb{Z}$ (note that these are not poles). The Lorentzian two-point functions in Kontorovich–Lebedev Fourier space, on the other hand, require the analytic continuation of the partial wave to the immediate vicinity of its branch cut \cite{Belrhali:2026rkn}, see Eq.~\eqref{eq:Jtonu}. Both kinematics fall outside the EFT's convergence regime (the small disk at the centre).}
    \label{fig:p2complexplane}
\end{figure}

In dS, there is no direct analogue of the conventional flat-space $S$-matrix on which standard EFT constraints can be applied, although the work of \cite{Melville:2023kgd} offers a promising way forward. We do however have correlation functions whose analyticity can be discussed in various choices of variables and bases. The question then arises: when correlation functions are computed as an expansion within the EFT, is that expansion asymptotic and potentially divergent, as in the case of the Euler-Heisenberg, or is it convergent as in the case of scattering amplitudes? 

It has been noted that even at tree-level, momentum-space correlation functions on the future boundary of dS only admit asymptotic expansions in $H/\Lambda$. This is evident in the factorial growth of EFT contact graphs with the number of derivatives at their vertices \cite{DuasoPueyo:2025lmq, Li:2026xhw, Dorigoni:2026mbh}. 
Moreover, the derivation of positivity bounds on EFTs often requires invoking observables that interpolate between the UV and IR by the variations of their external kinematics. However, sending spatial momenta in boundary correlators to zero reveals no interesting low-energy limit due to their invariance under dilatation. The absence of these features, namely the EFT convergence and a notion of low-energy limit, suggests that momentum space boundary correlators may not be the most natural observables in dS, particularly when it comes to making contact with positivity bounds. 

Alternatively, one may hope 
to find convergent EFT expansions for correlation functions in the \textit{bulk} of spacetime, at least once expressed in terms of appropriate bases of functions. In this work, we consider the
EFT expansion of correlation functions on the $S_{d+1}$ sphere  (the Euclidean version of $\text{dS}_{d+1}$) in angular momentum space.  To begin with we consider the \textit{two-point function} of local operators on the sphere such as $\langle \phi(x)\phi(y)\rangle$ and their expansion into spherical harmonics characterised by a set of \textit{partial wave} coefficients. These coefficients will be denoted for the scalar $\phi$ by $[G_\phi]_J$, where $J\in \mathbb{Z}_{\ge 0}$ is the total angular momentum, cf. Eq.~\eqref{partialwavescalar}. For similar considerations of Lorentzian two-point functions, see recent work by Melville and Lee \cite{Lee:2025kgs}.  We will then be able to argue how our considerations can be naturally extended to higher $n$-point functions by analysing examples which involve the exact same asymptotic features as those we find for the two-point function. 

 As with local operators in QFTs in Minkowski, the analytic structure of the two-point function is entirely fixed in dS by its Källén–Lehmann spectral decomposition. This representation and the analytic properties of the dS correlator have been studied in earlier works \cite{Bros:1990cu,bros1993,Bros:1994dn,Bros:1995js,Bros:1998ik}, and have received renewed attention in recent years \cite{Loparco:2023rug, SalehiVaziri:2024joi, Penedones:2023uqc, Hogervorst:2021uvp, Chakraborty:2025mhh}.  Using this decomposition, we will see that, in angular momentum space, the EFT can be organised as a series expansion in powers of the eigenvalue of the Laplacian operator,
\begin{equation*}
    p^2=J(J+d)H^2\,,
\end{equation*}
where $d$ denotes the number of spatial dimensions. While for physical configurations, the squared momentum $p^2=p_J^2$ takes only discrete values, the two-point function can be analytically continued to the complex plane of $p^2$, where it can be treated as a continuous variable; see Figure~\ref{fig:p2complexplane}.

Using this continuation and after subtracting the low-energy pole associated with the single-particle state\footnote{For convenience, we assume that this state belongs to the complementary series in dS, with the squared mass $m_\phi^2<d^2 H^2/4$.} $\phi$, the partial wave coefficients $[G_\phi]_J$ admit a convergent expansion at small $p^2$, but {\bf with a regime of convergence set by $H^2$  and not by $\Lambda^2$}, in sharp contrast with the situation in Minkowski. This occurs precisely because of the presence of non-perturbative effects in $H/\Lambda$ due to particle production. More specifically, particle production induces a branch cut in the $p^2-$plane that emanates from $p^2=-d^2 H^2/4$ and extends to $-\infty$. This differs critically from the situation in Minkowski, where the branch point in the dispersion relation for the effective action propagator sits at $p^2=-\Lambda^2$.
In both cases, the discontinuity over the branch cut is proportional to the decay rate of $\phi$ into 
UV degrees of freedom, such as pairs of heavy particles with masses of order $m_\text{UV}\sim \Lambda\gg m_\phi$ in a gapped UV completion. The difference between the branch-point locations in the two cases is explained by energy conservation in Minkowski and lack thereof in dS. Below the particle production threshold ($|p^2|<4m_\text{UV}^2$) the decay of $\phi$ into UV modes is forbidden in Minkowski, whereas it is allowed in dS---as long as $|p|^2>d^2 H^2/4$---albeit at an exponentially suppressed rate \cite{Bros:2010rku,Jatkar:2011ju}. 

The offset of the particle-production branch point from the origin in dS leaves us with a non-vanishing analytic disk near $p^2=0$ of radius $d^2 H^2/4$.  The convergent series expansion of the subtracted two-point function\footnote{It is more precisely the Taylor expansion of the 1PI effective action that linearly maps onto the EFT's Wilson coefficients; we will discuss this point in Section \ref{section:1PIEFT}.} around $p^2=0$, over this disc, maps onto the derivative expansion of the effective field theory of $\phi$, which takes the following form 
\begin{align}
\label{eq:introSeff}
      S_\text{EFT}=\int \mathrm{d}^{d+1}x\,\sqrt{g(x)}\left(-\dfrac{1}{2}\phi\,\Box \phi+\dfrac{1}{2}m_\phi^2\phi^2-\dfrac{1}{2}\sum_{n=0}^{\infty}c_n\,\phi\,\Box^n \phi\right)\,,
\end{align}
thereby giving a precise meaning to each Wilson coefficient $c_n$. 
Having this rigorous definition, we will apply the Källén–Lehmann representation of the low-energy field $\phi$ to derive a set of UV/IR sum rules for the Wilson coefficients and, in turn, a set of positivity bounds \cite{AndrewTalk3, Lee:2025kgs}. 

Despite its existence, the EFT's regime of convergence for the two-point function is quite small. In particular, in $d=3$, (\ie in four-dimensional dS), it does not even reach the first nontrivial low-energy mode ($J=1$) on the sphere! Indeed, the same convergence issue arises for the Lorentzian two-point function 
expressed in \textit{Kontorovich–Lebedev Fourier} (KLF) space \cite{Belrhali:2026rkn,Belrhali:2026ktb, Lee:2025kgs,Werth:2024mjg}. The latter is the natural momentum space in dS and allows us to perform a frequency expansion of the two-point function parametrised in terms of the Casimir's eigenvalues, $\nu^2+d^2/4$ (with $\nu\in \mathbb{R}$). 
The low-energy limit in this frequency expansion corresponds to $\nu^2\ll \Lambda^2/H^2$ \cite{Lee:2025kgs}. 
As will be shown in Section \ref{sec:Euclidean-to-Lorentzian-Casimir}, the KLF transformation of the Lorentzian two-point function can be read off from the partial wave coefficient on the sphere via analytic continuation; see Eq.~\ref{eq:Jtonu} and also previous work \cite{Hogervorst:2021uvp}. However, 
the real frequency range $\nu^2\in \mathbb{R}^+$, corresponding to real Lorentzian configurations, precisely lands on the branch cut of the partial wave coefficient, $p^2\in (-\infty,-d^2 H^2/4)$. 
Therefore, we can access the low-energy limit of Lorentzian correlations only by analytically continuing the partial waves beyond the regime of convergence of the corresponding EFT.

It is also worth emphasizing that even prior to performing any perturbative calculations in dS, just setting up the initial conditions (for instance when matching onto the Bunch-Davies vacuum) already requires the EFT to be valid across a range of subhorizon scales (\ie \mbox{$H^2\ll p^2\lesssim\Lambda^2$} in the two-point case). So, at face value, we may question the consistency of such calculations, given that even the simplest EFTs exhibit divergent expansions in dS, just around the Hubble radius. 

We will find that the resolution to the above issue is relatively simple. That is, as long as $\Lambda\gg H$, one can apply the EFT even \textit{outside} its formal region of convergence, still within the larger disk of radius $\Lambda^2$, provided that the EFT's derivative expansion is \textit{truncated} below an estimated crossover order $N_*$. The reason for this truncation is that the non-perturbative effects, although small, ultimately come to dominate the derivative expansion \eqref{eq:introSeff} at order
\begin{equation}
\label{bound1}
n=N_*\lesssim\frac{\pi \Lambda}{ 2H \ln (2 \Lambda/(d H))} \, .
\end{equation}
This is the order at which perturbative and non-perturbative effects compete, and is similarly the same qualitative order as the optimal order $N_{\rm opt} \sim \pi \Lambda/H$ of the asymptotic expansion for a trans-series determined parametrically by $e^{-\pi \Lambda/H}$. So by truncating the EFT expansion at an order $N_\text{max}$ below $N_*$, one can still make accurate predictions up to relative errors of order $(|p|^2/\Lambda^2)^{N_\text{max}}$, even for kinematics outside the strict radius of convergence.  

The perspective taken here is that {\bf \eqref{bound1} represents a fundamental bound on the applicability and predictability of an EFT both in Lorentzian dS and on the Euclidean Sphere}. It is a bound directly tied to \textit{locality}, since at higher orders we cannot meaningfully talk about the derivative expansion at scales shorter than $H^{-1}$. It is also reasonable to assume that qualitatively similar bounds apply to more general cosmological setups beyond dS, and more generically to any situation that exhibits finite temperature effects or particle production, including in black hole setups. As a benchmark example, we can consider the EFT of single-field inflation (à la Weinberg \cite{Weinberg:2008hq}) with cutoff $\Lambda$. In this EFT, $\Lambda$ must be greater than the slow-roll scale $\dot{\phi}^{1/2}$ ($\sim 58.0 H$, by the observed amplitude of scalar fluctuations). Even at the minimum value allowed for the cutoff  in this EFT, the above bound still permits the inclusion of higher-derivative terms up to $N_*\lesssim 25$. 

The rest of the paper is organised as follows. Section \ref{section:qftdSS} begins with a review of the Källén–\allowbreak Lehmann spectral representation for QFTs in dS, which determines the general form of two-point functions. 
Using this representation, we will derive dispersion relations in angular momentum space for the Euclidean partial-wave two-point functions of scalars and vectors living on the sphere. Via an appropriate analytic continuation, we connect these Euclidean partial waves to the Lorentzian two-point functions in Kontorovich–Lebedev Fourier space. Building on these results, in Section \ref{sec:WilsonEFT}, we scrutinise the notion of Wilsonian effective field theories in dS, providing a sharp definition of Wilson coefficients in EFTs such as \eqref{eq:introSeff} and the reasoning behind the upper bound \eqref{bound1}. These considerations will be illuminated by studying a one-loop UV completion of the scalar EFT obtained by integrating in a heavy scalar of mass $M\gg m_\phi$. In this example, drawing on the explicit one-loop calculations by Marolf and Morrison \cite{Marolf:2010zp}, we analytically compute the Wilson coefficients up to $c_4$. We further show that the same power counting that leads to Eq.~\eqref{bound1} for the two-point function
arises in a four-point example at one-loop and two-loops and argue that it  persists at higher loop orders. In Section \ref{sec:bounds}, leveraging the dispersion relations for the partial waves, we derive a set of sum rules and two-sided positivity bounds on the Wilson coefficients in sample quadratic scalar and vector EFTs. 
As a complementary approach to the spectral methods used in the previous section, 
Section \ref{sec:heat_kernel} employs the standard one-loop heat kernel techniques in order to derive Wilson coefficients in the low-energy limit of specific one-loop UV completions for neutral scalars as well as massive vector fields. In particular, by applying these techniques to dS in a large mass expansion, we will analyse a one-loop scalar example up to $(\nabla/M_\sigma)^8$ corrections, where $M_\sigma$ is the mass of the heavy particle that is integrated out, and also a one-loop scalar QED example up to $(\nabla/M_\sigma)^6$ corrections. For the scalar case, we find excellent agreement between the Wilson coefficients extracted from the heat kernel expansion and the exact one-loop result from \cite{Marolf:2010zp}. This highlights that treating the dS EFT as an asymptotic expansion in $\Lambda=2M_\sigma$ is an accurate description when $\Lambda\gg H$.  Using the heat kernel method, we also comment briefly on how non-perturbative corrections arise from subleading saddles in a worldline action. 
Finally, several technical details are deferred to the appendices \ref{ap:spherical_harmonics}, \ref{ap:wilson_coef}, \ref{ap:quadratic-heat-kernel-recursion} and \ref{sec:reordering}.\\

\noindent \textbf{Conventions}. 
Within the embedding picture, de Sitter $\text{dS}_{d+1}$ and the sphere $S_{d+1}$ are defined by the following hypersurfaces: 
\begin{align}
    \sum_{A,B=0}^{d+1}\eta_{AB} X^A\,X^B=\dfrac{1}{H^2}\qquad {\rm and}\qquad
    \sum_{A,B=0}^{d+1}\delta_{AB} X^A\,X^B=\dfrac{1}{H^2}\,,
\end{align}
where $\eta_{AB}=(-1,+1,\dots, +1)$ is the Minkowski metric and $H^{-1}$ is the Hubble radius. $X^A(x^\mu)$ represent a $(d+1)$-dimensional parametrization of the sphere (de Sitter) using the coordinates $x^\mu$ where $\mu=0,\dots d$. We sometimes use $X$ and $x$ interchangeably to refer to a point in either space.  

Associated with any two points $(X,Y)$, a natural geometric distance, invariant under the isometries of the corresponding spacetime, can be defined in terms of  
\begin{align}
    \xi=H^2\,\eta_{AB}\,X^A Y^B\,, \label{eq:ds_inv_dist}
\end{align}
in dS and 
\begin{align}
    \xi=H^2\,\delta_{AB}\,X^A Y^B\,,
\end{align}
on the sphere. On $S_{d+1}$ we have $\xi\in [-1,+1]$, whereas in $\text{dS}_{d+1}$, $\xi>1$ ($\xi<1$) for timelike (spacelike) separations. Occasionally, we consider the flat slicing of dS space, which will be furnished by the Poincaré coordinates, 
\begin{align}
    \d s^2=\dfrac{1}{\eta^2\,H^2}(-\d\eta^2+\d\bm{x}^2)\,\qquad (-\infty\leq \eta<0)\,,
\end{align}
and is mapped onto the Euclidean AdS geometry by sending $\eta\to iz$. We will refer to the momentum conjugate to $\bm{x}$ as $\bm{k}$. The two-point function of a free scalar and vector in dS (or sphere) will be denoted by $G(X,Y)$ and $G^{\mu\nu}(X,Y)$, respectively, whereas for  general interacting operators these will be denoted by $G_\phi(X,Y)$ and $G^{\mu\nu}_A(X,Y)$.

We denote products of Euler Gamma factors and their inverses by the shorthand notation
\begin{align}
    \Gamma\left[\bgm \alpha_1,\dots,\alpha_p\\
        \beta_1,\dots,\beta_q \edm\right]\equiv \dfrac{\Gamma(\alpha_1)\dots \Gamma(\alpha_p)}{\Gamma(\beta_1)\dots \Gamma(\beta_q)}\,,
\end{align}
and finally,
\begin{align}
    {}_m \tilde{F}_n\left[\bgm \lbrace a_i\rbrace\\
       \lbrace b_i\rbrace\edm;z\right]=\dfrac{1}{\prod_{i=1}^n \Gamma(b_i)}\,\, {}_m F_n\left[\bgm \lbrace a_i\rbrace\\
       \lbrace b_i\rbrace\edm;z\right]\,,
\end{align}
denotes the regularised hypergeometric function. 

\section{QFT in de Sitter and on the Sphere}
\label{section:qftdSS}
In this section, we consider 
the analytic continuation of correlation functions in 
quantum field theories in de Sitter space $\text{dS}_{d+1}$ to the sphere $S_{d+1}$. 
In particular, focusing on fundamental scalar and vector fields,  we will use the Källén–Lehmann (KL) spectral decomposition to explore the analytic structure of two-point functions in angular momentum space.
A set of dispersion relations for the partial wave coefficients follows from these analytic structures (see also \cite{Loparco:2025azm}). These dispersion relations will become the cornerstones of our discussions on EFTs in dS or on the Sphere and positivity bounds.

\subsection{The Källén–Lehmann decomposition}
\label{section:KLdecomposition}
On maximally symmetric spaces such as dS, the basic principles of unitarity, locality, and symmetries dictate the general form of the two-point function of local operators. Also known as the \textit{Källén–Lehmann spectral representation}, this general form can be constructed from the knowledge of the underlying Hilbert space, which must be furnished by the unitary irreducible representations (irreps) of the spacetime symmetry group, \eg $\text{SO}(d+1,1)$ for $\text{dS}_{d+1}$. The classification of de Sitter irreps is an old and rich subject; we refer the reader to \cite{Hinterbichler:2026xqf,Sun:2021thf} for modern reviews. 

Once identified, a complete set of states in this Hilbert space can be used to resolve the identity operator, \cite{Hogervorst:2021uvp,Loparco:2023rug} \ie 

\begin{align}
    \mathbb{1}=|0\rangle\langle0|+\int_{d/2-i\infty}^{d/2+i\infty} \dfrac{\mathrm{d}\Delta}{2\pi i\,N_l(\Delta)}\sum_{\alpha, l}\int \mathrm{d}^d\bm{x}\,|\Delta,\bm{x};\alpha\rangle_{i_1\dots i_l} \langle\Delta,\bm{x};\alpha|^{i_1\dots i_l}+\dots
\end{align}
where $|0\rangle$ is the Bunch-Davies vacuum state, $|\Delta,\bm{x};\alpha\rangle_{i_1\dots i_l}$ labels states in the principal series ${\cal P}_{\Delta,l}$ with the scaling dimension $\Delta$ and spin $l$ (with other possible quantum numbers collectively denoted by $\alpha$ and the spatial indices by $\lbrace i_{1,\dots,l}=1,2,\dots d\rbrace$), $N_l(\Delta)$ is a positive normalisation constant and, finally, ellipses stand for other irreps in dS. 

Injecting the above resolution into the Wightman two-point functions, \eg $\langle \phi \phi\rangle$, $\langle A^\mu\, A^\nu\rangle$, etc, and leveraging the $SO(d+1,1)$ invariance to fix the kinematic structure of the form factors such as $\langle 0|\phi|\Delta,\bm{x}\rangle$ and $\langle 0|A^\mu|\Delta,\bm{x}\rangle_{i}$, one arrives at the desired spectral decomposition for each two-point function. See \cite{Hogervorst:2021uvp,Loparco:2023rug} for the detailed derivation.

For concreteness, in this work we focus on scalar and vector local operators, which represent the EFT light degrees of freedom. The KL spectral representation for the scalar two-point function takes the following form\footnote{Here, we have defined the scalar operator such that $\langle \phi(x)\rangle$ vanishes, which can always be done by shifting the operator accordingly.}\cite{Hogervorst:2021uvp}:
\begin{align}
\langle 0|\,\phi(X)\,\phi(Y)|0\rangle &=Z_\phi\,G(X,Y;m_\phi^2)+\int_{{\cal P}_{\Delta,l=0}}\mathrm{d}m^2\,\rho_S(m^2)\,G(X,Y;m^2)\,,
\label{eq:scalar_KL}
\end{align}
where $X$ and $Y$ are dS embedding coordinates, used throughout the paper interchangeably with dS (or sphere) coordinates represented by lowercase letters $x$ and $y$. Other symbols on the RHS above are defined as follows: $G(X,Y;m^2)$ stands for the Wightman propagator of a free scalar with mass $m$.
The first term corresponds to a single one-particle state in the complementary series with mass $m_\phi\leq d\,H/2$. The $Z_\phi$ factor is the wavefunction normalisation of $\phi$ and must be positive by unitarity. 
The second term goes over states in the scalar principal series: 
\begin{align}
    {\cal P}_{\Delta,l=0}:\qquad m^2\geq \dfrac{d^2 H^2}{4}\,\qquad \text{and}\qquad \Delta=\dfrac{d}{2}+i\left(\dfrac{m^2}{H^2}-\dfrac{d^2}{4}\right)^\frac{1}{2}\,.
\end{align}
Finally, $\rho_S$ is a \textit{spectral density} which  must be non-negative due to unitarity, as with $Z_\phi$. 

We assume that no other irreps, including other complementary series states, appear in the spectrum of $\langle\phi\phi\rangle$, by definition of our setup.
Moreover, in writing \eqref{eq:scalar_KL}, we have implicitly assumed that the spectral integral $\int \mathrm{d}m^2$ converges, or equivalently that the decomposition needs no \textit{subtractions}. Indeed, the convergence of the spectral integral is guaranteed for spectral densities which exhibit power-law fall-offs in the UV, i.e. $\lim_{m\to \infty}\rho_S\propto m^{-2\alpha}$ (with $\alpha>0$). When this fall-off condition is not met, the right-hand side of \eqref{eq:scalar_KL} must be supplemented with a sufficient number of subtractions. 

Similarly, the spectral decomposition of our vector field reads
\begin{align}
\label{eq:vector2ptKL}
    \langle 0|\,A^\mu(X)\,A^\nu(Y)|0\rangle &=Z_A\,G^{\mu\nu}(X,Y;m_A^2)+\int_{{\cal P}_{\Delta,l=1}} \mathrm{d}m^2\,\rho_T(m^2)\,G^{\mu\nu}(X,Y;m^2)\\ \nn
    &+\int_{{\cal P}_{\Delta,l=0}} \mathrm{d}m^2\,\rho_L(m^2)\,\partial_X^\mu\,\partial_Y^\nu G(X,Y;m^2)\,,
\end{align}
where $\mu$ and $\nu$ are $d+1$ dimensional spacetime indices in $dS_{\text{d+1}}$ (not to be confused with embedding space indices), and $G^{\mu\nu}(X,Y;m^2)$ corresponds to the Wightman two-point function of a free \textit{Proca field} (of mass $m$) and is hence transverse, 
\begin{align}
    \nabla^X_\mu\,G^{\mu\nu}(X,Y)=0\,,
\end{align}
where $\nabla^X_\mu$ denotes the covariant derivative with respect to the first spacetime coordinate $X$. 

As a technical aside, note that the transversality condition does not hold for the time-ordered analogue of $G^{\mu\nu}$, nor for its Euclidean counterpart on the sphere. 
The propagator in the first term in \eqref{eq:vector2ptKL} is considered to belong to the spin-1 complementary series in dS; therefore $m_A\leq (\frac{d}{2}-1)H$. Again, this term is multiplied by a positive wavefunction normalisation factor, $Z_A>0$. By contrast, the integrand of the second term includes propagators in the spin-1 principal series, 
\begin{align}
    {\cal P}_{\Delta,l=1}:\qquad m^2\geq \left(\frac{d}{2}-1\right)^2 H^2\,\qquad \text{and}\qquad \Delta=\dfrac{d}{2}+i\left(\dfrac{m^2}{H^2}-\left(\frac{d}{2}-1\right)^2\right)^\frac{1}{2}\,.
\end{align}
Since the vector field $A^\mu$ is an interacting operator, in the last term, a longitudinal scalar component is included to capture the overlaps between the state $A^\mu(X)|0\rangle$ and scalar states in the principal series ${\cal P}_{\Delta,l=0}$.
We denote the positive spectral densities associated with the longitudinal and transverse components by $\rho_L$ and $\rho_T$, respectively.

\subsection{Euclidean two-point function in angular momentum space}
\label{section:Euclideantwopoint}
To make best use of the $\text{SO}(d+2)$ symmetries on the sphere and to define a smooth notion of the low-energy limit of the two-point function, which we explore in Section \ref{subsec:euclideaneft}, it is convenient to switch from position to angular momentum space. 
A natural basis that spans this space is provided by the $(d+1)-$dimensional spherical harmonics ${\cal Y}_{J,\textbf{M}}(X)$, namely the eigenvectors of the Laplacian operator on the sphere (see Appendix \ref{ap:spherical_harmonics} for some of their properties). In particular, the scalar two-point function can be decomposed as
\begin{align}
\label{partialwavescalar}
    \langle \phi(X)\phi(Y)\rangle=G_\phi(X,Y)=\sum_{J}\alpha_d (2J+d)\,[G_\phi]_J\,C_J^{d/2}(\xi)\,,
\end{align}
with $C_J(u)$ standing for the Gegenbauer polynomials, which can be written in terms of spherical harmonics as in Eq.~\eqref{eq:addition_th}, and 
$\alpha_{d}=\frac{1}{4}\pi^{-\frac{d}{2}-1}\Gamma(\frac{d}{2})$
is a dimension-dependent constant. 
We will refer to $[G_\phi]_J$ as the \textit{partial-wave two-point function}, the analogue of the momentum-space two-point function $\langle \phi(-p)\phi(p)\rangle$ in flat space. 

For a free scalar field $\phi_f$ of mass $m_\phi$, we have \cite{Marolf:2010zp}
\begin{align}
[G_{\phi_f}]_J=\frac{H^{d+1}}{J(J+d)H^2+m_\phi^2}\,.
\end{align}
The KL decomposition of the scalar partial-wave hence translates into (see also \cite{Loparco:2025azm}, section 5): 
\begin{align}
\label{KLscalar}
    [G_\phi]_J=\dfrac{Z_\phi H^{d+1}}{J(J+d) H^2+m_\phi^2}+\int_{{\cal P}_{\Delta,l=0}}\mathrm{d}m^2\,\rho_S(m^2)\,\dfrac{H^{d+1}}{J(J+d)H^2+m^2}\,.
\end{align}
For vector operators, it is more convenient to directly work with spherical harmonics, rather than the Gegenbauer polynomials; see Appendix \ref{ap:spherical_harmonics} and \cite{Hui:2020xxx, Allen:1985wd, Higuchi:1986wu}. We begin by decomposing the vector two-point function into a longitudinal and a transverse component,  
\begin{align}
    \langle A^\mu(X)\,A^\nu(Y)\rangle&=\sum_{J,\textbf{K}}\,[G_A^\perp]_J\,[{\cal Y}^\mu_{J,\textbf{K}}(X)]^*\,{\cal Y}^\nu_{J,\textbf{K}}(Y)\\ 
    \label{eq:vectordecomposition}
    &+\sum_{J,\textbf{M}} \,\dfrac{1}{J(J+d)H^2}[G_A^{\|}]_J\,\partial^\mu{\cal Y}^*_{J,\textbf{M}}(X)\partial^\nu{\cal Y}_{J,\textbf{M}}(Y)\,,
\end{align}
where $[G_A^\perp]_J$ and $[G_A^{\|}]_J$ are the transverse and longitudinal partial-wave two-point functions, respectively. Above, ${\cal Y}_{J,\textbf{M}}$ and ${\cal Y}^\mu_{J,\textbf{K}}$ respectively denote the scalar and spin-1 spherical harmonics. The latter functions, defined only for $J\geq 1$, are the spin-1 eigenfunctions of the Laplacian operator, \ie
\begin{align}
    \Box\,{\cal Y}^\mu_{J,\textbf{K}}=-(J(J+d)-1)H^2{\cal Y}^\mu_{J,\textbf{K}}\,,
\end{align}
and satisfy the transversality condition $\nabla_\mu {\cal Y}_{J,\textbf{K}}^\mu=0$.  
Correspondingly, they 
offer
a complete basis for the Hilbert space of transverse vectors on the sphere. 
A factor of $\tfrac{1}{H\sqrt{J(J+d)}}$ is inserted twice in the second bracket in \eqref{eq:vectordecomposition} to normalize the gradients of the scalar spherical harmonics $\partial_\mu {\cal Y}_{J,\textbf{M}}$ with respect to the vector inner product 
\begin{align}
    (A,B)\equiv H^{d+1}\int \mathrm{d}^{d+1}x\,\sqrt{g(x)}g_{\mu\nu}(x)\,[A^\mu(x)]^*\,B^\nu(x)\,.
\end{align}
Inserting the harmonic expansion of the free two-point function of the vector field, 
\begin{align}
    G^{\mu\nu}(X,Y) &=H^{d-1}\sum_{J,\textbf{M}}\dfrac{1}{J(J+d)}\dfrac{1}{m^2}\partial^\mu {\cal Y}^*_{J,\textbf{M}}(x)\,\partial^\nu {\cal Y}_{J,\textbf{M}}(y)\\ \nn
    &+H^{d+1}\sum_{J,\textbf{K}}\dfrac{1}{J(J+d)H^2+(d-1)H^2+m^2}\,[{\cal Y}^\mu_{J,\textbf{K}}(x)]^*\,{\cal Y}^\nu_{J,\textbf{K}}(y)\,,
\end{align}
into the KL decomposition \eqref{eq:vector2ptKL} yields\footnote{Note that the first term in this equation contributes a contact Dirac-delta term to $\nabla^X_\mu G^{\mu\nu}$, consistently with the fact that $G^{\mu\nu}(X,Y)$ becomes the time-ordered propagator after analytic continuation to $\text{dS}_{d+1}$ which is transverse only at non-coincident points. } 
\begin{align}
\nn
    [G_A^{\perp}]_J &=\dfrac{Z_A\,H^{d+1}}{J(J+d)H^2+(d-1)H^2+m_A^2}+\int_{{\cal P}_{\Delta,l=1}} \hspace{-0.7cm} \mathrm{d}m^2\,\rho_T(m^2)\dfrac{H^{d+1}}{J(J+d)H^2+(d-1)H^2+m^2}\,,\\ \nn
    &\\ 
    [G_A^{\|}]_J&=\dfrac{Z_A H^{d+1}}{m_A^2}+\int_{{\cal P}_{\Delta,l=0}} \hspace{-0.7cm}\mathrm{d}m^2\,\,J(J+d)H^2\,\rho_L(m^2)\dfrac{H^{d+1}}{J(J+d)H^2+m^2}
     \label{eq:GAdispersion}
    +
    \int_{{\cal P}_{\Delta,l=1}}\hspace{-0.7cm} \mathrm{d}m^2\,\rho_T(m^2)\dfrac{H^{d+1}}{m^2}\,.
\end{align}
In Section \ref{sec:bounds}, we use the above decompositions along with the positivity property of the spectral densities $\rho_S$, $\rho_L$, and $\rho_T$, to derive positivity bounds on the Wilson coefficients in EFTs of interest. \\

\noindent\textbf{Analytic properties in the $p^2-$plane.} 
So far, through their KL decompositions, the partial-wave coefficients are specified at integer values of the angular momentum $J$. However, thanks to the Carlson theorem, this is enough information to uniquely extend the partial waves to the complex $J-$plane, assuming they grow sufficiently slowly as $J \to \infty$. 

It is convenient from now on to switch from $J$ to the \textit{momentum} variable
\begin{align}
    p^2=J(J+d)H^2\in \mathbb{C}\,, \label{eq:p2_definition}
\end{align}
which is related to the quadratic Casimir of the sphere's isometry group $SO(d+2)$. 
In terms of $p^2$, the analytic properties of the partial wave coefficients are entirely dictated by their Källén–Lehmann decompositions, which can be viewed as \textit{dispersion relations} in the complex $p^2-$plane (see also \cite{Loparco:2025azm} for similar discussions).  

In particular, according to the KL representation Eq.~\eqref{KLscalar}, the scalar partial wave $[G_\phi]_J$ acquires a simple pole at $p^2=-m_\phi^2$ and a branch cut across $(-\infty,-d^2 H^2/4]$. Furthermore, the residue at the pole and the discontinuity across the cut are respectively fixed by the wave function normalisation $Z_\phi$ and the spectral density $\rho_S$,
\begin{align}
    \text{Res}_{p^2=-m_\phi^2}\,[G_\phi]_{p^2}&=Z_\phi H^{d+1}>0\,,\\ \nn
    \dfrac{-1}{2\pi i}\text{Disc}_{p^2}\,[G_\phi]_{p^2}&\equiv \dfrac{-1}{2\pi i}\left([G_\phi]_{p^2+i\epsilon}-[G_\phi]_{p^2-i\eps}\right)=\,H^{d+1}\rho_S(-p^2)\,\theta(-p^2-d^2 H^2/4)\geq 0\,,
\end{align}
where $\theta(x)$ is the Heaviside step function.

Similarly, the transverse partial wave $[G_A^\perp]_J$ acquires a pole at $p^2=-m_A^2-(d-1)H^2$ with the positive residue $Z_A\,H^{d+1}$, whereas the longitudinal component has no such pole, consistently with the fact that the longitudinal part of the Proca propagator contributes, within the free theory, only a local term to the real space two-point function. Moreover, $[G_A^\perp]_J$ and $[G_A^{\|}]_J$ both feature discontinuities across the branch cut $[-\infty, -d^2 H^2/4)$, given by 
\begin{align}
    \text{Disc}_{p^2}[G_A^{\perp}]_{p^2} &=-2\pi i\,H^{d+1}\rho_T(-p^2-(d-1)H^2)\,\theta\left(-p^2-d^2 H^2/4\right)\,,\\ \nn
    \text{Disc}_{p^2}[G_A^{\|}]_{p^2} &=+2\pi i\,H^{d+1}(-p^2)\rho_L(-p^2)\,\theta(-p^2-d^2 H^2/4)\,.
\end{align}
This analytic structure is aligned with the fact that the eigenvalue of the quadratic Casimir acting on a spin $s$ transverse traceless representation is $\mathcal C_2=p^2/H^2+s(s+d-2)$. Meanwhile, the canonically normalized kinetic operator of a free field in dS in a transverse traceless representation labeled by $\Delta$ and $s$ has eigenvalues given by\footnote{This can be derived by acting with the kinetic operator $-\nabla^2+m^2+\left(s-(s-2)(s+d-2)\right)H^2$ on the spin-weighted spherical harmonics; see for example \cite{Law:2020cpj}.} $H^2\left(\mathcal C_2-\Delta(\Delta-d)-s(s+d-2)\right)$ giving $p^2-(s-2)(s+d-2)H^2+m^2$ for spin $s>0$ and $p^2+m^2$ for $s=0$, 
which explains the position of the poles and branch cuts observed above. 

Apart from the aforementioned simple poles and branch cuts (all confined to the negative real axis), the partial wave coefficients remain analytic in the rest of the $p^2$-plane. Note that this analytic structure would have been different in the complex $J$-plane, where the partial wave coefficient typically acquires poles off the real axis. By switching to $p^2$, these would-be poles of $[G_\phi]_{p^2}$ are removed from the first Riemann sheet and sent on exile to the second Riemann sheet, meaning they do not directly enter the dispersion relation formulated on the physical sheet. This point will be also illustrated in Section~\ref{sec:WilsonEFT} in a one-loop example.

\subsection{Spectral representation for inverse propagators}
\label{section:1PIEFT}
In the previous sections, we transformed the Källén–Lehmann decompositions of real-space correlators into dispersion relations for the two-point functions in angular momentum space. 
However, as we will see in Section \ref{sec:bounds}, the sum rules for Wilson coefficients are formulated more naturally in terms of dispersive relations for the \textit{inverses} of these partial waves, i.e. $1/[G_\phi]_{p^2}$, $1/[G_A^{\perp}]_{p^2}$ and $1/[G_A^{\parallel}]_{p^2}$, which are simply the 1PI effective actions at quadratic order in fields. The purpose of this section is to derive such dispersion relations. \\

Let us start with the scalar case on the sphere. We use the fact that the partial wave $[G_\phi]_{-p^2}$ (with the flipped argument) is a \textit{Herglotz–Nevanlinna} function. These are defined as functions $f(z):\mathbb{C}^+\to \mathbb{C}$ with non-negative imaginary parts across the upper complex half-plane ($\mathbb{C}^+$). It can be proven that $f(z)$ is Herglotz–Nevanlinna if and only if it can be represented as \cite{LUGER20191189, Creminelli:2025rxj}
\begin{align}
    f(z)=a+b\,z+\int_{-\infty}^\infty \mathrm{d}\mu(t)\,\left[\dfrac{1}{t-z}-\dfrac{t}{1+t^2}\right]\,,
\end{align}
where $a\in \mathbb{R}$, $b\geq 0$ and $\mu(t)$ is a positive measure, satisfying the condition
\begin{align}
    \int_{-\infty}^\infty \dfrac{\mathrm{d\mu(t)}}{1+t^2}<\infty\,.
\end{align}
The fact that $[G_\phi]_{-p^2}$ is a Herglotz–Nevanlinna function follows from the positivity of $\rho_S(m^2)$ and $Z_\phi$ in its KL representation \eqref{KLscalar} and the fact that there are no subtractions ($b=0$). The same reasoning applies similarly to the vector angular-momentum two-point functions, ensuring that $[G_A^\perp]_{-p^2}$ and $-[G_A^{\|}]_{-p^2}$ (notice the additional minus sign) are of the Herglotz–Nevanlinna type. \\

The second key observation is that if $f(z)$ is a Herglotz–Nevanlinna function so must be $-1/f(z)$. Consequently, the inverse of the scalar propagator should take the following form
\begin{align}
\label{eq:dispersinv}
    \dfrac{H^{d+1}}{[G_\phi]_{p^2}}=a+b\,p^2-\int_{-\infty}^\infty\mathrm{d}m^2\,\tilde\rho
_S(m^2)\,\left[\dfrac{1}{p^2+m^2}-\dfrac{m^2\,}{m^4+M_*^4}\right]\,,
\end{align}
where $M_*^2>0$ defines an arbitrary scale, $b\geq 0$ and $\tilde{\rho}_S\neq \rho_S$ is a positive spectral function, whose UV growth is constrained by the following condition
\begin{align}
    \int_{-\infty}^\infty\mathrm{d}m^2\,\dfrac{\tilde{\rho}_S(m^2)}{M_*^4+m^4}<\infty\,.
\end{align}
We can write \eqref{eq:dispersinv} in a more familiar dispersive form by recognising that it is the symmetric average of a once-subtracted dispersion relation in $p^2$ with subtraction points taken at $p^2 = \pm i M_*^2$, \ie,
\begin{align}
    \dfrac{H^{d+1}}{[G_\phi]_{p^2}}=a+b\,p^2-\frac{1}{2} \sum_{\sigma=\pm} (\sigma i M_*^2-p^2)\int_{-\infty}^\infty\mathrm{d}m^2\,\frac{\tilde\rho
_S(m^2)}{(m^2+ i \sigma M_*^2)}\,\dfrac{1}{(p^2+m^2)}\,.
\end{align}
An alternative version is to use a twice-subtracted dispersion relation, but making use of the knowledge of the position of the pole in the propagator
\begin{align}
\dfrac{H^{d+1}}{[G_\phi]_{p^2}}
=Z_{\phi}^{-1}(m_{\phi}^2+p^2)
\left(
1-Z_{\phi}(m_{\phi}^2+p^2)
\int_{-\infty}^\infty \mathrm{d}m^2 \,
\frac{\tilde{\rho}_S(m^2)}
{(m^2-m_{\phi}^2)^2}\dfrac{1}{p^2+m^2}
\right)
 \, ,
\end{align}
whose validity assumes $\tilde{\rho}_S(m^2)$ vanishes sufficiently fast in the neighbourhood of $m^2=m_{\phi}^2$.

\paragraph{The Curious Case of the CDD pole.}
The analytic form of \eqref{eq:dispersinv} can be further simplified by noting that:  
\begin{itemize}
    \item[i.] The spectral decomposition of $[G_\phi]_{p^2}$ in \eqref{KLscalar} implies it must be continuous across the real line, except over the interval $(-\infty,-d^2 H^2/4]$. So the same must be true for the inverse. 
    \item[ii.] Since our scalar partial wave is a Herglotz-Nevanlinna function and satisfies the Schwarz reflection principle, 
    it cannot vanish anywhere off the real axis. However, it can acquire at most one \textit{zero} within the interval $(-d^2 H^2/4,-m_\phi^2)$, which becomes a simple pole for the inverse partial wave. This pole is analogous to the
Castillejo--Dalitz--Dyson poles that arise in the dispersive
analysis of scattering amplitudes~\cite{Castillejo:1955ed, Glimm:1974mp,Salam:1964zk}. As such, we will refer to this singularity as a CDD pole, with mass $m^2_{0,\phi}$, for the scalar two-point function. 
\end{itemize}
Using i and ii, we conclude with the following once-subtracted dispersion relation for the inverse partial wave: 
\begin{align}
\label{eq:1PIscalarKL}
     \dfrac{H^{d+1}}{[G_\phi]_{p^2}}=a+b\,p^2-\frac{\tilde Z_\phi}{p^2+m_{0,\phi}^2}-\int_{d^2 H^2/4}^{\infty}\mathrm{d}m^2\,\tilde\rho
_S(m^2)\,\left[\dfrac{1}{p^2+m^2}-\dfrac{1}{m^2}\right]\,,
\end{align}
where $b,\tilde{\rho}_S,\tilde Z_\phi\geq 0$, $a\in \mathbb{R}$, and $m_{\phi^2}<m_{0,\phi}^2<d^2 H^2/4$ . Moreover, without loss of generality we have set $M_*^2=0$. 

\textit{Mutatis mutandis}, making similar assumptions for the vector partial waves, we find:
    \begin{align}
        \dfrac{H^{d+1}}{[G_A^\perp]_{p^2}} &=e+f\,p^2-\frac{\tilde Z_T}{p^2+(d-1)H^2+{m_{0,T}}^2}\\ \nn 
        &-\int_{(\frac{d}{2}-1)^2 H^2}^\infty\,\mathrm{d}m^2\,\tilde{\rho}_T(m^2)\left[\dfrac{1}{p^2+(d-1)H^2+m^2}-\dfrac{1}{m^2}\right]\,\qquad (f,\tilde{Z}_T,\tilde{\rho}_T\geq 0)\,,\\ 
     \dfrac{H^{d+1}}{[G_A^{\|}]_{p^2}} &=g-h\,p^2+\frac{\tilde Z_L}{p^2+{m_{0,L}}^2}+
        \int_{d^2 H^2/4}^\infty\,\mathrm{d}m^2\,\tilde{\rho}_L(m^2)\left[\dfrac{1}{p^2+m^2}-\dfrac{1}{m^2}\right]\,\quad (h,\tilde{\rho}_L\geq 0)\,,\nn
    \end{align}
where $m_{0,L}$ and $m_{0,T}$ characterise the mass of the CDD poles of the longitudinal and transverse partial waves of the vector field, respectively and $e, g\in \mathbb{R}$. 

The potential existence of the CDD poles in the inverse partial waves (equivalently the self-energies) is surprising from the point of view of perturbative calculations in the EFT since there are no physical particles with masses $m_{0,S}$, $m_{0,L}$ and $m_{0,T}$ to lead to such poles. The resolution is that these poles, if they exist, would be either parametrically close to the EFT cutoff $\Lambda$, or can only be generated non-perturbatively in the EFT expansion. 

A simple example serves to illustrate the former case. Consider a Minkowski UV propagator that takes the form
\begin{align}
G(p) = \frac{Z_{\phi}}{p^2+m^2_{\phi}}+ \frac{1-Z_{\phi}}{p^2+\Lambda^2}\,,
\end{align}
with $\Lambda$ regarded as the cutoff for the EFT of the light degree of freedom of mass $m_{\phi}$. For $0<Z_\phi<1$, this admits a zero at an intermediate scale between $m_\phi^2$ and $\Lambda^2$. Indeed, combining the two terms gives the inverse propagator
\begin{align}
\frac{1}{G(p)}=\frac{(p^2+m_\phi^2)(p^2+\Lambda^2)}
{p^2+m_{0}^2} \, ,
\end{align}
so the inverse partial waves have a CDD pole at
\begin{align}
m_{0}^2
=Z_\phi\Lambda^2+(1-Z_\phi)m_\phi^2 \, , 
\qquad
m_\phi^2<m_{0}^2<\Lambda^2 \, ,
\end{align}
despite the fact that there is no physical mass state here.

In a realistic example, for which the underlying theory is weakly coupled, we expect $Z_\phi\simeq1$, in which case $m_0^2\approx \Lambda^2$
and hence the CDD pole lies parametrically close to the cutoff $\Lambda$. 
No perturbative calculation in the EFT expansion would be able to see the pole directly; rather, its effects would be absorbed into the corresponding Wilson coefficients.
As we will explain in more detail in Section \ref{sec:WilsonEFT}, in dS the situation is slightly different, as our concern is a potential pole in the region $m_{\phi^2}<m_{0,\phi}^2<d^2 H^2/4$, which is precisely the region where we expect the EFT to be under control. Again, similarly to the Minkowski case, we will assume that the (at most one per dispersion relation) CDD pole, if it exists, is always parametrically close to the branch point at $M_{\text{b.p}}^2=d^2 H^2/4$.

\subsection{Lorentzian two-point function in Kontorovich-Lebedev-Fourier space}
\label{sec:Euclidean-to-Lorentzian-Casimir}
In the previous section, we found smooth partial-wave two-point functions whose analytic properties are entirely fixed by unitarity and causality through a set of dispersion relations. While we achieved this on the sphere by switching from real to angular momentum space, the same representation (say, for the scalar) will not suit Lorentzian two-point functions at generic spacetime separations. The reason is that the Gegenbauer polynomials are of degree $J$ in $X\cdot Y$, therefore, the sum over angular momentum, even for the free theory, diverges beyond $H^2|X\cdot Y|<1$\cite{Marolf:2010nz, Chakraborty:2023qbp, Gorbenko:2019rza}. 
The Watson-Sommerfeld trick rectifies this issue by deforming the discrete partial-wave expansion into an appropriate contour integral in the complex $J-$plane such that the latter converges for all two-point separations. While we will not pursue this approach here, we refer the reader to \eg \cite{Marolf:2010nz} for more details.

Regardless of the Euclidean picture, we can directly study the analytic properties of Lorentzian correlators in an appropriately defined dS momentum-space. For simplicity, let us focus on scalar fields in dS Poincaré coordinates $(\eta,\bm{x})$. 
As with spherical harmonics on the sphere, a natural basis for such a momentum space (following \cite{Belrhali:2026ktb, Belrhali:2026rkn}, the \textit{Kontorovich-Lebedev-Fourier} space), 
is provided by the eigenfunctions of the dS Casimir operator, ${\cal C}=\Box/H^2$
\cite{Melville:2024ove, Werth:2024mjg}. 
Following the recent works \cite{Belrhali:2026ktb, Belrhali:2026rkn}, we briefly review the formulation of in-in Lorentzian correlators in this space.   

Consider an in-in correlation function in dS$_{\text{d+1}}$ of the form
\begin{align}
    {\cal G}(\lbrace \eta_a^l,\bm{x}_a\rbrace\,\lbrace \eta_b^r,\bm{x}_b\rbrace)=\langle 0|\,\bar{T}\lbrace \phi(\eta^l_1,\bm{x}_1)\dots \phi(\eta^l_m,\bm{x}_m)\rbrace\,T\lbrace \phi(\eta^r_{1},\bm{y}_{1})\dots \phi(\eta^r_n,\bm{y}_n)\rbrace|0\rangle\,,
\end{align}
where $\eta^l_a$ and $\eta^r_b$ characterise the conformal time coordinates associated with the left and right branches of the Schwinger--Keldysh contours, respectively.  
A natural momentum-space decomposition of this correlation function is obtained by an analytic continuation to Euclidean AdS (EAdS) through the following substitutions: 
\begin{align}
\label{eq:etatoz}
    \eta^l_a=-i\,z^l_a (1-i\epsilon)\,,\qquad \eta^r_b=iz^r_b(1+i\epsilon)\,,
\end{align}
where  $0<z^{l,r}<\infty$ characterize the radial directions in two copies of EAdS. Following this analytic continuation, the resulting Euclidean correlation function ${\cal G}^E(\lbrace z_a,\bm{x}_a\rbrace\,\lbrace z_b,\bm{x}_b\rbrace)$ can be expanded in KLF space.
Square-integrable scalar functions in EAdS can be expanded in this space using the eigenfunctions of the EAdS Laplacian operator $\Box_{\text{EAdS}}$, 
\begin{align}
    \Box_{\text{EAdS}} \Phi^\nu_{\bm{k}}(z,\bm{x})=-H^2\,(\nu^2+d^2/4)\,\Phi^\nu_{\bm{k}}(z,\bm{x})\, \qquad (\nu\in \mathbb{R})\,.
\end{align}
These are explicitly given by
\begin{align}
    \Phi^\nu_{\bm{k}}(z,\bm{x})=\dfrac{H^{(d+1)/2}}{\sqrt{\pi}}\,z^{d/2}\,K_{i\nu}(kz)\exp(-i\bm{k}\cdot \bm{x})\,,
\end{align}
with $K_{i\nu}(x)$ standing for the MacDonald function (also known as the modified Bessel function of the second type). It is worth noting that, upon the analytic continuations \eqref{eq:etatoz}, $\Phi^\nu_{\bm{k}}(z,\bm{x})$ transforms into the ordinary positive and negative frequency mode functions of a massive scalar field in dS (of mass squared $m^2 = H^2(\nu^2+d^2/4)$). More explicitly \cite{Belrhali:2026rkn}, 
\begin{align}
    \Phi^\nu_{\bm{k}}( -i\eta(1-i\epsilon),\bm{x})&=-i\,\dfrac{\sqrt{\pi}}{2}\,e^{\pi\nu/2}\,e^{i \pi d/4}\,H^{(d+1)/2}\exp(-i\bm{k}\cdot\bm{x})(-\eta)^{d/2}\,H_{i\nu}^{(2)}(-k\eta)\,,\\ \nn
    \Phi^\nu_{\bm{k}}( i\eta(1+i\epsilon),\bm{x})&=i\,\dfrac{\sqrt{\pi}}{2}\,e^{-\pi\nu/2}\,e^{-i \pi d/4}\,H^{(d+1)/2}\exp(-i\bm{k}\cdot\bm{x})(-\eta)^{d/2}\,H_{i\nu}^{(1)}(-k\eta)\,.
\end{align}
For example, the KLF representation of the Wightman two-point function reads
\begin{align}
    &\langle 0|\phi(\eta_1,\bm{x}_1)\phi(\eta_2,\bm{x}_2)|0\rangle=\int \dfrac{\d^d\bm{k}}{(2\pi)^d}\int_{-\infty}^{\infty} \d\nu\,{\cal N}_\nu\,[G^{-+}_{\phi}]_\nu\,\,\Phi^\nu_{\bm{k}}\left(i\eta_1(1+i\epsilon),\bm{x}_1\right)\,\Phi_{-\bm{k}}^\nu\left(-i\eta_2 (1-i\epsilon),\bm{x}_2\right)\,,
\end{align}
where ${\cal N}_\nu=\nu\,\sinh(\pi\nu)/\pi$. For a free massive scalar field $\phi_f$ of mass squared $m^2\geq d^2H^2/4$, the KLF kernel is proportional to a Dirac-delta function, 
\begin{align}
    [G^{-+}_{\phi_f}]_\nu=\dfrac{|\nu|}{H^2{\cal N}_\nu}\delta(m^2/H^2-d^2/4-\nu^2)\,.
\end{align}
For an interacting operator, the KLF kernel of the Wightman propagator can be simply read off from its Källén–Lehmann decomposition,
\begin{align}
\label{eq: KLdSWightman}
    [G^{-+}_\phi]_\nu=\dfrac{Z_\phi\,|\nu|}{{\cal N}_\nu}\delta (m_\phi^2-d^2H^2/4-\nu^2H^2)+\dfrac{|\nu|}{ {\cal N}_\nu}\int_{{\cal P}_{\Delta,l=0}}\hspace{-0.7cm} \d m^2\, \rho_S(m^2)\,\delta(m^2-d^2H^2/4-\nu^2H^2)\,,
\end{align}
where $\rho(m^2)$ is the spectral density\footnote{Here we are assuming that the lightest state created by the scalar $\phi$ lives in the principal series. By contrast, the KLF transformation of complementary series propagators do not formally exist as they are not square integrable in EAdS. This is not necessarily a conceptual obstruction to the derivation of positivity bounds because the lightest state's contribution to the two-point can be simply subtracted before taking the KLF transformation.}. As for the time-ordered propagator,  
\begin{align}
    &\langle 0|T\lbrace\phi(\eta_1,\bm{x}_1)\phi(\eta_2,\bm{x}_2)\rbrace|0\rangle =\\ \nn
    &\int \dfrac{\d^d\bm{k}}{(2\pi)^d}\int_{-\infty}^{+\infty} d\nu\,{\cal N}_\nu\,[G^{++}_{\phi}]^\nu_{\bm{k}}\,\,\Phi^\nu_{\bm{k}}\left(-i\eta_1(1-i\epsilon),\bm{x}_1\right)\,\Phi_{-\bm{k}}^\nu\left(-i\eta_2 (1-i\epsilon),\bm{x}_2\right)\,,
\end{align}
the KLF kernel in the free theory is given by
\begin{align}
    [G^{++}_{\phi_f}]_\nu &=\dfrac{1}{(H^2(\nu^2+d^2/4)-m^2)_{i\epsilon}}\\ \nn
    &=\text{PV}\,\dfrac{1}{H^2(\nu^2+d^2/4)-m^2}-i\pi\,\coth(\pi |\nu|)\,\delta(H^2(\nu^2+d^2/4)-m^2)\,\\ \nn
    &\equiv\dfrac{1}{H^2(\nu^2+d^2/4)-m^2+i\epsilon}\\ \nn
&+\dfrac{1}{2}\left(\coth(\pi|\nu|)-1\right)\left(\dfrac{1}{H^2(\nu^2+d^2/4)-m^2+i\epsilon}-\dfrac{1}{H^2(\nu^2+d^2/4)-m^2-i\epsilon}\right)\,.
\end{align}
This is similar to the ordinary Feynman propagator in flat space, except for the second contribution in the second line, which is induced by particle production and is correspondingly Boltzmann suppressed. It follows that the time-ordered propagator of an interacting operator in the KLF space is given by
\begin{align}
\label{eq: KLdSFeynm}
[G^{++}_{\phi}]_\nu=\dfrac{Z_\phi}{(H^2(\nu^2+d^2/4)-m_\phi^2)_{i\epsilon}}+\int_{{\cal P}_{\Delta,l=0}} \mathrm{d}m^2\rho_S(m^2)\,\dfrac{1}{(H^2(\nu^2+d^2/4)-m^2)_{i\epsilon}}\,.
\end{align}
Eqs.~\eqref{eq: KLdSWightman} and \eqref{eq: KLdSFeynm} also imply the following relationship between the time-ordered and Wightman two-point functions: 
\begin{align}
    \text{Im}\,[G^{++}_{\phi}]_\nu=-\,\cosh(\pi\nu)\,[G^{-+}_{\phi}]_\nu\,\qquad (\nu^2\in \mathbb{R}^{+})\,.
\end{align}

\noindent\textbf{From angular momentum to KLF space}. The KLF kernels of Lorentzian two-point functions can be extracted from the analytic continuation of Euclidean partial wave $[G]_J$ to the complex plane. This can be immediately seen in the Källén–Lehmann decompositions, in which Euclidean and Loretnzian two-point function share a common spectral density $\rho_S(m^2)$. Expressing this spectral density in terms of the discontinuity of the partial wave as
\begin{align}
    \rho_S(p^2)+Z_\phi\,\delta(p^2-m_\phi^2)=-\dfrac{1}{2\pi\,i\,H^{d+1}}\left([G_\phi]_{-p^2+i\epsilon}-[G_\phi]_{-p^2-i\epsilon}\right)\,,
\end{align}
and inserting it back into the Lorentzian Källén–Lehmann 
decomposition, 
we arrive at the KLF transformations of the Wightman and time-ordered two-point functions (for $\nu^2>0$), 
\begin{align}
\label{eq:Jtonu}
    [G^{-+}_\phi]_\nu &=-\dfrac{1}{2\pi iH^{d+1}}\dfrac{|\nu|}{{\cal N}_\nu}\left([G_\phi]_{-H^2(\nu^2+d^2/4)+i\epsilon}-[G_\phi]_{-H^2(\nu^2+d^2/4)-i\epsilon}\right)\,,\\ \nn
    [G^{++}_{\phi}]_\nu&=\dfrac{-1}{2H^{d+1}}\left(\left(\coth(\pi|\nu|)+1\right)[G_\phi]_{-H^2(\nu^2+d^2/4)-i\epsilon}-\left(\coth(\pi|\nu|)-1\right)[G_\phi]_{-H^2(\nu^2+d^2/4)+i\epsilon}\right)\,.
\end{align}
As expected, the above expressions reduce to the free-field propagators in KLF space upon inserting the free massive propagator on the sphere, \ie, $[G_\phi]=\frac{H^{d+1}}{p^2+m^2}$. We will make use of this expression in Subsection~\ref{section:SKLorentzian} to explore to what extent the Lorentzian in-in effective actions can be considered to be local.

\section{Wilsonian EFTs on the Sphere}
\label{sec:WilsonEFT}
In flat-space QFTs, \textit{Wilsonian effective actions} are incredibly useful
tools for organising the calculation of observables that are defined at low
energies, below a particular cutoff scale $\Lambda$. A Wilsonian EFT is defined to account for low-energy physics, which loosely means where derivatives of low-energy fields are small in comparison to the cutoff $\nabla \ll \Lambda$. Given this, the EFT at low-energies can be summarised as a derivative expansion\cite{Gavela:2016NDA}, 
\be
\label{eq:derexpan}
S_{\text{EFT}}
= S_{\text{EFT}}\left[\dfrac{\nabla}{\Lambda},
\frac{\phi}{\Lambda^{(d-1)/2}}\right]
= \int \d^{d+1} x \, \frac{\Lambda^{d+1}}{(4\pi)^{(d+1)/2}}
\sum_{n,p} d_{n,p}
\left( \frac{\nabla}{\Lambda} \right)^p
\left( \frac{(4\pi)^{(d+1)/4}\phi}{\Lambda^{(d-1)/2}} \right)^n
\,,
\ee
where the shorthand notation indicates that the action is constructed out of all local functions of fields and derivatives, 
in which higher-derivative operators are suppressed by increasing powers of the cutoff scale $\Lambda$.
When the UV theory admits a weak coupling parameter $g_*$ then this effective action may be better organized as \cite{Giudice:2007fh,Burgess:2007pt}
\be
\label{eq:derexpan2}
S_{\rm EFT}=
\int\!{\rm d}^{d+1} x\,\sqrt{g}\,
\frac{\Lambda^{d+1}}{g_*^2}
\sum_{L=0}^{\infty}\sum_{n,p}
\left(\frac{g_*^2}{(4\pi)^{{d+1}/2}}\right)^L
 d_{n,p}^{(L)}
\left(\frac{\nabla}{\Lambda}\right)^p
\left(\frac{(4\pi)^{(d+1)/4}\phi}{\Lambda^{(d-1)/2}}\right)^n
\,,
\ee
with $g_*=(4\pi)^{(d+1)/4}$ setting strong coupling. It is important to note that the scale that determines the derivative expansion can be different from the scale that determines the field expansion.

The paradigm of EFT is that all Wilson coefficients $d_{n,p}$ not forbidden or protected by a symmetry are expected to be ordering unity (according to the {\it naive dimensional analysis} \cite{Gavela:2016NDA}). In examples where it can be tested this expectation is matched by modern positivity/bootstrap bounds \cite{deRham:2022Snowmass}.

The Wilsonian EFT can be formulated most straightforwardly in the Euclidean domain by first considering the path
integral
\begin{equation}
\label{eq:EuclideanPISeff}
    \exp\!\left(-\frac{S_{\mathrm{EFT}}[\phi]}{\hbar}\right)
    = \int \mathcal{D}\sigma\,
      \exp\!\left(-\frac{S_{\mathrm{UV}}[\phi,\sigma]}{\hbar}\right) \,,
\end{equation}
in which the heavy fields $\sigma$---those with masses above the cutoff
scale $\Lambda$---are integrated out. By contrast, the fields
$\phi$---representing light degrees of freedom---are left explicit. Defined this way $S_{\mathrm{EFT}}$ is formally non-local, but admits a well-defined local expansion when $\nabla \ll \Lambda$.
Depending on the renormalisation scheme used, it may also be natural to
integrate out the high-momentum modes of the fields $\phi$ that enter the
effective action, in particular to account consistently for loops which
contain both heavy and light fields, \ie
\begin{equation}
\label{eq:EuclideanPISeffCutoff}
    \exp\!\left(-\frac{S_{\mathrm{EFT}}[\phi_<]}{\hbar}\right)
    = \int \mathcal{D}\phi_> \int \mathcal{D}\sigma\,
      \exp\!\left(-\frac{S_{\mathrm{UV}}[\phi_<+\phi_>,\sigma]}{\hbar}\right) \,,
\end{equation}
where we understand $\phi_<$ as the part of $\phi$ with Euclidean momentum
support at $p^2 < \Lambda^2$ and $\phi_>$ as its complement.
The precise definition of the Wilsonian effective action thus depends on the precise renormalisation scheme or division of scales used. To resolve any
ambiguity, we can make the matching precise by demanding that the connected
generating functionals in the IR and the UV, computed with a source only for
the low-energy fields, agree order by order in the low-energy
expansion (up to possible wave function renormalisations),
\begin{equation}
    W_{\mathrm{EFT}}[J_\phi] = W_{\mathrm{UV}}[J_\phi,J_\sigma=0] \,,
\end{equation}
regardless of the scheme used to compute the former. This is equivalent to
matching the 1PI effective actions with the UV effective action evaluated on
the solution of the quantum equations of motion for the heavy fields, i.e.
\begin{equation}
    \Gamma_{\mathrm{EFT}}[\phi]
    = \Gamma_{\mathrm{UV}}[\phi,\hat{\sigma}[\phi]] \,,
\end{equation}
where $\hat{\sigma}[\phi]$ is the solution to
\begin{equation}
    \left.\frac{\delta\Gamma_{\mathrm{UV}}}{\delta\sigma}
    \right|_{\sigma=\hat{\sigma}[\phi]} = 0 \,.
\end{equation}
With an explicit momentum cutoff, the same stationary condition applies
to the modes $\phi_>$ as well.
The Wilsonian effective action $S_{\mathrm{EFT}}[\phi]$ can then be defined
in any chosen renormalisation scheme to be the action which reproduces the
above 1PI effective action. Alternatively, in on-shell calculations, we can
define the action implicitly, up to field redefinitions, as that which
reproduces the low-energy expansion of the UV scattering
amplitudes.

Although correct, this implicit way of defining the Wilsonian effective
action considerably complicates the analysis. If we choose a renormalisation
scheme, we can, however, give a clean direct statement, at least within a
loop expansion. For example, if we use dimensional regularisation with the $\overline{MS}$ subtraction scheme, it is
necessary to be very careful with the treatment of loops that contain both
light and heavy states. There has been considerable work recently on direct
functional matching to compute the Wilsonian effective
action~\cite{Henning:2016lyp,Fuentes-Martin:2016uol,Zhang:2016pja,Cohen:2020fcu}. For real bosonic fields in
Euclidean signature, the result to one-loop order is
\begin{equation}
\label{eq:WilsonianOneLoop}
    S_{\mathrm{EFT}}[\phi]
    = \left.S_{\mathrm{UV}}[\phi,\tilde{\sigma}[\phi]]\right|_{\mathrm{local}}
    + \frac{\hbar}{2}
      \Bigl[\operatorname{Tr}\ln\widetilde{\Delta}_{\sigma\sigma}
      \Bigr]_{\mathrm{hard,local}}
    + \mathcal{O}(\hbar^2) \,.
\end{equation}
In terms of the classical action
$S_{\mathrm{UV}}^{(0)}$, the classical heavy-field solution
$\tilde{\sigma}[\phi]$ and the Hessians $\Delta_{ab}$ defined by  
\begin{equation}
    \left.\frac{\delta S_{\mathrm{UV}}^{(0)}}{\delta\sigma}
    \right|_{\sigma=\tilde{\sigma}[\phi]} = 0 \,,
    \qquad
    \Delta_{ab} =
    \left.\frac{\delta^2 S_{\mathrm{UV}}^{(0)}}{\delta a\,\delta b}
    \right|_{\sigma=\tilde{\sigma}[\phi]} \,,
    \qquad a,b\in\{\phi,\sigma\} \,.
\end{equation}
In computing the loop
contribution, we assume that the loop momentum is hard, $k^2\sim \Lambda^2$, and expand the integrand in the light masses and external momenta relative to $\Lambda$, before integrating over all loop momenta. The hard part of $\operatorname{Tr}\ln\Delta_{\phi\phi}$
vanishes in dimensional regularisation because the resulting integrals
are scale-less.
The modified operator
\begin{equation}
\label{eq:WilsonianHeavyOperator}
    \widetilde{\Delta}_{\sigma\sigma}
    = \Delta_{\sigma\sigma}
    - \Delta_{\sigma\phi}\,\Delta_{\phi\phi}^{-1}\,\Delta_{\phi\sigma}\,,
\end{equation}
accounts for the mixing that occurs between light and heavy states, which
leads to non-zero contributions from loop diagrams that contain both light
and heavy states. For the specific examples we consider later $\Delta_{\phi \sigma}=0$ when evaluated on the classical heavy-field solution and so $\widetilde{\Delta}_{\sigma\sigma}=\Delta_{\sigma\sigma}$. This justifies the direct computation of the Wilsonian effective action via heat kernel methods without going through the 1PI effective action. 

 Our aim in this section is to explore some aspects of the derivative expansion \eqref{eq:derexpan} including its regime of validity and its convergence properties. We will also comment on the relation between $S_\text{EFT}[\phi]$ and the Lorentzian Schwinger--Keldysh in-in effective action, which may be independently formulated to describe correlation functions in dS (see \cite{Lee:2025kgs,Salcedo:2024smn,Salcedo:2024nex, Kaplanek:2026kpp, Kaplanek:2025moq, Colas:2025ind} for recent developments on in-in EFTs). Most notably, the same path integral as \eqref{eq:EuclideanPISeff} or \eqref{eq:WilsonianOneLoop} serves at least formally to define a notion of Wilsonian effective action on the sphere. However, the separation of hard and soft is more subtle given the presence of a new length scale $H^{-1}$, and the discrete spectrum that emerges from the compactness of the sphere.

 In particular, the analogue of the squared Euclidean momentum
for scalar fields on a $(d+1)$-dimensional sphere is given by Eq.~\eqref{eq:p2_definition}. The most direct translation of the dimensional regularisation
prescription to the sphere amounts to demanding that the connected
generating functionals agree order by order in the low-energy
expansion for sources with support only on angular momenta
$J\leq J_{\rm max}$ (given in \eqref{eq:Jmax}), whilst internal
loops in both theories are computed with unrestricted $J$. We assume throughout that $H\ll\Lambda$ as a necessary condition for the validity of the EFT.

\subsection{Full propagator versus EFT propagator}
 
The KL spectral representation introduced in Section~\ref{section:qftdSS} is a dispersion relation for the exact two-point function or connected two-point function. The latter can be defined formally from the 1PI effective action
\be
G_\phi(X,Y)=\langle\phi(X)\phi(Y)\rangle_c
=\left[
\left.\frac{\delta^2\Gamma_\phi}
{\delta\phi\,\delta\phi}\right|_{\phi=0}
\right]^{-1}(X,Y) \,,
\ee
where $\Gamma_\phi[\phi]\equiv
\Gamma_{\rm UV}[\phi,\hat\sigma[\phi]]$ is the 1PI effective
action for the light fields.
As such it includes loop contributions from both heavy and light fields, including loops where both heavy and light fields enter simultaneously. Our primary concern in the present paper is the structure of the derivative expansion of the Wilsonian effective action. As such we will be more interested in the EFT propagator which is that obtained from a tree level computation from the Wilsonian effective action
\be
G_\phi^{\rm EFT}(X,Y)
=\left[
\left.\frac{\delta^2 S_{\rm EFT}}
{\delta\phi\,\delta\phi}\right|_{\phi=0}
\right]^{-1}(X,Y) \,.
\ee
Conceptually, this differs because it includes only the hard
contributions from loops of heavy states or mixed loops of heavy
and light states. Purely light loops, together with the soft
contributions from mixed loops, are accounted for by subsequent
computations within the EFT.

In de Sitter or on the sphere, the same symmetry and locality arguments apply
to $G_\phi^{\rm EFT}$ as they do to $G_\phi$. The principal
difference concerns the contributions from intermediate states
included in the spectral decomposition. 
With this in mind, we shall assume that the untruncated EFT
propagator $[G_\phi]_J^{\rm EFT}$ admits a dispersion relation
of the same form as $[G_\phi]_J$ in \eqref{KLscalar}, albeit with a different
non-negative spectral density and pole residue, and correspondingly different
subtraction constants in the dispersion relation for its inverse.

This assumption is borne out by all known computations, and it allows us to avoid the procedure of computing the full $[G_\phi]_J$  and manually removing the low energy cuts which describe the light loop contributions, in analogy with the procedure used in deriving improved
positivity bounds for scattering amplitudes\cite{Bellazzini:2016xrt,deRham:2017imi,deRham:2017xox,Bellazzini:2017fep}.

Concretely, in our examples in Section \ref{sec:heat_kernel},
we directly compute via heat kernel methods the quadratic
operator of the Wilsonian effective action,
\be
\left[G_\phi^{\rm EFT}\right]^{-1}(X,Y)
=\left.\frac{\delta^2 S_{\rm EFT}}
{\delta\phi(X)\delta\phi(Y)}\right|_{\phi=0} \,,
\ee
or equivalently, in angular momentum space,
\be
\frac{H^{d+1}}{[G_\phi]_J^{\rm EFT}}
=\left\langle J,\textbf{M}\left|
\left(\left.\frac{\delta^2 S_{\rm EFT}}
{\delta\phi\,\delta\phi}\right|_{\phi=0}\right)
\right|J,\textbf{M} \right\rangle \, .
\ee
For the remainder of this paper we understand all propagators and inverse propagators to be those associated with the Wilsonian effective action and not the 1PI effective action. 

\subsection{Derivative expansion and spectrum discreteness} 
\label{section:derexpansion}
Despite having a non-perturbative path integral definition for the effective action on the sphere, 
a number of subtleties arise when matching the derivative expansion of the EFT action $S_\text{EFT}$ to a calculation using the UV-complete theory. The first problem concerns the discreteness of the sphere Laplacian operator $\Box$. As in any compact space, the gapped spectrum of the Laplacian prevents us from taking a continuous limit to the zero mode ($\nabla_\mu\phi=0$), rendering a formal derivative expansion ill-defined. 

To make progress despite this technical challenge, we may simply postulate that the effective action admits a local derivative expansion on the sphere characterised by an infinite set of (\textit{a priori} unknown) \textit{Wilson coefficients}.
When the UV-completion is known, these coefficients can be specified in flat space by matching with low-energy observables such as S-matrices and/or correlation functions. 
By contrast, because the EFT has a finite angular resolution $\Delta\theta\sim H/\Lambda$, a similar matching cannot be performed on the sphere with arbitrary precision.

To make this point more concrete, consider the scalar partial wave expansion, Eq.~\eqref{partialwavescalar}. 
At tree level, the appropriate effective field theory for computing $[G_\phi]_J$ at sufficiently small angular momenta is given by\footnote{Note that in this Lagrangian $\phi$ is \textit{not} canonically normalised. Moreover, the coefficients $c_0$ and $c_1$ characterise the mass and wave-function counterterms, respectively.}: 
\begin{align}
\label{eq:scalarEFTexpansion}
    S_\text{EFT}=\int \mathrm{d}^{d+1}x\,\sqrt{g(x)}\left(-\dfrac{1}{2}\phi\,\Box \phi+\dfrac{1}{2}m_\phi^2\phi^2-\dfrac{1}{2}\sum_{n=0}^{\infty}c_n\,\phi\,\Box^n \phi\right)\,,
\end{align}
where $x^\mu$ denotes a set of coordinates parameterising the sphere, i.e., $X^A=X^A(x^\mu)$. For now, we take $\phi$ to be a light scalar in the dS complementary series, \ie, $m\leq d H/2$. Using this EFT, the scalar partial wave expansion evaluates to
\begin{align}
\label{eq:partialwavetwopoint}
[G_\phi]^{\text{EFT}}_J=\dfrac{H^{d+1}}{J(J+d)H^2+m_\phi^2-\sum_{n=0}^\infty (-1)^n\,c_n\,J^n(J+d)^n H^{2n}}\,.
\end{align}
Since the effective field theory expansion works only below a cutoff $\Lambda$ that is finite, the sum over angular momentum above must be  
truncated at $J=J_\text{max}$, where 
\begin{align}
\label{eq:Jmax}
    J_\text{max}(J_\text{max}+d)\simeq\dfrac{\Lambda^2}{H^2}\,.
\end{align}
In other words, in this two-point function setup, the EFT description applies only to a \textit{finite} set of data points, corresponding to $0\leq J\leq J_\text{max}$. Clearly, this finite dataset is not sufficient to determine the \textit{infinite} set of Wilson coefficients $c_{0\leq n\leq \infty}$. As a result, at a fixed cutoff, the EFT matching cannot be performed on the sphere to arbitrary order in the derivative expansion, unlike in the ordinary Minkowski case.   

The above complication can also be understood on the sphere in terms of the EFT operators $\phi\Box^n\phi$, with $n\gtrsim \Lambda/H$, which become degenerate with those containing fewer derivatives. As a result, an EFT with a cutoff of order Hubble, $\Lambda\sim {\cal O}(H)$, cannot accommodate more than a handful of independent higher-derivative operators. This runs counter to the flat-space situation, where, as the cutoff is lowered, \textit{more} terms should be added to the EFT to maintain precision. 

To remedy the difficulties posed by the compactness of the sphere, it may seem natural to analytically continue Euclidean correlators to dS and match the EFT coefficients with the Lorentzian data.  
However, it turns out that Lorentzian correlators originating from such an analytic continuation become infrared divergent.  
The simplest way to see these divergences is by looking at the harmonic expansion of an $n-$point EFT correlation function, 
\begin{align}
    \langle\,\phi(X_1)\dots \phi(X_n)\rangle_\text{EFT}=\sum_{\lbrace J_i \le J_\text{max},\textbf{M}_i\rbrace}[G_\phi]_{\lbrace J_i,\textbf{M}_i\rbrace}\,\,{\cal Y}_{J_1,\textbf{M}_1}(X_1)\dots {\cal Y}_{J_n,\textbf{M}_n}(X_n)\,.
\end{align}   
Since the spherical harmonics on the RHS of this expansion are polynomials of degree $J$ in the embedding coordinates $X^\mu$, after sending $X^0\to i X^0$ as per analytic continuation to $\text{dS}_{d+1}$, the truncated sum over the angular momenta will necessarily grow polynomially in the long distance limit\footnote{It should be noted that such divergences are artifacts of truncating the angular momentum expansion and are hence inherently different from the genuine IR divergences exhibited by theories containing interacting light fields in dS.} $|X_i\cdot X_j|\to \infty$. By contrast, $n-$point functions in UV-complete QFTs do not suffer from such IR pathologies in the Lorentzian domain precisely because the sum over angular momentum need not be truncated in the harmonic expansions of their Euclidean correlators. 

We hence conclude that the subtleties associated with the discreteness of the Laplacian spectrum on the sphere are not automatically resolved by analytic continuation to dS, suggesting that we need an alternative interpretation of the EFT expansion on the sphere.

\subsection{EFT expansion in the complex angular momentum space} 
\label{subsec:euclideaneft}
 As already mentioned, the ambiguity of the derivative expansion on the sphere can be partly attributed to the discreteness of the spectrum of the Laplacian operator. When the UV completion is known, this discreteness can be remedied by analytically continuing $[G_\phi]_J$ to the complex angular momentum space, where $J\in \mathbb{C}$ can be treated as a \textit{continuous} variable. It then becomes reasonable to Taylor expand the inverse of the partial wave coefficient, $1/[G_\phi]_J$, in powers of the (now continuous) momentum variable $p^2=J(J+d)H^2$, and identify  the Wilson coefficients encoded in the EFT \eqref{eq:scalarEFTexpansion} with those appearing in this expansion.  

The above strategy resolves the discreteness issue and enables a rigorous definition for the local EFT expansion on the sphere. However, one should still investigate where the resulting derivative expansion breaks down around $p^2=0$. Indeed, as we saw in the previous section, the partial wave coefficients generically acquire branch-point singularities at $p^2=-d^2H^2/4$, stemming from the onset of the principal-series states contributions to their spectral decompositions. 
The location of this branch point restricts the EFT's regime of convergence to a disk of radius $d^2 H^2/4$ around the origin (assuming no CDD pole), \ie, 
\begin{align}
    |p|^2<M_\text{b.p.}^2=\dfrac{d^2 H^2}{4}\,\qquad \text{(EFT's regime of convergence)}\,.
\end{align}
Notably this region excludes all non-zero integer angular momenta in $d=3$, implying that the EFT expansion \eqref{eq:scalarEFTexpansion} 
does not converge for real kinematics on the sphere.    
It is important to note that, due to the production of particles in dS, contributions to the two-point function from the principal series low-energy modes ($m^2\sim H^2$), which are responsible for the aforementioned branch point singularity, cannot be avoided. 

Consider, for example, a UV completion of the scalar EFT \eqref{eq:scalarEFTexpansion} obtained by integrating in a second heavy scalar $\sigma$ with mass $M_\sigma$ that is coupled through the cubic interaction
\begin{align}
\label{eq:one-loopexample}
    {\cal L}_I=\dfrac{1}{2}\sqrt{g}\,\lambda\,\phi\,\sigma^2\,,
\end{align}
where $\lambda$ is the coupling strength. For concreteness, we take $\sigma$ to be itself a principal series field, characterised by a complex scaling dimension
\begin{align}
    \Delta=\dfrac{d}{2}+i\mu\equiv\frac{d}{2}+i \left(\frac{M_\sigma^2}{H^2}-\frac{d^2}{4}\right)^{1/2}\,.
\end{align}
We will study this UV completion in the next section in full detail. For now it is sufficient to know that, at ${\cal O}(\lambda^2)$, the corresponding spectral density $\rho_S(m^2)$ in the KL decomposition of the light field $\phi$ is proportional to the spectral density of the KL decomposition of the composite operator $\sigma^2$, which can be evaluated in closed form and is given by \cite{Epstein:2012zz,Hogervorst:2021uvp},  
\begin{align}
\label{eq:spectralbubble}
    \rho_{\sigma^2}(m^2)=\dfrac{H^{d-3}}{32\pi^{d/2+2}\Gamma(d/2)}\dfrac{\sinh(\pi\nu)}{\Gamma(d/2\pm i\nu)}\Gamma(d/4\pm i\nu/2)^2\Gamma(d/4\pm i\nu/2\pm i\mu)\,,
\end{align}
where $\nu^2=\frac{m^2}{H^2}-d^2/4$, and the $\pm$ notation indicates the product of Gamma functions evaluated with the shown arguments.

\begin{figure}
    \centering
    \includegraphics[width=0.8\linewidth]{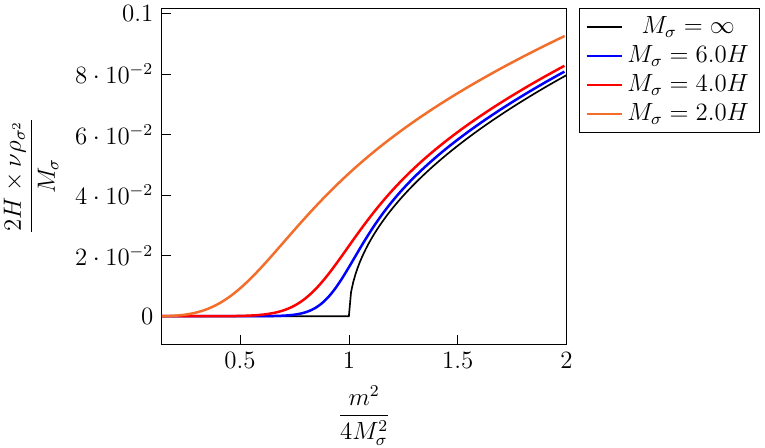}
    \caption{The plot shows the behaviour of the spectral density associated with the KL decomposition of the composite operator $\sigma^2$, Eq.~\eqref{eq:spectralbubble}, as a function of the squared mass. The flat space limit is approached by sending the field's mass $M_\sigma$ to infinity (the black curve).}
    \label{fig:spectraldensity}
\end{figure}

 It is instructive to study how the flat space limit is reached at the level of this spectral density (see also Appendix A of \cite{Cespedes:2025dnq}). Indeed, taking $m,M_\sigma\to \infty$,  while keeping their ratio fixed, reduces the above spectral density to its Minkowski counterpart, 
\begin{align}
    \rho_{\sigma^2}(m^2)\to     
\frac{2^{1-2 d} \pi ^{1-d/2}}{m\,\Gamma \left(\frac{d}{2}\right)}\,\left(m^2-4M_\sigma^2\right)^{d/2-1}\theta(m^2-4M_\sigma^2)\,,
\end{align}
which vanishes  as expected below the particle production threshold $m^2=4M_\sigma^2$, see Fig.~\ref{fig:spectraldensity}. 
As can be seen from its numerical plot Fig.~\ref{fig:spectraldensity}, the spectral density, at fixed $M_\sigma$, is non-zero even below the particle production threshold. 
In the Lorentzian domain, this additional spectral support is a manifestation of 
particle production in dS, which facilitates the decay of $\phi$ particles 
(with any squared momentum above $d^2H^2/4$) into pairs of massive $\sigma$'s. The same effects can be explained in the Euclidean domain by finite volume effects. 
The decay rates below the threshold (or the aforementioned finite volume effects) are, however, Boltzmann suppressed; for instance, near the tail of the spectral density, \ie, $\nu^2=0$, we have
\begin{align}
\label{eq:one-loopasymptotic}
	\dfrac{1}{H^{d-3}}\rho_{\sigma^2}(m^2)&\approx \frac{\pi ^{-\frac{d}{2}-1}
		\Gamma
		\left(\frac{d}{4}\right)^4
		\Gamma \left(\frac{d}{4}-i
		\mu \right)^2 \Gamma
		\left(\frac{d}{4}+i \mu
		\right)^2}{32 \Gamma
		\left(\frac{d}{2}\right)^3}\,\nu  +{\cal O}(\nu^3)\\ \nn
		&\underset{\mu\gg 1}{\approx} \frac{\pi ^{1-\frac{d}{2}}
			e^{-2 \pi  \mu } \Gamma
			\left(\frac{d}{4}\right)^4
			\mu ^{d-2}}{8 \Gamma
			\left(\frac{d}{2}\right)^3}\nu+{\cal O}(\nu^3)\,.
\end{align}
Despite this exponentially suppressed tail, the fact that the spectral density remains non-zero all the way down to $\nu=0$ already renders  the expansion in $p^2$ above $M_{\text{b.p}}^2$ divergent.  

In the next section, we will see that despite the breakdown of the EFT expansion, truncating it below an optimal order $N_*$ \eqref{bound1} enables us to use the EFT outside its radius of convergence up to $|p^2|\lesssim 4M_\sigma^2$. This only requires mild assumptions on the spectral density and allows us to apply the EFT to real discrete kinematics on the sphere, \ie, $J\in \mathbb{Z}^+$, even though these points lie outside the EFT's strict regime of convergence. 

\subsection{Truncating the EFT expansion}
\label{section:truncating}
We start by making a few assumptions about the behaviour of the spectral density, as a function of the squared mass $m^2$ and the Hubble scale $H$, while keeping the cutoff scale $\Lambda$ fixed. 
In this section, the spectral density refers to that in the dispersion relation of the inverse propagator \eqref{eq:1PIscalarKL}, \ie, $\tilde{\rho}_S$ for the scalar case. While we focus on the scalar two-point function in this section, the generalisation to other cases is straightforward.

The key recognition is that in the limit $H/\Lambda\to 0$, $\tilde{\rho}_S$ is expected to be exponentially suppressed below the particle-production threshold and therefore effectively proportional to the Heaviside theta function $\theta(m^2-\Lambda^2)$. More precisely, we expect
\begin{align}
\label{eq:spectralcondition}
&\lim_{H\to 0}\left(\dfrac{\Lambda}{H}\right)^N\tilde{\rho}_S(m^2)=0\,\qquad \left(\,\forall N\in \mathbb{N}\,\quad \text{and}\quad\forall m^2<\Lambda^2\right)\,.
\end{align}
Indeed, it can be seen that the one-loop spectral density \eqref{eq:spectralbubble} is exponentially suppressed below $m^2<\Lambda^2=4M^2_\sigma$. 
Furthermore, we will require the spectral density to vanish sufficiently quickly towards the branch point $m^2\to M_{b.p}^2$ 
such that
\begin{align}
\label{eq:spectralvanishi}
    \lim_{m^2\to M_{\text{b.p}}^2}\tilde{\rho}_S\times (m^2-M^2_{\text{b.p}})^{-\alpha}=\text{finite}\,\,\qquad (\text{with}\quad \alpha>0)\,.
\end{align}
This condition is consistent with the asymptotic behaviour of the one-loop spectral density \eqref{eq:one-loopasymptotic} for $\alpha=1/2$.

Now let us denote the \textit{truncated} EFT expansion of the inverse propagator
around $p^2=0$ at order $N$ with $1/[G_\phi]^N_{p^2}$. According to the dispersion relation \eqref{eq:1PIscalarKL}, 
\begin{align}
    \dfrac{H^{d+1}}{[G_\phi]^N_{p^2}}=a+b\,p^2-\int_{M_{\text{b.p}}^2}^\infty\,\mathrm{d}m^2\,\tilde{\rho}_S(m^2)\left[\sum_{n=0}^N\,\dfrac{1}{m^2}\left(-\dfrac{p^2}{m^2}\right)^n-\dfrac{1}{m^2}\right]\,,
\end{align}
where, for simplicity, the potential contribution from the CDD pole has been absorbed into the continuum\footnote{Given that such poles, if they exist, are still parametrically close to the corresponding branch points, the lower limits of the spectral integrals can be kept approximately unchanged.}. Assuming the exponential suppression below the threshold \eqref{eq:spectralcondition}, we claim that in the $H/\Lambda\to 0$ limit, 
\begin{align}
\label{eq:GminusGN}
   \dfrac{H^{d+1}}{\Lambda^2} \left|\dfrac{1}{[G_\phi]_{p^2}}-\dfrac{1}{[G_\phi]_{p^2}^N}\right|={\cal O}\left(\dfrac{|p^2|^{N+1}}{\Lambda^{2(N+1)}}\right)\,,\qquad \forall\ \  N\in \mathbb{N}\,,
\end{align}
even for squared momenta $p^2$ outside the EFT's convergence domain, which is set by the branch point location $p^2=-M_{\text{b.p}}^2$. 

To prove \eqref{eq:GminusGN} we use the dispersion relation \eqref{eq:1PIscalarKL} to place an upper bound on the truncation error \eqref{eq:GminusGN} as follows:  
\begin{align}
\label{eq:error}
    &H^{d+1}\dfrac{\Lambda^{2(N+1)}}{p^{2(N+1)}}\left|\dfrac{1}{[G_\phi]_{p^2}}-\dfrac{1}{[G_\phi]_{p^2}^N}\right|=\left|\int_{M_{\text{b.p}}^2}^\infty \mathrm{d}m^2\,\tilde{\rho}_S(m^2)\,\dfrac{\Lambda^{2(N+1)}}{m^{2(N+1)}(p^2+m^2)}\right|\\ \nn
&<\underbrace{\left|\int_{M_{\text{b.p}}^2}^{\Lambda^2} \mathrm{d}m^2\,\dfrac{\Lambda^{2(N+1)}\tilde{\rho}_S(m^2)}{m^{2(N+1)}(p^2+m^2)}\right|}_{{\cal E}_1}+\underbrace{\left|\int_{\Lambda^2}^{\infty} \mathrm{d}m^2\,\dfrac{\Lambda^{2(N+1)}\tilde{\rho}_S(m^2)}{m^{2(N+1)}(p^2+m^2)}\right|}_{{\cal E}_2}\,.
\end{align}
For the first term ${\cal E}_1$ we have
\begin{align}
\label{eq:E1ineq}
    {\cal E}_1 &=\left|\int_{M_{\text{b.p}}^2}^{\Lambda^2} \mathrm{d}m^2\,\dfrac{\Lambda^{2(N+1)}\tilde{\rho}_S(m^2)}{m^{2(N+1)}(p^2+m^2)}\right|\\ \nn
    &<\left|\int_{M_{\text{b.p}}^2}^{\Lambda^2} \mathrm{d}m^2\,\dfrac{\Lambda^{2(N+1)}\tilde{\rho}_S(m^2)}{m^{2(N+1)}}\dfrac{\Re(p^2)+m^2}{(\Re(p^2)+m^2)^2+\Im(p^2)^2}\right|\\ \nn
    &\,\quad +\left|\int_{M_{\text{b.p}}^2}^{\Lambda^2} \mathrm{d}m^2\,\dfrac{\Lambda^{2(N+1)}\tilde{\rho}_S(m^2)}{m^{2(N+1)}}\dfrac{\Im(p^2)}{(\Re(p^2)+m^2)^2+\Im(p^2)^2}\right|\,.
\end{align}
In the $H/\Lambda\to 0$ limit, both terms on the RHS of the inequality vanish, even though the integrals over $m^2$ may seem to diverge as $M_{\text{b.p}}^2\to 0$. Indeed, this IR power-law divergence is overcome by the exponential suppression of the spectral density \eqref{eq:spectralcondition}. The same conclusion holds near the branch cut, \ie, where $\Im(p^2)\to 0$ \& $\Re(p^2)<-M_{\text{b.p}}^2$, since the integral in the second line 
will still converge, and that in the third line simply vanishes. So we find ${\cal E}_1\to 0$, for all $|p|^2<\Lambda^2$. 
The second contribution ${\cal E}_2$, on the other hand, is bounded from above by
\begin{align}
    {\cal E}_2\lesssim \int_{\Lambda^2}^\infty \mathrm{d}m^2\,\tilde{\rho}_S(m^2)\dfrac{1}{|p^2+m^2|}\sim \int_{\Lambda^2}^\infty \mathrm{d}m^2\,\tilde{\rho}_S(m^2)/m^2\,,
\end{align}
and therefore remains finite in the $H/\Lambda\to 0$ limit. Combined with ${\cal E}_1\to 0$ and the inequality \eqref{eq:E1ineq}, this implies that the relative error from truncating the EFT expansion at the $N-$th order will be of the anticipated order $|p^2|^{N+1}/\Lambda^{2(N+1)}$, even for $|p|^2>M_{\text{b.p}}^2$.

At finite (yet small) $H/\Lambda\ll 1$, the truncation error will no longer be of order $|p^2|^{N+1}/\Lambda^{2(N+1)}$, beyond an optimal order $N\gtrsim N_*$ which will be estimated below. As such, adding operators with more than $2N_*$ derivatives to the EFT expansion will actually worsen its predictions. The reason \eqref{eq:GminusGN} eventually breaks down is that for $N\gtrsim N_*$, the contribution to the truncation error from the tail of the spectral density eventually becomes comparable to the next-order term in the EFT expansion. This is also expected from the fact that the radius of convergence is $M_{\text{b.p}}^2$---the series expansion for $N\gtrsim N_*$ is going to be controlled by the ratio $p^2/M_{\text{b.p}}^2$ rather than $p^2/\Lambda^2$. 

To find the optimal truncation order $N_*$, we can simply compare the contributions from below and above the threshold $\Lambda^2$ to the truncation error \eqref{eq:error}, 
\begin{align}
\label{eq:E1onE2}
    \dfrac{{\cal E}_1}{{\cal E}_2}=\dfrac{\left|\int_{M_{\text{b.p}}^2}^{\Lambda^2} \mathrm{d}m^2\,\dfrac{|p^2|^{N+1}\tilde{\rho}_S(m^2)}{m^{2(N+1)}(p^2+m^2)}\right|}{\left|\int_{\Lambda^2}^{\infty} \mathrm{d}m^2\,\dfrac{|p^2|^{N+1}\tilde{\rho}_S(m^2)}{m^{2(N+1)}(p^2+m^2)}\right|}\,,
\end{align}
and inspect when this ratio becomes of order 1 in the $H/\Lambda\to 0$ limit. 

The denominator on the RHS of \eqref{eq:E1onE2} is parametrically of order $\Lambda^2\,|p^2|^{N+1}/\Lambda^{2(N+1)}$. The numerator in the large $N$ limit is dominated by the behaviour of the spectral density close to the branch point, which we assume takes the form
\begin{align}
\label{eq:spectralIR}
\lim_{m^2\to M_{\text{p.p}}^2}\tilde \rho_S(m^2,\Lambda) \sim A\, H^{2}\,(H/\Lambda)^\beta\, e^{-\frac{\pi \Lambda}{H}} \left(\dfrac{m^2}{M_{\text{b.p}}^2}-1\right)^{\alpha} \,\quad (\alpha> 0)\,.
\end{align}
Here $A$ is dimensionless, and the $H^{2}$ factor is inserted to adjust for the dimension of the spectral density (note that $\tilde{\rho}_S$ is of dimension 2, unlike $\rho_S$, which is of dimension -2).  

Using the asymptotic behaviour \eqref{eq:spectralIR} we find 
\begin{align}
   {\cal E}_1/{\cal E}_2\sim {\cal O}(1)\times \left(\dfrac{H}{\Lambda}\right)^{\beta+2}\,e^{-\pi \Lambda/H}\,\dfrac{M_{\text{b.p}}^{2}}{{|p|^{2}}}\,\left(\dfrac{\Lambda^2}{M_{\text{b.p}}^2}\right)^{N+1}\,,
\end{align}
where for concreteness we have taken $M_{\text{b.p}}^2\ll p^2\ll \Lambda^2$. 
Taking the logarithm and assuming $H/\Lambda \ll 1$ (so that $N\gg 1$) we get that $N$ should be bounded by 
\begin{align}
N\lesssim N_* \sim \frac{\pi \Lambda}{2H\,\ln\!\left(\frac{2\Lambda}{dH}\right)}\,,
\label{eq:optimal-truncation}
\end{align}
in order for ${\cal E}_1/{\cal E}_2$ to be smaller than order 1. This bound is universal in the sense that its dependence on the precise form of the spectral density (encoded in $\alpha$, $A$ and $\beta$) is negligible in the large $N$ limit. Notice also that $N_*$ is smaller than $J_{\text{max}}$ in \eqref{eq:Jmax} by a factor of order $\ln(\Lambda/H)$. So the presence of particle production effects require us to truncate the EFT even before an order after which the problems concerning the discreteness of the spectrum of the Laplacian, discussed in Section \ref{section:derexpansion}, become relevant.

To slightly generalise our statement, assuming that the near branch point behaviour was exponentially suppressed in the modified manner $e^{-a\pi \Lambda/H}$, the estimate of $N_*$ would be adjusted to
\begin{align}
N\lesssim N_* \sim \frac{a \pi \Lambda}{2H\,\ln\!\left(\frac{2\Lambda}{dH}\right)} \, .
\end{align}
The precise choice of $a$ is clearly dependent on the physics origin of the discontinuity, but it can also be regarded as a definition of $\Lambda$. In fact, the thermal interpretation of dS that arises in the static patch, and more precisely the KMS condition, fixes $a=1$.

In conclusion, as long as the spectral density near the branch point is exponentially suppressed, we are led to an effectively model-independent order above which the local EFT expansion ceases to be useful.

\subsection{Implications for locality and field redefinitions}
\label{section:localityfieldredef}
The implication of the previous observation is that when we construct the effective action as an expansion in derivatives, and assume a large hierarchy $H/\Lambda \ll 1$, if we truncate the expansion at some $n \ll N_*$ each successive term will be naturally suppressed by increasing powers of $1/\Lambda$. However, as we transition to $n \gg N_*$ each successive term is suppressed by powers of $2/(d H)$. Stated differently, in a strict sense the EFT can only admit a well-defined local gradient expansion when the gradients satisfy
\be
|\nabla| \lesssim (dH)/2 \, ,
\ee
which at first glance makes any EFT in dS as essentially useless, as it would not be able to capture the evolution of modes from subhorizon to superhorizon scales.

The reason why local EFTs do work in dS is because - provided that we restrict ourselves to only expanding to order $n \lesssim N_*$ in (squared) derivatives - then the EFT expansion provides a good approximation in the region 
\be
|\nabla| \lesssim \Lambda \, .
\ee
These estimates are consistent with the statement that certain observables are determined by an asymptotic expansion, however it is important to stress that the moment expansion defined above is \textit{not} asymptotic.

It is worth stressing that these locality statements hold independently of field redefinitions. Indeed in Minkowski spacetime, faced with an effective action with powers of $\Box$ at quadratic order, we would argue that as redundant operators, they may be removed by local field redefinitions. While this is certainly true, the field redefinition itself simply shifts the series of $\Box$ into the interaction vertices. 

As an illustrative example, consider the rather simple effective action
\be
S = \int \d^{d+1} x \, \left[ \frac{1}{2} \phi \left(\Box + \sum_{n=1}^{\infty} a_n \Box^{n+1} \right) \phi - \frac{1}{3!} g \phi^3 \right]\, .
\ee
Performing a field redefinition to make the quadratic term canonical leads to the equivalent effective action
\be
S = \int \d^{d+1} x \, \left[ \frac{1}{2} \phi \Box \phi - \frac{1}{3!} g \left(\left(1 + \sum_{n=1}^{\infty} b_n \Box^n \right) \phi \right)^3 \right]\, ,
\ee
with the coefficients $b_n$ defined via matching the perturbative expansion of 
\be
1+\sum_{n=1}^{\infty} b_n z^n
=
\left(1+\sum_{n=1}^{\infty} a_n z^n\right)^{-1/2} \, .
\ee
The field-redefined theory has a canonical propagator, but a momentum-dependent off-shell cubic vertex
\be
V(k_1,k_2,k_3) = - i g \prod_{s=1}^3 \left(1 +  \sum_{n=1}^{\infty} b_n (-k_s^2 )^n \right) \, .
 \ee
Thus, the limited regime of locality of the derivative expansion of the two-point function is not removed by the field redefinition. Rather, it is transferred into the interaction vertices, so they have the same regime of convergence. These same arguments apply equally in (Euclidean) de Sitter. 

We shall see, however, in Section~\ref{sec:quartic-two-loop} that loop corrections to the EFT vertices receive their own derivative corrections of the same overall form, which confirms that the restricted locality permeates the entire effective action.

\subsection{Lorentzian two-point function and the in-in effective action} 
\label{section:SKLorentzian}
So far we have focused on Wilsonian EFTs in the Euclidean domain. We showed that, once truncated below optimal order $N_*$, the EFT expansion \eqref{eq:scalarEFTexpansion} and its spin-1 analogue \eqref{eq:Gauge_action_pref} can be used to compute the corresponding partial wave coefficients for angular momenta $J\lesssim J_{\text{max}}\sim \Lambda/H$. This raises the question of whether a similar EFT expansion exists for Lorentzian correlation functions and, if so, whether it needs a similar truncation. To answer this question, we focus on scalar EFTs, but the conclusions will be more general. 

In dS space, a Wilsonian EFT can be defined through the Schwinger-Keldysh path integral formalism as 
\begin{align}
    e^{iS^{\text{dS}}_{\text{EFT}}[\phi_+,\phi_-]}=\int {\cal D}\sigma_+\,{\cal D}\sigma_-\,\delta[\sigma_+(\eta_0,\bm{x})-\sigma(\eta_0,\bm{x})]e^{iS_{\text{UV}}[\phi_+,\sigma_+]-i S_{\text{UV}}[\phi_-,\sigma_-]+(i\epsilon\,\text{terms})}\,,
\end{align}
which is the counterpart of the Euclidean path integral on the sphere \eqref{eq:EuclideanPISeff}. Above, $\eta_0\to 0$ characterises the conformal time associated with the future boundary of dS, where the $\pm$ fields are glued together by the Dirac-delta functional. 

A special feature of in-in effective actions, in contrast to their Euclidean counterparts, is the presence of dissipative and noise terms that appear after integrating out the heavy fields in the original action $S_\text{UV}[\phi,\sigma]$. These effects arise from particle production and are reflected in imaginary contributions to the in-in effective action, as well as mixings between different branches of the Schwinger-Keldysh contours. Therefore, 
one often finds that 
\begin{align}
\label{eq:dSEuceft}
    -i\,S^{\text{dS}}_{\text{EFT}}[\phi_+,\phi_-]\neq S_{\text{EFT}}[\phi_+]-S_{\text{EFT}}[\phi_-]\,.
\end{align}
It is natural, then, to propose an EFT expansion for calculating long-distance Lorentzian two-point functions that accounts for the difference \eqref{eq:dSEuceft}. An EFT of this type was constructed in \cite{Lee:2025kgs}, and takes the following form
\begin{align}
\label{eq:ininEFT}
   S^{\text{dS}}_{\text{EFT}}[\phi_+,\phi_-]&=\int \d^{d+1}x\,\sqrt{-g(x)}\left(\dfrac{1}{2}\phi_+ (\Box-m^2)\phi_+-\dfrac{1}{2}\phi_- (\Box-m^2)\phi_-+\right.\\ \nn
   &\left. +\dfrac{1}{2}\sum_{n}(\mathfrak{c}_n+i\gamma_n)\phi_+\Box^n\phi_+-\dfrac{1}{2}\sum_{n}(\mathfrak{c}_n-i\gamma_n)\phi_-\Box^n\phi_--i\gamma_n\phi_+\Box^n\phi_-\right)\,,
\end{align}
in which noise effects are captured by the Wilson coefficients $\gamma_n$, which have to be real by unitarity.  
This EFT expansion is anticipated to reproduce the Lorentzian two-point in Kontorovich–Lebedev-Fourier space (see Section \ref{sec:Euclidean-to-Lorentzian-Casimir}) at low frequencies, \ie, $\nu^2\ll \Lambda^2/H^2$ \cite{Lee:2025kgs}. 

Despite their inequivalence, the Euclidean and Lorentzian EFT actions should encode the same amount of information---after all, dS correlators can be obtained from sphere correlators by analytic continuation. Indeed, in Section \ref{sec:Euclidean-to-Lorentzian-Casimir}, we already saw this at the two-point level: Euclidean partial wave coefficients can be analytically continued in angular momentum space to 
obtain Lorentzian two-point functions in KLF space. 
In particular, the Wightman and time-ordered two-point functions are specified in terms of the partial-wave coefficient $[G_\phi]_J$ just above and below its branch cut; see Eqs.~\eqref{eq:Jtonu} and Fig.~\ref{fig:p2complexplane}. This region, however, falls entirely outside the radius of convergence of the partial wave's series expansion (in powers of $p^2$). So the derivative expansion of the in-in EFT \eqref{eq:ininEFT} must also diverge at real Lorentzian kinematics, no matter how small the frequency $\nu$ is. 

As with the Euclidean two-point function, we resolve this problem by rethinking the in-in EFT expansion as a truncated series. Indeed, in the previous section, we proved that truncating the series expansion of $1/[G_\phi]_J$ below the optimal order $N\lesssim N_*$ lets us extrapolate it outside the Euclidean EFT's radius of convergence. On the other hand, exactly the same truncated series expansion can be employed to determine the Lorentzian two-point function in KLF space for $0\leq \nu^2\lesssim \Lambda^2/H^2$. In fact, since the truncated Taylor expansion for the partial wave has no branch cuts, \eqref{eq:Jtonu} further simplifies to
\begin{align}
\label{eq:truncatedKLF}
     [G^{-+}_\phi]_\nu\Big|^N_{\text{EFT}}&= 0\,\\ \nn
      [G^{++}_\phi]_\nu\Big|^N_{\text{EFT}} &=-\dfrac{1}{H^{d+1}}[G_\phi]^N_{-H^2(\nu^2+d^2/4)}\qquad \qquad \left(0\leq\nu^2\lesssim\frac{\Lambda^2}{H^2}\right)\,.
\end{align}
Above, $[G^{\mp +}_\phi]_\nu|^N_{\text{EFT}}$ stands for the KLF kernels of the Lorentzian two-point functions obtained from \eqref{eq:Jtonu} by truncating the Taylor expansion of the Euclidean partial wave $[G_\phi]_J$ at order $N\lesssim N_*$. Given the truncation error on the partial wave coefficient \eqref{eq:GminusGN}, we expect the time-ordered two-point function to receive an error of a similar order $(H^2(\nu^2+d^2/4)/\Lambda^2)^{N+1}$. By contrast, since the Wightman two-point function in KLF space $[G^{-+}_\phi]_\nu$ is proportional to the discontinuity of the partial wave (which is itself proportional to the spectral density at low energies), below the threshold is itself exponentially suppressed, at any order of truncation $N$.  

So, from $[G^{-+}_\phi]_\nu\Big|^N_{\text{EFT}}=0$ we conclude the same for the noise terms in the in-in EFT. That is,  
\begin{align}
    \gamma_n=0\,,
\end{align}
again up to exponentially suppressed errors. 
Moreover, from the second equality in \eqref{eq:truncatedKLF} and the fact that the Euclidean Wilson coefficients $c_n$ are real, we find that 
\begin{align}
 \mathfrak{c}_n=c_n\,.
\end{align}
In other words, insofar as it is truncated below $N_*$ and particle production effects are ignored, the in-in effective action is equivalent to its Euclidean counterpart, \ie, 
\begin{align}
     -iS^{\text{dS}}_{\text{EFT}}[\phi_+,\phi_-]
    |_N= S_{\text{EFT}}[\phi_+]|_N-S_{\text{EFT}}[\phi_-]|_N\,,
\end{align}
where $\dots|_N$ denotes the EFT expansion truncated at order $N\lesssim N_*$.

Before discussing a one-loop UV completion in detail, let us briefly comment on the possibility of subtracting the low-energy part of the branch cut (see recent work \cite{Lee:2025kgs}), as an alternative strategy to truncating the in-in effective action to extend its domain of use. Indeed, one may want to subtract the partial-wave branch cut across $\nu^2\lesssim \Lambda^2/H^2$ in the low-energy in-in EFT, thereby extending the convergence regime to $\nu^2\lesssim\Lambda^2/H^2$. In  \cite{Lee:2025kgs}, this was achieved by Taylor expanding the spectral density $\tilde{\rho}_S(\nu)$ near the branch point $\nu=0$, in powers of $\nu$, and absorbing the coefficients into the dissipative terms in the in-in EFT action. However, generically, the resulting series expansion in $\nu$ will have a radius of convergence of order $1$ (rather than $\Lambda/H$). For instance, in the one-loop UV completion \eqref{eq:one-loopexample}, the corresponding spectral density \eqref{eq:spectralbubble} has a series of poles at  
\begin{align}
    \nu=\pm i(d/2+2n)\,\qquad \text{and}\qquad \nu=\pm i(d/2+2n)\pm 2\mu\qquad\qquad (n\in \mathbb{N}_0)\,.
\end{align}
Therefore, there is a pole in the vicinity of the origin at $\nu=\nu_{n=0}=d/2$, which makes the radius of convergence of the subtracted derivative expansion only of order $\Box\sim {\cal O}(H^2)$\footnote{Note that the residue of this pole vanishes in even spatial dimensions (and is exponentially suppressed in $\mu$, in odd dimensions). In even dimensions, the nearest poles to the origin $\nu=0$ are then located at a distance of order $\nu\sim 2\mu$. Therefore, subtracting the low-energy cut at least in the one-loop example seems to extend the EFT's domain of convergence to $1\ll\nu^2\lesssim \Lambda^2/H^2$. 
}.

\subsection{A One-loop UV completion example} \label{sec:oneloop_uv}
In Section~\ref{subsec:euclideaneft}, we rigorously defined Wilson coefficients for a simple set of quadratic EFTs on the sphere such as \eqref{eq:partialwavetwopoint}. This was achieved by analytically continuing the two-point function to complex angular momentum space and, subsequently, by Taylor expanding its inverse near the zero mode $J=0$. 
In this section, we test this prescription at one-loop order on a scalar UV completion that is obtained by coupling the light scalar $\phi$ to a heavy scalar $\sigma$ via the cubic interaction \eqref{eq:one-loopexample}. \\

\begin{figure}
    \centering
    \includegraphics[width=0.7\linewidth]{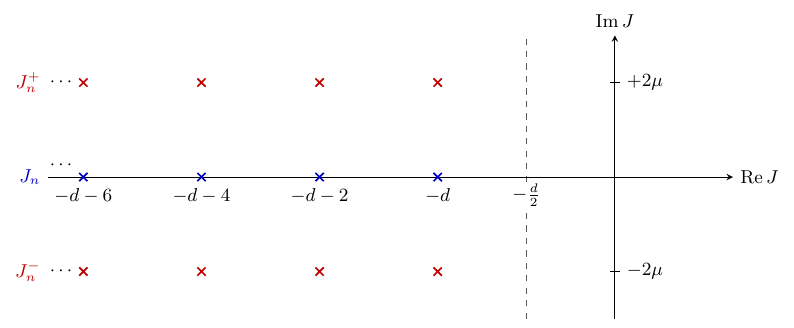}
    \caption{The analytic structure of the partial wave coefficient $[G_{\sigma^2}]_J$ in angular momentum space, see Eq.~\eqref{eq:two-point_sigma2}.}
    \label{fig:JJn}
\end{figure}

\noindent\textbf{Bubble diagram}. At one-loop order, the two-point function of $\phi$ in the cubic theory \eqref{eq:one-loopexample} is given by a geometric series of bubble self-energy diagrams. In order to resum this geometric series, we first introduce the following notation. The two-points of the free heavy field $\sigma$ will be denoted by $G_{\sigma}(X,Y)$ and decomposed in angular momentum space as
\begin{align}
    G_{\sigma}(X,Y) &=\langle \sigma_{\text{f}}(X)\sigma_{\text{f}}(Y)\rangle=\sum_J \alpha_d (2J+d)[G_{\sigma}]_J\,C_J^{d/2}(\xi)\,,
\end{align}
where 
\begin{align}
[G_{\sigma}]_J=\frac{H^{d+1}}{J(J+d)H^2+M_\sigma^2}\,.
\end{align}
The bubble diagram can be expressed in terms of the two-point function of the \textit{composite operator} $\sigma^2$, 
\begin{align}
    G_{\sigma^2}(X,Y)=2G_\sigma(X,Y)^2=\sum_J \alpha_d (2J+d)[G_{\sigma^2}]_J \,C_J^{d/2}(\xi)\,. \label{eq:2point_sigma2}
\end{align}
The partial wave coefficient $[G_{\sigma^2}]_J$ in the above two-point function
was analytically calculated by Marolf \& Morrison \cite{Marolf:2010zp}\footnote{See also more recent work \cite{DiPietro:2021sjt, Chakraborty:2023eoq, Chakraborty:2023qbp}.} and is given by
\begin{align}
    &[G_{\sigma^2}]_J= \dfrac{H^{2d-2}\cos(\pi\Delta)}{4\pi^{d/2}\sin(\frac{\pi}{2}(d-2\Delta))} \label{eq:two-point_sigma2}\\ \nn
    &\Gamma\left[\bgm \Delta, 2-d,1+J, \frac{d+J}{2},\frac{J}{2}+\Delta, -\frac{d}{2}+2+J+\Delta,\dfrac{1}{4}(2-d+2J+2\Delta)\edm\right] \\ \nn
    &\times {}_{7}\tilde{F}_{6}\left[\bgm 1-\frac{d}{2}, \frac{d+J}{2},J+1, \frac{1}{4}(-d+6+2J+2\Delta),1-d+\Delta,\frac{J}{2}+\Delta,1-\frac{d}{2}+J+\Delta\\
        \frac{1}{2}(4-d+J), J+1+\frac{d}{2},\frac{1}{4}(-d+2+2J+2\Delta), 1-\frac{d}{2}+\Delta, 2-d+\frac{J}{2}+\Delta, J+1+\Delta\edm;1\right]\,\\ \nn
   &+(\Delta\to d-\Delta)\,.
\end{align}
It can be shown that the regularised hypergeometric function in the third line is an entire function of the (complex) parameters $(d,\Delta,J)$ \cite{Marolf:2010zp, Chakraborty:2023qbp}. Therefore, the singularities of $[G_{\sigma^2}]_J$ originate solely from the Euler Gamma functions in Eq.~\eqref{eq:two-point_sigma2} and are located at \cite{Marolf:2010zp}:
\begin{align}
J=J_n=-2n-d\, \quad \text{and}\quad J=J_n^\pm=-2n-d\pm 2i\mu\,\qquad (n\in \mathbb{N}_0)\,.
\end{align}
The partial wave \eqref{eq:two-point_sigma2} is thus holomorphic across $\text{Re}\,J>-\frac{d}{2}$, see Fig.~\ref{fig:JJn}.
The intricate form of ${}_7 \tilde{F}_6$ in \eqref{eq:two-point_sigma2} makes it difficult to manipulate it for general values of the parameters $(J,d,\Delta)$.  Nevertheless, thanks to the well-poised nature of this particular generalised hypergeometric function, significant simplifications arise near the singularities of \eqref{eq:two-point_sigma2}, reducing it to a product of Gamma and other elementary functions. These simplifications take place whenever an upper parameter in ${}_7 \tilde{F}_6$ approaches a negative integer (as it does near each pole). At these negative integer values, the hypergeometric series terminates and evaluates to Dougall's very well-poised formula; see equation 16.4.10 of \cite{NIST:DLMF}.

Based on this observation, it is more useful to express $[G_{\sigma^2}]_J$ as a sum over its poles, by evaluating the contour integral
\begin{align}
[G_{\sigma^2}]_J=\dfrac{1}{2\pi i}\int_{{\cal C}_\epsilon}\frac{[G_{\sigma^2}]_{J'}}{J'-J}\,,
\end{align}
where ${\cal C}_\epsilon$ is an infinitesimal circle around $J'=J$. Applying the Cauchy theorem to this contour, we arrive at
\begin{align}
[G_{\sigma^2}]_J=\sum_{n=0}^{N_\text{max}}\dfrac{r_n}{J-J_n}+\sum_{n=0}^{N_\text{max}}\sum_{\pm}\dfrac{r^\pm_n}{J-J_n^{\pm}}+\dfrac{1}{2\pi i}\int_{{\cal C}_{R}} \dfrac{dJ'\,[G_{\sigma^2}]_{J'}}{J'-J}\,,
\label{eq:two_point_sigma_residue_expansion}
\end{align}
where the residues at the poles are given by the following formulae
\begin{align}
    r_n &=-\frac{H^{2d-2}\pi ^{1-\frac{d}{2}} (-1)^n \sin (\pi  d) \text{csch}^2(\pi  \mu )}{2^{d}\,n! (\cos (\pi  d)-\cosh (2 \pi 
   \mu ))} \label{eq:res_r} \\ \nn
   & \Gamma\left[\bgm \frac12-\frac{d}{2}-n,\frac12+n,\frac{d}{2}+n\\
        \frac{d}{2}\,, 1-\frac{d}{2}-n-i\mu\,,1-\frac{d}{2}-n+i\mu,1+n-i\mu\,,1+n+i\mu \edm\right]\,, \\
    r_n^\pm &= \dfrac{(-1)^n H^{2d-2}}{2^{d}\pi^{\frac{d}{2}}}\cot\left[\frac{\pi}{2}(d\mp 2i\mu)\right] \label{eq:res_r_pm} \\ \nn
     &\Gamma\left[\bgm 1-\frac{d}{2},-n\pm i\mu\,,\frac12-\frac{d}{2}-n\pm i\mu, -n\pm 2i\mu\\
        1-\frac{d}{2}-n\,,1+n\,,\frac12-n\pm i\mu\,,1-\frac{d}{2}-n\pm i\mu\,,1-\frac{d}{2}-n\pm 2i\mu \edm\right]\,.
\end{align}
Note that the residue $r_n$ is symmetric as expected under the shadow transformation $\mu\to -\mu$. However, it identically vanishes, somewhat surprisingly, in all even dimensions due to the factor of $\sin(\pi d)$ in the numerator. By contrast, near each odd dimension $d$, the vanishing sine factor multiplies the divergent Gamma factor $\Gamma(1/2-d/2-n)$, yielding a finite result. The last term on the RHS of \eqref{eq:two_point_sigma_residue_expansion} is a boundary contribution from an arc ${\cal C}_R$ of radius $R$ that encloses the first $N_\text{max}$ poles from each tower. Since the large $J$ limit of the bubble graph scales as $[J(J+d)]^{\frac{d-3}{2}}$, the boundary term vanishes for $d<3$, in the limit where $N_\text{max}\propto R\to \infty$. By contrast,  for $d\geq 3$, the boundary term as well as the summations over $n$ exhibit divergences, which must be subtracted by introducing counterterms before sending the arc to infinity\footnote{ For $d=3$, one can write a subtracted dispersion relation using the alternative integrand $[G_{\sigma^2}]_J\times J/[J'(J'-J)]$. Using this dispersion relation, no boundary term arises in $d=3$ because the two-point function grows at large $J$ only logarithmically. At higher dimensions, one has to consider further subtractions, analogous to the flat space analysis \cite{Eden:1966dnq}. 
}.   

Below, we will use the series representation of the two-point function \eqref{eq:two_point_sigma_residue_expansion} to read off the Wilson coefficients in the corresponding low-energy EFT. \\

\noindent\textbf{Wilson coefficients}. Using the above ingredients, the two-point function of the interacting light operator $\phi$ can be written as 
\begin{align}
    \label{eq:dyson_series}
    \langle \phi(X)\phi(Y)\rangle&=G_\phi(X,Y)+\left(\dfrac{\lambda}{2}\right)^2 (G_\phi\star G_{\sigma^2}\star G_\phi)(X,Y)\\ \nn
    &+\left(\dfrac{\lambda}{2}\right)^4\,(G_\phi\star G_{\sigma^2}\star G_\phi\star G_{\sigma^2}\star G_{\phi})(X,Y)+\dots\,,
\end{align}
where the convolution product $F_1\star F_2$ of any two biscalars $F_1(X_1,X_2)$ and $F_2(X_1,X_2)$ on the sphere is defined as (see Appendix \ref{ap:spherical_harmonics})
\begin{align}
    (F_1\star F_2)(X,Y)\equiv \int \d^{d+1}z_1\,\sqrt{g(z_1)}\,F_1(X,Z_1)\,F_2(Z_1,Y)\,.
\end{align}
In angular momentum space, the convolution operation reduces to a simple product, $[F_1\star F_2]_J=H^{-d-1}[F_1]_J\times [F_2]_J$. Using this, the Dyson series in \eqref{eq:dyson_series} can be resummed into (see \eg \cite{Chakraborty:2023qbp})
\begin{align}
[G_{\phi}]_J=\dfrac{H^{d+1}}{J(J+d)H^2+m_\phi^2-\frac{\lambda^2}{4}H^{-d-1}[G_{\sigma^2}]_J}\,. \label{eq:2pt_scalar_Jspace}
\end{align}
In summary, we have obtained a one-loop Dyson-resummed formula for $[G_{\phi}]_J$, which is valid across the entire complex angular momentum plane. 

To derive the Wilson coefficients, we first switch to the complex variable $p^2=J(J+d)H^2$, by setting 
\begin{align}
\label{substitution}
    J_+(p^2)=-\frac{d}{2}+\sqrt{p^2/H^2+d^2/4}\,,
\end{align}
thereby generating an analytic function in the $p^2-$plane,  
\begin{align}
    [G_{\phi}]_{p^2}\equiv [G_{\phi}]_{J_+(p^2)}\,.
\end{align}
Notice that the choice of branch in $J_+(p^2)$ yields a simpler analytic structure for the resulting two-point function $[G_{\phi}]_{p^2}$ than the alternative negative branch solution, $J_-(p^2)=-\frac{d}{2}-\sqrt{p^2/H^2+d^2/4}$. In particular, our choice (the positive branch) effectively removes all the singularities of $[G_{\sigma^2}]_J$ in \eqref{eq:2pt_scalar_Jspace} from the first Riemann sheet of the $p^2-$plane\footnote{Note that the apparently different analytic structures in the $J-$ and $p^2-$planes do not conflict with the uniqueness theorem. Consider the map back to $J-$space given by
\begin{align}
    \widetilde{[G_{\phi}]_J}\equiv [G_{\phi}]_{J_+(J(J+d)H^2)} \ .
\end{align}
This new function has no poles off the real axis and is thus different from the original function $[G_{\phi}]_J$. Nevertheless, Carlson's theorem is not violated because $\widetilde{[G_{\phi}]_J}$ presents a discontinuity, unlike the original function $[G_{\phi}]_J$, across the entire vertical line $\text{Re} J=-d/2$, which divides the analyticity region into two disjoint half-planes. The uniqueness theorem only implies $\widetilde{[G_{\phi}]_J}=[G_{\phi}]_J$ over the right half-plane $\text{Re} J>-d/2$ (across which neither function has any poles), while it allows them to be different in the left half-plane. In fact, for $\text{Re} J<-d/2$, we have $\widetilde{[G_{\phi}]_J}=[G_\phi]_{-d-J}$.}. The remaining singularities of $[G_{\phi}]_{p^2}$ all lie on the negative real axis, consisting of a branch cut across $p^2\in (-\infty,-d^2H^2/4)$, associated with the square root in \eqref{substitution}, as well as a simple pole at $p^2=-m_{\phi}^2$. Note that this is precisely the analytic structure implied by the K\"all\'en--Lehmann representation. 

To obtain the Wilson coefficients $c_n$, as per our definition \eqref{eq:scalarEFTexpansion}, we match the EFT expansion of the two-point function with the one-loop UV completion in Eq.~\eqref{eq:2pt_scalar_Jspace}, by solving the following equation order by order in $p^2$: 
\begin{align}
\label{eq:eft_match}
    \sum_{k=0}^\infty (-1)^{k+1}c_k\,p^{2k}&=-\dfrac{\lambda^2 }{4H^{d+1}}[G_{\sigma^2}]_{J_+(p^2)}\\ \nn
    &=-\dfrac{\lambda^2}{4H^{d+1}}\sum_{n=0}^{\infty}\dfrac{r_n}{J(p^2)-J_n}-\dfrac{\lambda^2}{4 H^{d+1}}\sum_{n=0}^{\infty}\sum_{\pm}\dfrac{r^\pm_n}{J(p^2)-J_n^{\pm}}+\text{boundary} \, .
\end{align}
As explained above, the boundary term on the RHS vanishes for $d<3$ as the contour is taken to infinity. At $d=3$ the required subtraction is given by the mass counterterm, so it does not affect the Wilson coefficients $c_{k\geq1}$ considered below. For $d=5$, one needs a wavefunction-renormalization counterterm and $c_1$ becomes scheme dependent. More generally, for $d\geq5$, the Wilson coefficients $c_k$ with $1\leq k\leq \lfloor (d-3)/2\rfloor$
are renormalization-scheme dependent.

The contribution from the $n-$th pole in each tower to the $k-$th order Wilson coefficient, hereafter denoted by $c_k^{(J_n)}$ and $c_k^{(J^\pm_n)}$, can be extracted using appropriate dispersion relations for the summands in \eqref{eq:eft_match}, which yield 
\begin{align}
    c_k^{(J_n)} &=\dfrac{(-1)^k\,\lambda^2}{8 \pi i \, H^{d+1}}\int_{-\infty}^{-d^2H^2/4}\,\dfrac{\mathrm{d}p^2}{(p^2)^{k+1}}\,\text{Disc}_{p^2}\left[\dfrac{r_n}{J(p^2)-J_n}\right]\,,\\ \nn
     c_k^{(J^\pm_n)} &=\dfrac{(-1)^k \lambda^2}{8\pi i \, H^{d+1}}\int_{-\infty}^{-d^2H^2/4}\,\dfrac{\mathrm{d}p^2}{(p^2)^{k+1}}\,\text{Disc}_{p^2}\left[\dfrac{r^\pm_n}{J(p^2)-J^\pm_n}\right]\,.
\end{align}
The right-hand sides involve integrals over the discontinuity of the square root branch cut present in $J(p^2)$, and $r_n$ and $r_n^\pm$ are the residues at the corresponding poles given by \eqref{eq:res_r} and \eqref{eq:res_r_pm} respectively. The above integrals can be carried out analytically, yielding
\begin{align}
    c_k^{(J_n)} &=\dfrac{\lambda^2 (2k)! }{4\,d\,k! \, H^{d+1}}\dfrac{r_n}{(d\,H)^{2k}}\, _2\tilde{F}_1\left(1,k+\frac{1}{2};k+2;-\frac{8 n (d+2
   n)}{d^2}\right)\,,\nn\\
   c_k^{(J^\pm_n)} &=\dfrac{\lambda^2\,(2k)!}{4\,d\,k! \, H^{d+1}}\dfrac{r_n^\pm}{(d\,H)^{2k}}\,\, _2\tilde{F}_1\left(1,k+\frac{1}{2};k+2;-\frac{8 (n\mp i \mu ) (d\mp 2 i
   \mu +2 n)}{d^2}\right)\,.
   \label{eq:cn_exact}
\end{align}
Finally, the total Wilson coefficient is given by
\begin{align}
    c_k=\sum_{n=0}^\infty c_k^{(J_n)}+\sum_{n=0}^\infty \sum_{\pm}\,c_k^{(J_n^\pm)}\,. \label{eq:ck_sum}
\end{align}
We were unable to obtain closed-form expressions for an arbitrary integer $k$, but, for the first few coefficients,  $0\leq k\leq 4$, the sum over $n$ can be performed analytically and yields
\begin{align}
\label{eq:c1_exact}
    c_1 &=-\dfrac{\lambda^2}{2H^{5-d}}\frac{\pi ^{-\frac{1}{2}-\frac{d}{2}} 2^{-d-1-2 i \mu} \cot \left(\frac{1}{2} \pi  (d+2 i \mu )\right)
   }{d (d+2 i \mu )^3 }\Gamma\left[\bgm -i \mu,-i \mu ,\frac12-\frac{d}{2}-i\mu\\
        -\frac{d}{2}-i\mu,1-\frac{d}{2}-2i\mu \edm\right]\\ \nn
&\times \, _6F_5\left[\bgm \frac{d}{2},\frac{1}{2}+i \mu ,\frac{d}{2}+i \mu ,\frac{d}{2}+i \mu ,\frac{d}{2}+i \mu ,\frac{d}{2}+2 i \mu\\
        1+i
   \mu ,\frac{1}{2}+\frac{d}{2}+i \mu,1+\frac{d}{2}+i \mu ,1+\frac{d}{2}+i \mu,1+2 i \mu\edm;1\right]\,+(\mu\to -\mu)+c_1^{\text{non-pert.}}\,,\\ \nn
   &\\ 
  \label{eq:c2_exact}
  c_2 &=\dfrac{\lambda^2\pi ^{-\frac{d}{2}-\frac{1}{2}} 2^{-2-d-2 i \mu}  }{2d^3\,H^{7-d}}\cot
   \left(\frac{1}{2} \pi  (d+2 i \mu )\right)\,\Gamma\left[\bgm
-1-i\mu,\,
-i\mu,\,
-\frac12-\frac d2-i\mu\\
-1-\frac d2-i\mu,\,
-\frac d2-2i\mu
\edm\right] \\ \nn
   &\times \left(-\frac{d}{(d+2+2 i \mu)^4} \, _7F_6\left[\scriptsize\bgm 1+\frac{d}{2},\frac{3}{2}+i \mu ,1+\frac{d}{2}+i \mu ,1+\frac{d}{2}+i \mu,1+\frac{d}{2}+i \mu\,,1+\frac{d}{2}+i \mu\,, 1+\frac{d}{2}+2i \mu\\
        2+i
   \mu \,,\frac{3}{2}+\frac{d}{2}+i \mu\,,2+\frac{d}{2}+i \mu,2+\frac{d}{2}+i \mu,2+\frac{d}{2}+i \mu\,,2+2 i \mu\edm;1\right]\right. \\ \nn
   &\left. +\frac{8 (\mu -i) (1+d+2 i \mu) (\mu -i d)}{(d+2 i \mu )^4 (d+2+2 i \mu)
   (d+4 i \mu )} {}_7F_6\left[\scriptsize\bgm \frac{d}{2},\frac{1}{2}+i \mu ,\frac{d}{2}+i \mu ,\frac{d}{2}+i \mu,\frac{d}{2}+i \mu\,,\frac{d}{2}+i \mu\,, \frac{d}{2}+2i \mu\\
        1+i
   \mu \,,\frac{1}{2}+\frac{d}{2}+i \mu\,,1+\frac{d}{2}+i \mu,1+\frac{d}{2}+i \mu,1+\frac{d}{2}+i \mu\,,1+2 i \mu\edm;1\right]\right)\\ \nn
   &+(\mu\to -\mu)+c_2^{\text{non-pert.}}\,,
\end{align}
where the explicit expressions are shown only for the contributions that originate from the upper and lower towers of poles, at $J=J_n^\pm$. In Appendix \ref{ap:wilson_coef}, we provide explicit expressions for the non-perturbative contributions, $c_{1,2}^\text{non-pert.}$, as well as for the higher-order coefficients $c_3$ and $c_4$. We observe that, independently of the coefficient order $k$, the contribution from the middle tower is exponentially suppressed\footnote{Therefore $\sum_n c_k^{(J_n)}$ cannot induce curvature corrections (\textit{analytic} in $H^2/M_\sigma^2$) to the flat space Wilson coefficients $c^{\text{flat}}_k$ \eqref{eq:flat_cs}. Such corrections originate exclusively from the upper and lower towers, \ie, the second term in \eqref{eq:ck_sum}. } in the large mass limit, \ie, $c_k^{(J_n)}\propto \exp(-2\pi\mu)$.

In Fig.~\ref{fig:wilson-coefficients-HK-KL}, the first four (normalised) Wilson coefficients $c_i$ are plotted against $\mu$. As one would expect, each curve asymptotes to the flat space result in the large mass regime, which is given by \cite{tHooft:1978jhc,Schwartz:2013pla} 
\begin{align} \label{eq:flat_cs}
    c_k^\text{flat}=\dfrac{\lambda^2}{32\pi^2}\dfrac{1}{M_\sigma^{2k}}\dfrac{1}{k}\dfrac{\Gamma^2(k+1)}{\Gamma(2k+2)}\,,
\end{align}
in three spatial dimensions. The flat-space limit provides a non-trivial consistency check of the one-loop computation. As seen in the expressions above, the contribution to the $k-$th Wilson coefficient from each pole is proportional to $1/H^{2k}$ even at large masses $\mu \gg 1$. This scaling behaviour follows from expanding the square root in Eq.~\eqref{substitution}. The sum over poles can reproduce the flat space scaling $1/M_\sigma^{2k}$ only when a non-trivial cancellation occurs. Indeed, two special features in \eqref{eq:ck_sum} are crucial for this. The first property is the sign of $c_k^{J_n^+}+c_k^{J_n^-}$, which changes from negative to positive as $n$ increases above a critical integer of order ${\cal O}(\mu)$. The second required property is the slow convergence of the series itself, implying the necessity of summing over a large number of terms, $N\gg {\cal O}(\mu)$, before reaching a reliable estimate of $c_k$. Therefore, several positive and negative contributions were allowed to cancel in the sum, up to a residual part of order $(H/M_\sigma)^{2k}$ that accounts for the flat-space limit of $c_k$. In Fig.~\ref{fig:wilson-coefficients-HK-KL}, we see that at small $\mu$, curvature corrections become important. In Section \ref{sec:heat_kernel} we compute these corrections perturbatively in $H/M_\sigma$ using the heat-kernel method and see agreement with the exact results for the Wilson coefficients $c_n$ for $1\leq n\leq 4$. 

\subsection{Higher order amplitudes and higher loops}
\label{sec:quartic-two-loop}

Our present discussion has focussed on the two-point function, and it is desirable to see what happens to higher N-point functions, and also what happens at higher loop order. 
In fact, there is a simple two-loop example for which we can
make direct use of the one-loop result of Section~\ref{sec:oneloop_uv}. Consider the following quartic interactions
(instead of Eq.~\eqref{eq:one-loopexample}) 
\begin{equation}
 {\cal L}_I=\sqrt{g}\left(\frac{\lambda_1}{2!\,2!}\phi^2\sigma^2
                         +\frac{\lambda_2}{4!}\sigma^4\right).
 \label{eq:quartic-interactions}
\end{equation}
Like the earlier examples, there is no heavy-light loop mixing, so we can directly construct the Wilsonian effective action as in Eq.~\eqref{eq:EuclideanPISeff}, by integrating the heavy field into two-loop order giving the following:
\ba
 S_{\mathrm{EFT}}[\phi]& =& S_{\mathrm{UV}}[\phi,0]
 +\frac{\hbar}{2}\Tr\log{\cal D}
 +\frac{\hbar^2\lambda_2}{8}\int\d^{d+1}x\,\sqrt{g(x)}\,
 G_\sigma(X,X;\phi)^2\,,
 \label{eq:quartic-background}
\ea
where ${\cal D}=-\nabla^2+M_\sigma^2+\lambda_1\phi^2/2$ and
$G_\sigma(X,Y;\phi)$ is its Green's function, with
$G_\sigma(X,Y;0)=G_\sigma(X,Y)$ and we displayed the
loop factors of $\hbar$ explicitly. 

The field dependent Green's function can be determined perturbatively in powers of the field by interating its equation of motion
\be
[-\nabla^2+M_\sigma^2+\lambda_1\phi^2/2] G_\sigma(X,Y;\phi) = \frac{1}{\sqrt{g(x)}}\delta^{d+1}(x-y) \, ,
\ee
and rewriting it as
\be
G_\sigma(X,Y;\phi) = G_\sigma(X,Y) -\frac{\lambda_1}{2}\int \d^{d+1} z \sqrt{g(z)} G_\sigma(X,Z) \phi(Z)^2 G_\sigma(Z,Y;\phi) \, ,
\ee
which gives to leading non-trivial order in the coincidence limit 
\begin{equation}
 G_\sigma(X,X;\phi)=G_\sigma(X,X) -\frac{\lambda_1}{2}\int\d^{d+1}y\,\sqrt{g(y)}\,  G_\sigma(X,Y)^2\phi^2(Y)+{\cal O}(\phi^4)\,.
 \label{eq:quartic-propagator}
\end{equation}
Substituting this in the above effective action, and ignoring the tadpole term, $G_\sigma(X,X)$, we generate a contribution to the two loop effective action of the form
\be
 S_{\mathrm{EFT}}\supset
 \frac{\hbar^2\lambda_1^2\lambda_2}{32} \int \d^{d+1} x \sqrt{g(x)} \left( \int\d^{d+1}y\,\sqrt{g(y)}\,  G_\sigma(X,Y)^2\phi^2(Y)  \right)^2 \, ,
\ee
which is a quartic interaction. Similarly from expanding $\frac{\hbar}{2}\Tr\log{\cal D}$ we obtain the one-loop contribution
\be
 S_{\mathrm{EFT}}\supset -\frac{\hbar\lambda_1^2}{16} \int\d^{d+1}x\,\sqrt{g(x)}\, \phi^2(X) \int\d^{d+1}y\,\sqrt{g(y)}\,
 G_\sigma(X,Y)^2\phi^2(Y)\,.
\ee
Structurally this two loop contribution is like the one-loop construction computed in Section~\ref{sec:oneloop_uv} squared and in fact we can use that result to obtain its form. We previously defined
\begin{equation}
 \sum_{k=0}^\infty (-1)^{k+1}c_k\,p^{2k}=-\dfrac{\lambda^2 }{4H^{d+1}}[G_{\sigma^2}]_{J_+(p^2)} \, ,
\end{equation}
where the $c_k$ are those of Eq.~\eqref{eq:ck_sum}. 
Rewriting this in position space we have
\be
 \sum_{k=0}^\infty c_k\,\Box^{k} \frac{1}{\sqrt{g(x)} }\delta^{d+1}(x,y) = \frac{\lambda^2}{4}G_{\sigma^2}(X,Y) \, .
\ee
 Recalling also that $G_{\sigma^2}(X,Y) = 2 G_{\sigma}(X,Y)^2$
 we then infer straightforwardly that 
\begin{equation}
 \frac{\lambda^2}{2}\int\d^{d+1}y\,\sqrt{g(y)}\,
 G_\sigma(X,Y)^2 f(Y)
 =\sum_{k=0}^\infty c_k\Box^k f(X)\,,
 \label{eq:quartic-bubble}
\end{equation}
The coefficient $c_0$ is divergent, but can be renormalized into a local $\phi^4$ interaction together with a renormalisation of $\lambda_1$,  and so we may regard $c_0$ as a finite subtraction constant which is most conveniently set to zero.
We thus obtain the following two loop contribution to the effective action written as a derivative expansion
\begin{equation}
 S_{\mathrm{EFT}}\supset
 \frac{\hbar^2\lambda_1^2\lambda_2}{8\lambda^4}
 \int\d^{d+1}x\,\sqrt{g(x)}\,
 \left(\sum_{k=0}^\infty c_k\Box^k\phi^2\right)^2\,.
 \label{eq:quartic-square}
\end{equation}
After integration by parts and including the one-loop contribution we obtain
\begin{equation}
 S_{\mathrm{EFT}}\supset
 -\frac{\hbar\lambda_1^2}{8\lambda^2}
 \int\d^{d+1}x\,\sqrt{g(x)}\,
 \sum_{k=0}^{\infty}\beta_k\phi^2\Box^k\phi^2\,,
 \label{eq:quartic-action}
\end{equation}
where
\be
\beta_k=c_k-\frac{\hbar\lambda_2}{\lambda^2}
\sum_{j=0}^{k}c_jc_{k-j}\,.
\ee
The coefficients $\beta_k$ encode the derivative expansions of a particular one-loop and two-loop contribution to the 4 point function, but they are completely determined by the coefficients $c_k$ which determine the derivative expansion of the one-loop correction to the two-point function. As such, their overall properties are inherited; specifically, for $k \ll N_*$ the $\beta_k$ are dominated by the Minkowski result with typical ratios
\be
\left|\frac{\beta_k}{\beta_{k+1}} \right| \sim \Lambda^2 \, , \quad k \ll N_*
\ee
whereas for large $k$ the de Sitter exponentially suppressed contributions dominate over the Minkowski ones which gives $H$ suppressed ratios with limit (see Eq.~\eqref{eq:largeorderck})
\begin{align}
\lim_{k \rightarrow \infty} \left|\frac{\beta_k}{\beta_{k+1}}\right| = \left(\frac{d H}{2}\right)^2  \, .
\end{align}
This example nicely illustrates that the same fundamental breakdown of the derivative expansion occurs in the 4pt function, where it is definitely not removable with a field redefinition. 

Note that at large $k$ the $c_k$ have a single exponential suppression of $e^{-2\pi M_\sigma/H}$, accompanied by a power-law
enhancement of $(2\Lambda/dH)^{2k}$ relative to their Minkowski values. Naively, we might expect the two-loop contribution to be suppressed as $e^{-4\pi M_\sigma/H}$. However, this is not the case because the sum over $j$ mixes low and high orders in such a way that only one of the two factors in $c_jc_{k-j}$ needs to be exponentially suppressed. For example it receives a contribution from $c_{k-1}c_1$. Consequently, for both the one-loop and two-loop contributions at large $k$, we have, up to algebraic prefactors, 
\be
\frac{\beta_k}{\beta_k^{\rm flat}}
\sim e^{-2\pi M_\sigma/H}
\left(\frac{2\Lambda}{dH}\right)^{2k}
= e^{-\pi\Lambda/H}
\left(\frac{2\Lambda}{dH}\right)^{2k}\,,
\ee
where $\Lambda=2M_\sigma$.

\subsection{Field dependence of non-perturbative contributions}
\label{nonpertfielddependence}

The preceding calculations were perturbative in $\phi$ and thus miss an intriguing feature of EFTs in de Sitter/sphere which is that the non-perturbative contributions are themselves $\phi$ dependent. Let us return to the simple UV theory with cubic interaction \eqref{eq:one-loopexample}. In this case, the one-loop contribution from the heavy field to the Wilsonian effective action is 
\begin{align}
S_{\text{EFT}}^{\rm 1-loop}=\frac{\hbar}{2}\Tr\log{\cal D}\,,
\end{align}
where ${\cal D}=-\nabla^2+M_\sigma^2+\lambda\phi$. The first functional derivative is
\be
\frac{\delta S_{\text{EFT}}^{\rm 1-loop}}{\delta \phi(x)} = \frac{\hbar \lambda}{2} G_{\sigma}(X,X;\phi)\,,
\ee
where $G_{\sigma}(X,Y;\phi)$ is the propagator in the presence of a background field 
\be
[-\nabla^2+M_\sigma^2+\lambda\phi(x)]G_{\sigma}(X,Y;\phi)=\frac{1}{\sqrt{g(x)}}\delta^{d+1}(x,y) \, .
\ee
If we perform a second functional differentiation and account for the field dependence of the propagator, we obtain
\be 
\label{eq:nonpert1}
\frac{\delta^2 S_{\text{EFT}}^{\rm 1-loop}}{\delta \phi(x) \delta \phi(y)} = \frac{\hbar \lambda}{2}\frac{\delta}{\delta \phi(y)} G_{\sigma}(X,X;\phi) = -\frac{\hbar \lambda^2}{2} \left(G_{\sigma}(X,Y;\phi) \right)^2 \, .
\ee
When $\phi=0$ the RHS is precisely the vacuum bubble contribution to the self-energy computed in real space for which we identify
\be
\left(G_{\sigma}(X,Y;0) \right)^2 = \frac{1}{2} G_{\sigma^2}(X,Y) = \frac{2}{\lambda^2} \sum_{k=0}^{\infty} c_k \Box_x^k \frac{1}{\sqrt{g(x)}}\delta^{d+1}(x,y)
\ee
using the derivative expansion. The key difference from \eqref{eq:nonpert1} is that we are dealing with a propagator with a field dependent effective mass squared $M_{\sigma}^2 + \lambda \phi(x)$. However, if we work within the context of the derivative expansion of the effective action, as we shall do in the later heat kernel Section~\ref{sec:heat_kernel}, then to lowest non-trivial order in derivatives the computation of $\left(G_{\sigma}(X,Y;\phi) \right)^2$ is the same as that of $\left(G_{\sigma}(X,Y;0) \right)^2$ with the replacement $M_{\sigma}^2 \rightarrow M_{\sigma}^2 + \lambda \phi(x)$. In other words, 
\be
\frac{\delta^2 S_{\text{EFT}}^{\rm 1-loop}}{\delta \phi(x) \delta \phi(y)} =- \hbar \sum_{k=0}^{\infty} C_k(\phi) \Box_x^k \frac{1}{\sqrt{g(x)}}\delta^{d+1}(x,y) + \dots
\ee
where 
\be
C_k(\phi) =c_k |_{M_{\sigma}^2 \rightarrow M_{\sigma}^2 + \lambda \phi(x)} \, .
\ee
As we will establish in the next section, the Wilson coefficients $c_k$ have an exponentially suppressed dependence on the mass for large $k$ when the non-perturbative contributions dominate over the flat space contribution
\begin{align}
\label{eq:cklimit}
c_k \sim \frac{d\,\Gamma\left(\frac d4\right)^4}
{128\pi^{(d-3)/2}\Gamma\left(\frac d2\right)^3}
\frac{\lambda^2 H^{d-3}\mu^{d-2}}{k^{3/2}}
\left(\frac{2}{dH}\right)^{2k}
e^{-\frac{2\pi}{H}\sqrt{M_{\sigma}^2-(dH/2)^2}}
\, .
\end{align}
We thus infer that at leading non-trivial order in the derivative expansion of the field $\phi$ the Wilsonian effective action will pick up non-perturbative field dependent contributions of the schematic form
\be
\label{eq:nonpert3}
S_{\text{EFT}}^{\rm 1-loop} \sim \int \d^{d+1}x \sqrt{g(x)} \left( A(\phi)+\frac{\hbar}{2} \sum_{k=1}^{\infty} C_k(\phi) \nabla^{\mu}\phi \nabla_{\mu} \Box^{k-1}  \phi + \dots \right) \, . 
\ee
where $A''(\phi)=-\hbar C_0(\phi)$. Although $c_0$ is infinite before renormalisation, the counterterm needed to remove it is independent of $M_{\sigma}$, hence the field dependence of $C_0(\phi)$ is finite.
Here the field dependent coefficients behave at large $k$ as 
\be
C_k(\phi) \sim
\frac{d\,\Gamma\left(\frac d4\right)^4}
{128\pi^{(d-3)/2}\Gamma\left(\frac d2\right)^3}
\frac{\lambda^2 H^{d-3}}{k^{3/2}}
\left(\frac{2}{dH}\right)^{2k}
\left(\frac{M_\sigma^2+\lambda\phi}{H^2}
-\frac{d^2}{4}\right)^{\frac{d-2}{2}}
e^{-\frac{2\pi}{H}\sqrt{M_\sigma^2+\lambda\phi-(dH/2)^2}}
\, .
\ee
We stress that \eqref{eq:nonpert3} is not the full answer since there are additional terms that come from high derivatives of the effective mass, but \eqref{eq:nonpert3} represents a class of interactions in the effective theory that are not removable by field redefinitions and no other contributions can cancel those.
Identifying $\Lambda=2M_{\sigma}$ this form is consistent with the proposed EFT expansion \eqref{eq:sphereNDA} where
\be
{\cal F}\left(\frac{\phi}{\Lambda^{(d-1)/2}}\right)=\sqrt{1+\frac{4\lambda\phi}{\Lambda^2}-d^2 \frac{H^2}{\Lambda^2}}=1+\sum_{\substack{n,k\geq 0\\n+k\geq 1}}
f_{n,k}
\left(\frac{(4\pi)^{(d+1)/4}\phi}{\Lambda^{(d-1)/2}}\right)^n
\left(\frac{H^2}{\Lambda^2}\right)^k
\,,
\ee
which admits a double expansion in field and curvature
\be
f_{n,k}=
\frac{(-1)^{n+1}\Gamma\left(n+k-\frac12\right)d^{2k}}
{2\sqrt{\pi}\,n!\,k!}
\left(\frac{4\lambda}{(4\pi)^{(d+1)/4}\Lambda^{(5-d)/2}}\right)^n
\,.
\ee
These exponential contributions can be more easily understood in the heat kernel calculation as the contribution of additional saddles on the sphere.

\section{Positivity Bounds for Scalar and Vector EFTs} \label{sec:bounds}

\subsection{EFT sum rules and positivity bounds}
\label{section:EFTsumrules}
In this section, we focus on the quadratic EFTs \eqref{eq:scalarEFTexpansion} and \eqref{eq:Gauge_action_pref} which respectively describe the low-energy two-point function of a scalar $\phi$ and a Proca vector field $A^\mu$, both in the dS complementary series. 
We assume these EFTs can be UV-completed into unitary, local, and dS-invariant QFTs that include additional heavier degrees of freedom belonging to the principal series. Using the dispersion relations we established for the inverse of partial waves in Section \ref{section:1PIEFT}, we derive a set of sum rules for these EFTs' Wilson coefficients, from which a series of two-sided positivity bounds will follow. 
\\

\noindent\textbf{Two-point functions in the EFT.}
Using the scalar EFT action \eqref{eq:scalarEFTexpansion}, we already computed the two-point function of $\phi$ in \eqref{eq:partialwavetwopoint} at low angular momenta. Here we proceed with a similar calculation using the (quadratic) Proca field EFT,  
\begin{align}
\label{eq:Gauge_action_pref}
    S_\text{EFT}&=\int \mathrm{d}^{d+1}x\,\sqrt{g(x)}\left(\dfrac{1}{4}\,F_{\mu\nu}F^{\mu\nu}+\dfrac{1}{2}m_A^2 A_\mu A^\mu +\dfrac{1}{2}\delta m_A^2\,A_\mu A^\mu\right.\\ \nn
    &\quad \left. -\dfrac{1}{2}\sum_{n=1} a_n\,A^\mu\,[\hat{{\cal D}}^n]_{\mu\nu}A^\nu-\dfrac{1}{2}\sum_{n=0}b_n (\nabla_\mu A^\mu)\Box^n\,(\nabla_\nu A^\nu)\right)\,,
\end{align}
where we have defined the tensor operator
\begin{align}
    \hat{{\cal D}}_{\mu\nu}\equiv g_{\mu\nu}\Box-\nabla_{\nu}\nabla_\mu\,,
\end{align}
which is raised to higher powers by appropriate contractions of the indices, \ie
\begin{align}
    [\hat{{\cal D}}^n]_{\mu\nu}\equiv\hat{{\cal D}}_{\mu\alpha_1}\hat{{\cal D}}^{\alpha_1}_{\,\,\,\,\alpha_2}\dots \hat{{\cal D}}_{\alpha_{n-1}\nu}\,.
\end{align}
We have also included a mass counterterm $\frac{1}{2}\delta m_A^2 A^2$ in the action. 
Notice that the first and fourth terms in the above Lagrangian are the only quadratic building blocks invariant under the $U(1)$ gauge symmetry, $A_\mu\to A_\mu+\nabla_\mu \alpha$. For the moment, we do not assume such symmetry and consider the most general form of the Proca field EFT at the quadratic level. We return to the Euler-Heisenberg EFT, which has a $U(1)$ gauge symmetry, in Section \ref{sec:scalarqed}. 

At small angular momentum, $J(J+d)\ll \Lambda^2/H^2$, the longitudinal and transverse components of the two-point function in $J$ space simplify to
\begin{align}
\nn
    [G_A^\perp]_J &\overset{\text{EFT}}{=} \dfrac{H^{d+1}}{J(J+d)H^2+(d-1)H^2+m_A^2+\delta m_A^2-\sum_{n=1}\,(-1)^n\,a_n\,[J(J+d)+(d-1)]^n\,H^{2n}}\,,\\ 
    [G_A^	\|]_J  &\overset{\text{EFT}}{=}\dfrac{H^{d+1}}{m_A^2+\delta m_A^2-\sum_{n=0}(-1)^n b_n\,[J(J+d)]^{n+1} H^{2(n+1)}}\,.
\end{align}
Note that all the Wilson coefficients $a_{n}$ drop out from $[G_A^{\|}]_J$ because $\hat{{\cal D}}_{\mu\nu}$ is a transverse projector, namely $\hat{{\cal D}}_{\mu\nu}\,\partial^\mu \psi=0$, for any scalar $\psi$. 
As can be seen from the above expressions, $[G_A^\perp]_J$ and $[G_A^{\|}]_J$ are organized as series expansions in powers of $p^2+(d-1)H^2$ and $p^2$, respectively. Therefore, $a_n$---the coefficients of the $U(1)$-symmetric EFT operators---are encoded in the Taylor expansion of the two-point function around the fiducial point $p^2=(1-d)H^2<0$. By contrast, $b_n$---the coefficients of the non-gauge-invariant operators---can be read off from the power series of the vector two-point function around the origin, $p^2=0$.  
\\

\noindent\textbf{Sum rules for Wilson coefficients.} We have all the necessary ingredients to derive a set of sum rules for the Wilson coefficients $\lbrace c_n\rbrace$ and $\lbrace a_n,b_n\rbrace$. Since $c_{0}$ is degenerate with the mass and $(c_1,a_1)$ with the wavefunction counterterms, we focus exclusively on the remaining coefficients, which can be expressed in terms of the corresponding spectral densities and the wavefunction normalisation factors of the CDD poles as
\begin{align}
\nn
(\text{scalar EFT})\qquad
c_n
&=
\frac{\tilde Z_\phi}{(m_{0,\phi}^2)^{\,n+1}}
+
\int_{d^2H^2/4}^{\infty}
\mathrm{d}m^2\,
\frac{\tilde\rho_S(m^2)}{m^{2n+2}}\,,
\qquad (n\geq 2)\,,
\\ \nn
(\text{vector EFT--transverse})\qquad
a_n
&=
\frac{\tilde Z_T}{(m_{0,T}^2)^{\,n+1}}
+
\int_{(\frac d2-1)^2H^2}^{\infty}
\mathrm{d}m^2\,
\frac{\widetilde\rho_T(m^2)}{m^{2n+2}}\,,
\qquad (n\geq 2)\,,
\\ \label{eq:sumrules}
(\text{vector EFT--longitudinal})\qquad
b_n
&=
\frac{\widetilde Z_L}{(m_{0,L}^2)^{\,n+2}}
+
\int_{d^2H^2/4}^{\infty}
\mathrm{d}m^2\,
\frac{\widetilde\rho_L(m^2)}{m^{2n+4}}\,,
\qquad (n\geq 1)\,.
\end{align}

\noindent\textbf{Positivity bounds.} 
The above sum rules yield an infinite set of inequalities that the EFT coefficients must satisfy. In what follows, we only discuss the simplest instances of such bounds, along the lines of \cite{AndrewTalk3, Lee:2025kgs}. We will also absorb the potential CDD poles into the continuum, and assuming they are parametrically close to the branch points (\ie, $m_{0,\phi}\sim m_{0,L}\sim dH/2$ and $m_{0,T}\sim (d/2-1)H$), the lower limits of the above spectral integrals will be approximately considered unchanged. 

The positivity of the spectral densities immediately translates into that of the Wilson coefficients, \ie 
\begin{align}
    &c_n>0\quad(n\geq 2)\,,\\ \nn
    & a_n>0\quad(n\geq 2)\,,\\ \nn
    & b_n>0\,.
\end{align}
In addition, since the domains of the spectral integrals in \eqref{eq:sumrules} are bounded from below, the coefficients must satisfy a set of monotonicity conditions, which, together with the above positivity properties, become
\begin{align}
   & 0<\dfrac{c_{n+1}}{c_n}\left(\dfrac{d^2 H^2}{4}\right)\leq 1\,\qquad (n\geq 2)\,,\\ 
   \label{vtransbound}
   & 0<\dfrac{a_{n+1}}{a_n}\left(\left(\frac{d}{2}-1 \right)^2 H^2\right)\leq 1\,\qquad (n\geq 2)\,,\\ 
   & 0<\dfrac{b_{n+1}}{b_n}\left(\dfrac{d^2 H^2}{4}\right)\leq 1\,.
\end{align}
Finally, the Cauchy--Schwarz inequality imposes extra non-linear constraints, which read 
\begin{align}
    c_{n}^2\leq c_{n-1}c_{n+1}\,,\qquad a_{n}^2\leq a_{n-1}a_{n+1}\,,\qquad b_{n}^2\leq b_{n-1}b_{n+1}\,,
    \label{eq:eft-cauchy-schwarz}
\end{align}
and, combined with the linear bounds above, can be recast as the following two-sided bounds
\begin{align}
\label{eq:pbounds}
    & \left(\dfrac{c_{n+1}}{c_n}\right)^2\leq\dfrac{c_{n+2}}{c_n}\leq \dfrac{4}{d^2 H^2}\,\dfrac{c_{n+1}}{c_n}\,,  \nn \\
    & \left(\dfrac{a_{n+1}}{a_n}\right)^2\leq\dfrac{a_{n+2}}{a_n}\leq \dfrac{1}{(\frac{d}{2}-1)^2 H^2}\,\dfrac{a_{n+1}}{a_n}\,, \nn \\ 
    & \left(\dfrac{b_{n+1}}{b_n}\right)^2\leq\dfrac{b_{n+2}}{b_n}\leq \dfrac{4}{d^2 H^2}\,\dfrac{b_{n+1}}{b_n}\,.
\end{align}
Similar bounds also apply to the analogous EFTs in flat space, namely
\begin{align}
    & \left(\dfrac{c_{n+1}}{c_n}\right)^2\leq\dfrac{c_{n+2}}{c_n}\leq \dfrac{1}{\Lambda^2}\,\dfrac{c_{n+1}}{c_n}\,,\nn \\ 
    & \left(\dfrac{a_{n+1}}{a_n}\right)^2\leq\dfrac{a_{n+2}}{a_n}\leq \dfrac{1}{\Lambda^2}\,\dfrac{a_{n+1}}{a_n}\,,\nn \\ 
    & \left(\dfrac{b_{n+1}}{b_n}\right)^2\leq\dfrac{b_{n+2}}{b_n}\leq \dfrac{1}{\Lambda^2}\,\dfrac{b_{n+1}}{b_n}\,,
\label{eq:Minkbounds}
\end{align}
which are different from their dS cousins only in their dependence on the cutoff scale $\Lambda$.  

\begin{figure}[!ht]
    \centering
    \includegraphics[width=0.55\textwidth]{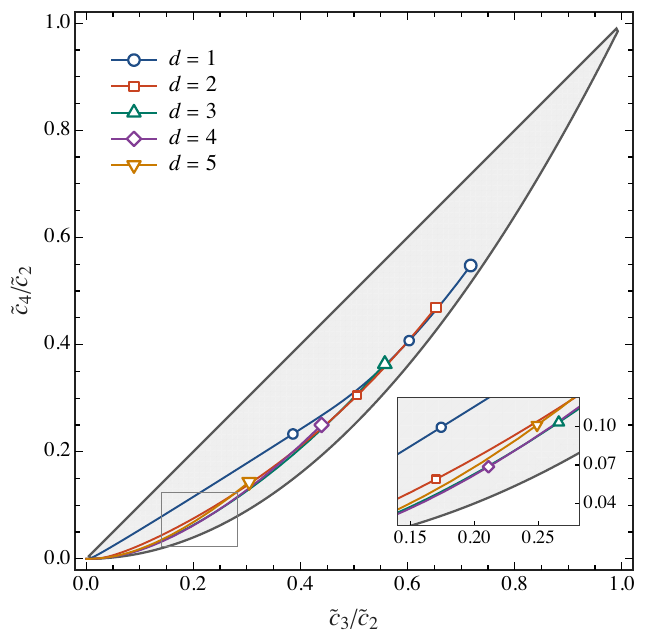}
    \caption{Positivity region for the first three normalized Wilson coefficients $\tilde c_n \equiv \lambda^{-2} M_\sigma^{-d+5} (dH/2)^{2n-2}c_n $ in the
    $( \tilde{c}_3/ \tilde{c}_2, \tilde{c}_4/ \tilde{c}_2)$ plane. The shaded region is implied by
    positivity, monotonicity, and the Cauchy–Schwarz inequalities obeyed by the moments of the K\"all\'en--Lehmann spectral density. The coloured curves show the Wilson coefficients  obtained by numerically evaluating the moments of the exact de Sitter Källén--Lehmann spectral density for the composite operator $\sigma^2$, given in~\cite{Loparco:2023rug}, for different spatial dimensions $d$, as
    $H/M_\sigma$ is varied while keeping $M_\sigma>dH/2$.
    }
    \label{fig:scalar-positivity-region}
\end{figure}

For the scalar EFT, we can test the above two-sided bounds on the one-loop $\phi\sigma^2$ example (see also \cite{Lee:2025kgs} for equivalent results). In Fig.~\ref{fig:scalar-positivity-region}, we see that in this model for $1\leq d\leq 5$, the ratios ${c}_4/{c}_2$ and ${c}_3/{c}_2$ lie in the expected positivity region. Note that restricting the range of dimension was important for this analysis because only in those dimensions is the trilinear interaction $\phi\sigma^2$ renormalizable, allowing us to trust the sum rules \eqref{eq:sumrules} without additional subtractions. 

For the vector EFT, we will compute the Wilson coefficients $a_2$ and $a_3$ using the heat kernel method in the next section, verifying the leading order linear positivity bounds \eqref{vtransbound}.\\

\noindent\textbf{Asymptotic limit of Wilson coefficients.} It is instructive to use the sum rules for Wilson coefficients to confirm that the EFT series expansion at large order is controlled by the ratio $p^2/M_{\text{b.p}}^2$ instead of $p^2/\Lambda^2$. Let us for concreteness consider the scalar EFT's Wilson coefficients $c_k$. In the large order limit $k\to \infty$, the associated spectral integral \eqref{eq:sumrules} is dominated by the contribution from near the branch point, where $\tilde{\rho}_S$ behaves as \eqref{eq:spectralIR}. Therefore the $k-$th coefficient goes as
\begin{align}
\label{eq:largeorderck}
    \lim_{k\to \infty} c_k=\dfrac{\Gamma(1+\alpha)\Gamma(k-\alpha)}{\Gamma(1+k)}\times A\,H^2 \left(\dfrac{H}{\Lambda}\right)^\beta\,e^{-\pi \Lambda/H}\,\times\dfrac{1}{M_{\text{b.p}}^{2k}}\,,
\end{align}
which indeed scales as $1/H^{2k}$ as opposed to $1/\Lambda^{2k}$ and is exponentially suppressed. This asymptotic scaling in $1/H$ is responsible for the breakdown of the EFT at the radius $|p^2|\sim M_{\text{b.p}}^2$, and is the reason for having to truncate the derivative expansion below the optimal order $N_*$.  In particular, for the one-loop UV-completion example in Section \ref{sec:oneloop_uv}, using the IR limit of the spectral density of the composite operator $\sigma^2$ in \eqref{eq:one-loopasymptotic}, we find
\begin{align}
    \lim_{k\to \infty}c_k&=\dfrac{\lambda^2}{4}\int_{M_{\text{b.p}}^2}^\infty\,\mathrm{d}m^2\,\dfrac{\rho_{\sigma^2}(m^2)}{m^{2k+2}}\\ \nn
    &\to \dfrac{\lambda^2H^{d-3}}{8}\times \frac{d \pi
   ^{\frac{3}{2}-\frac{d}{2}} 
   e^{-2 \pi  \mu } \mu ^{d-2}
   \Gamma
   \left(\frac{d}{4}\right)^4}{16
   \Gamma
   \left(\frac{d}{2}\right)^3\,k^{3/2}}\times\dfrac{1}{M_{\text{b.p}}^{2k}}\,,
\end{align}
which is equivalent to \eqref{eq:cklimit}. 

\subsection{Curvature corrections to flat space positivity bounds} 
\label{section:curvaturecorrection}
Without additional curvature/Hubble corrections, the previous sum rules and the resulting positivity bounds for the Wilson coefficients seem no different from their Minkowski counterparts. However, the absence of such corrections relies on the choice of covariant derivative orderings implicit in the organisation of the EFT operators in \eqref{eq:scalarEFTexpansion} and \eqref{eq:Gauge_action_pref}. For instance, in the scalar case, we chose the basis of operators $\phi\Box^n\phi$ instead of alternative orderings such as $\partial_\mu \phi \Box^{n-2}\partial^\mu\phi$, etc. Had we chosen alternative covariant derivative orderings, the coefficients of the corresponding operators would indeed have received Hubble corrections in their associated positivity bounds. 

Let us illustrate how Hubble corrections to positivity bounds can arise in the effective field theory of a $U(1)$ gauge field (aka the Euler-Heisenberg EFT). In this case, we can recast the EFT as
\begin{align}
    {\cal L}_{\text{EFT}}= \dfrac{1}{4}\sqrt{g}\,F_{\mu\nu}\,F^{\mu\nu}+\sum_{n=1}\dfrac{\hat{a}_n}{4}\sqrt{g}\,F_{\mu\nu}\Box^{n-1}\,F^{\mu\nu}\,,
\end{align}
where we have introduced a new set of Wilson coefficients $\hat{a}_n$ that are distinct from $a_n$'s, the coefficients of the operators $A^\mu\,[{\cal D}^n]_{\mu\nu}\,A^\nu$ in \eqref{eq:Gauge_action_pref}. 
In Appendix \ref{sec:reordering}, rewriting the action in the angular momentum space, we find the following closed-form relations between the two sets of coefficients: 
\begin{align}
    a_n=\hat{a}_n+\sum_{k=1}^{N_{\text{max}}-n} [2(d-1)]^k\,H^{2k}\,\binom{n+k-1}{n-1}\hat{a}_{n+k}\,,
\end{align}
where $2N_\text{max}$ is the maximum number of derivatives appearing in the action (which may be sent to infinity). In this relation, the second contribution induces Hubble corrections to the canonical form of the positivity bounds \eqref{eq:pbounds}. 
When expressed in terms of $\hat{a}_n$'s, the corresponding two-sided bound becomes drastically more complicated due to the mixing between terms at different orders in $H^2$. In particular, the positivity of $a_n$'s does \textit{not} guarantee the positivity of $\hat{a}_n$'s.  

\section{Wilson Coefficients From The Heat Kernel Formalism} \label{sec:heat_kernel}
In this section, we consider a complementary method to the previous sections to compute EFTs in Euclidean de Sitter at one loop. This is the heat kernel method \cite{Avramidi:2000bm}, which systematically computes one-loop effective actions in generic spacetimes and is particularly useful when the curvature scale is smaller than the mass of the fields being integrated out. Here, we use this method to compute higher-dimensional operators and highlight two key properties: the EFTs on the sphere are accurately described by an asymptotic expansion in $H/\Lambda$, where $\Lambda=2M_\sigma$ is twice the heavy mass, and non-perturbative effects in $H/M_\sigma$ arising from subleading saddle contributions.

\subsection{Heat kernel method}
\label{sec:heatmethod}
We now describe the method we use to obtain the one-loop effective action on the sphere $S^{d+1}$, with the Lorentzian de Sitter result obtained by analytic continuation.  Consider a heavy field, possibly one component of a field multiplet, whose quadratic fluctuation operator has the form 
\begin{align}
    {\cal D}=-D^2+M_\sigma^2-E\,.
    \label{eq:laplace-type-operator}
\end{align}
Here $M_\sigma$ is the heavy mass, $D_\mu$ is the covariant derivative including the gauge connection when present, and $E(x)$ denotes the background-dependent part of the mass matrix.  For a single scalar, $E$ is just a function of spacetime; for group-valued fields or spinning fields it is a matrix acting on the field indices.  For a real bosonic field, the effective one-loop action is
\begin{align}
    S_{\text{EFT}}^{\rm 1-loop}=\frac{1}{2}\Tr\log{\cal D}\,,
    \label{eq:oneloop-trlog}
\end{align}
with the overall sign and the factor of $1/2$ modified in the standard way for fermions, ghosts, and complex fields. Note that we set $\hbar=1$ throughout this section. The functional trace includes the integral over $S^{d+1}$ and the trace over any field indices.  We use the standard proper-time representation of the one-loop determinant \cite{Dunne:2007rt},
\begin{align}
    S_{\text{EFT}}^{\rm 1-loop}
    =
    -\frac{1}{2}\int_0^\infty\frac{\d t}{t}\,e^{-t M_\sigma^2}
    \Tr\, U(t,x,x)\,,
    \qquad
    U(t;x,x')=\mel{x}{\eu^{-t(-D^2-E)}}{x'}\, ,
    \label{eq:proper-time-effective-action}
\end{align}
where $|x\rangle$ defines a position space eigenstate for a point-particle in the sphere. The heat kernel, $U(t;x,x')$, can alternatively be defined via
\begin{align}
    \left(\partial_t-D^2-E\right)U(t;x,x')=0\,,
    \qquad
    U(t;x,x')\xrightarrow[t\to 0^+]{}\frac{\delta^{d+1}(x-x')}{\sqrt{g}}\ .
    \label{eq:heat-equation}
\end{align}
This makes it clear that it solves a Schrödinger-like equation and hence it can be computed directly from a worldline path-integral representation \cite{Parker:PhysRevD.19.438,Bastianelli:2005rc},
\begin{align}
 U(t;x,x')
 &=
 \int_{x(0)=x'}^{x(t)=x} \mathcal{D}_g x \ e^{-S[g,x]} \ ,\label{eq:worldline_heat_kernel} 
\end{align}
where $\mathcal{D}_g x$ is the curved space worldline measure and $S[g,x]$ is the point-particle action associated to the $\mathcal{D}-M_\sigma^2$ operator; for example, for a scalar $S[g,x]=\int_0^t d\tau\, (g_{\mu\nu}\dot x^\mu\dot x^\nu/4-E)$.
 
When $M_\sigma$ is large compared to the curvature scale, $H$, and to the scale over which the background fields vary, the factor $e^{-tM_\sigma^2}$ localizes the proper-time integral asymptotically to $t\sim M_\sigma^{-2}$. Then, the kinetic term dominates, so the stationary paths are geodesics $\gamma$ connecting $x'$ and $x$. The resulting large-mass expansion of the one-loop action is therefore obtained from the small-$t$ asymptotic expansion of the heat kernel \cite{Vassilevich:2003xt}. At small $t$, one can use the asymptotic DeWitt--Seeley--Gilkey expansion which reads
\begin{align}
    U(t;x,x')
    \sim
    \frac{\eu^{-\sigma(x,x')/(2t)}}{(4\pi t)^{(d+1)/2}}\,
    \Delta^{1/2}(x,x')\,P(x,x')
    \sum_{j=0}^{\infty}t^j\,b_{2j}(x,x')\,.
    \label{eq:dewitt-expansion}
\end{align}
Here $\sigma(x,x')$ is one half of the squared geodesic distance, and $\Delta(x,x')$ is the Van Vleck determinant given by
\begin{align}
    \Delta(x,x')
    =
    \frac{1}{\sqrt{g(x)g(x')}}\,
    \det\!\left[-\nabla_{\mu} \nabla_{\nu'}\sigma(x,x')\right] .
    \label{eq:van-vleck-definition}
\end{align}
The factor $P(x,x')$ parallel-transports field indices along the geodesic from $x'$ to $x$, so that the coefficients multiplying it can be compared at the same point. Equivalently, $P(x,x')$ satisfies $\sigma^\mu D_\mu P=0$ and $[P]\equiv P(x,x)=\mathbbm{1}$,  where we denote the coincident limit, $x'=x$, by square brackets.  For a scalar field with no global or gauge charge, $P=1$.  The coefficients $b_{2j}(x,x')$ are biscalars; they depend locally on the background fields and curvature, and satisfy $b_0(x,x')=\mathbbm{1}$ after the factor of $P(x,x')$ has been extracted. When the heavy field carries internal or tensor indices, the coefficients $b_{2j}(x,x')$ are bitensors acting on those indices.

Using the heat kernel asymptotic expansion in Eq.~\eqref{eq:dewitt-expansion} in the one-loop effective action expression in Eq.~\eqref{eq:proper-time-effective-action}, we reach the well known local expansion
\begin{align}
    S_{\text{EFT}}^{\rm 1-loop}
    =
    -\frac{1}{2(4\pi)^{(d+1)/2}}
    \int \d^{d+1}x\sqrt{g}\,
    {\rm tr}
    \sum_j
    M_\sigma^{d+1-2j}
    \Gamma\!\left(j-\frac{d+1}{2}\right)
    [b_{2j}](x)\,,
    \label{eq:local-action-from-bj}
\end{align}
This expression should be understood after regularising the ultraviolet divergence of the proper-time integral at $t=0$, for example, using dimensional regularisation.  The poles of the Gamma function in \eqref{eq:local-action-from-bj} are precisely these UV divergences. Since they multiply local heat-kernel coefficients, they are removed by local counterterms.  After renormalization, the remaining finite terms give the local Wilson coefficients in the large-$M_\sigma$ expansion. 

\paragraph{Subleading contributions to the heat kernel}
It is important to note that Eq.~\eqref{eq:dewitt-expansion} gives only the contribution from the leading saddle in the path integral, corresponding to the shortest arc connecting $x$ and $x'$. More generally, one has to consider the contribution of all saddle points, which gives
\begin{equation}
 U(t;x,x')
 \sim
 \sum_{\gamma}
 \frac{e^{-\sigma_\gamma(x,x')/(2t)}}
 {(4\pi t)^{(d+1)/2}}
 \Delta_\gamma^{1/2}(x,x')P_\gamma(x,x')
  \sum_{j=0}^{\infty}t^j\,b^\gamma_{2j}(x,x') \ .
 \label{eq:worldline_saddles}
\end{equation}
On the sphere, it is clear that additional saddles exist. The next leading one is given by the long arc going around the sphere in the opposite direction, and further saddles wrap around the sphere. To describe them in a round sphere of radius $H^{-1}$, it is useful to introduce the dimensionless angular separation $\theta$ which gives a geodesic distance
\begin{align}
    \ell_{\gamma_n}=\frac{\theta_{\gamma_n}}{H}=\frac{2\pi n\pm \theta}{H} \, ,
\end{align}
where $n$ is the number of times the path winds around the sphere. The leading saddle from the shortest arc has $\ell_{\gamma}=\theta/H$, the subleading one\footnote{When $\theta=\pi$, both arcs have the same length and contribute equally, but this is irrelevant for the one-loop effective action that is computed at coincidence. Also, additional saddles exist but those are related by isometries of the sphere.} from the long arc has $\ell_{\gamma}=(2\pi-\theta)/H$ and the rest wind around the sphere. It has been previously noted that taking into account the first subleading saddle is important to reproduce the correct dS two-point function after analytic continuation when considering the large mass regime \cite{Chapman:2022mqd,Aalsma:2022eru}.

In principle, all these saddles will contribute to the heat kernel in Eq.~\eqref{eq:worldline_saddles} and to the one-loop effective action in Eq.~\eqref{eq:proper-time-effective-action}. Thus, we briefly analyze their contribution. We can write the subleading contributions to the one-loop effective action as 
\begin{equation}
S_{\text{EFT}}^{\rm 1-loop, \ \text{sub.}}
=
-\frac{1}{2(4\pi)^{(d+1)/2}}
\int \d^{d+1}x\sqrt{g}\,
\sum_{n=1}^\infty
\sum_{j=0}^{\infty}
I_{n,j}\,
{\rm tr}\left[P_{\gamma_n}
\Delta_{\gamma_n}^{1/2}
b_{2j}^{\gamma_n}
\right](x)\ , \label{eq:one-loop-action-subleading}
\end{equation}
where
\begin{equation}
  I_{n,j}=\int_0^\infty \d t\,e^{-t \left(M_\sigma^2+\left(\frac{n \pi}{H t}\right)^2\right)} t^{j-1-(d+1)/2}\ .
\end{equation}
For $n=0$, this gives the leading saddle case and $I_{0,j}$  gives rise to the Gamma functions in Eq.~\eqref{eq:local-action-from-bj}. The contributions of the subleading saddles, $n\geq1$, to the effective one-loop Lagrangian are no longer expressed in terms of Gamma functions, but instead take the form
\begin{equation}
I_{n,j}=2\left(\frac{n\pi}{H M_\sigma}\right)^{j-\frac{d+1}{2}}
K_{j-\frac{d+1}{2}}
\left(\frac{2\pi nM_\sigma}{H}\right)
\sim
\left(\frac{n\pi}{H M_\sigma}\right)^{j-\frac{d+1}{2}}
\sqrt{\frac{H}{nM_\sigma}}\,
e^{-2\pi nM_\sigma/H},
\end{equation}
where $K_{\nu}$ denotes the modified Bessel function of the second kind, and the expression on the right-hand side follows from its large-$M_\sigma/H$ asymptotic expansion. Hence, all contributions from the subleading saddles are exponentially suppressed, as expected. Note that to actually obtain the subleading contributions to the effective action in Eq.~\eqref{eq:one-loop-action-subleading}, one needs to evaluate the Van Vleck determinant at these subleading saddles, which will be divergent due to the presence of zero modes. Thus, a proper calculation of these corrections needs more care and is beyond the scope of this paper. Nevertheless, the exponential suppression remains present.

To recap, the leading saddle gives only the local contributions to the effective action. Nonlocal contributions arise from subleading saddles and are exponentially suppressed. It is expected that after analytic continuation this translates to particle-production effects. Indeed we have already see precisely how such exponentially suppressed terms arise in Section~\ref{nonpertfielddependence}.
For the rest of this section, we will focus only on the local part of the one-loop effective action. 

\paragraph{Heat kernel coefficients}
We have seen that to compute the one-loop local effective action in Eq.~\eqref{eq:local-action-from-bj} all we need are the heat kernel coefficients at coincidence. Substituting \eqref{eq:dewitt-expansion} into \eqref{eq:heat-equation}, one finds the standard recursion relation for these coefficients \cite{Avramidi:2000bm,Vassilevich:2003xt},
\begin{align}
    \left(\sigma^\mu\nabla_\mu+j\right)b_{2j}
    =
    \Delta^{-1/2}P^{-1}
    \left(D^2+E\right)
    \left(\Delta^{1/2}P\,b_{2j-2}\right),
    \qquad j\geq 1\,,
    \label{eq:heat-kernel-recursion-paper}
\end{align}
where $\nabla_\mu$ denotes the covariant derivative, $\sigma^\mu=\nabla^\mu\sigma$, and the order of factors is kept fixed when $E$ is matrix-valued.  On a maximally symmetric space this relation is especially efficient, because all curvature tensors and all coincidence limits of derivatives of $\sigma$, $\Delta$, and $P$ reduce to combinations of the metric, the curvature scale $H$, and, when present, the gauge field strength and its covariant derivatives. Considering again the round sphere of radius $H^{-1}$, we see that
\begin{align}
    \sigma=\frac{\theta^2}{2H^2},
    \qquad
    \sigma^\mu\nabla_\mu
    =
    \frac{\theta}{H^2}\nabla^\mu\theta\,\nabla_\mu,
    \qquad
    \Delta^{1/2}=u(\theta)
    =
    \left(\frac{\theta}{\sin\theta}\right)^{d/2}\,.
    \label{eq:sphere-basic-bitensors}
\end{align}
In these variables the recursion relation becomes
\begin{align}
    \left(\frac{\theta}{H^2}\nabla^\mu\theta\,\nabla_\mu+j\right)b_{2j}
    =
    u^{-1}P^{-1}
    \left(D^2+E\right)
    \left(uP\,b_{2j-2}\right),
    \qquad
    b_0=\mathbbm{1}\,.
    \label{eq:sphere-recursion-generic}
\end{align}
This is the form used below before specializing to a particular model.

In practice, we use \eqref{eq:heat-kernel-recursion-paper} in two ways.  In a generic calculation, we keep the background field contributions at all orders and solve the recursion relations for a given model. This gives the complete local one-loop effective action up to the chosen order in $1/M_\sigma$, including terms of all powers in the light background fields. In the applications below, we only need the terms that are quadratic in the light background. It is then unnecessary to construct the heat-kernel coefficients at all orders in that background: the recursion can itself be expanded to quadratic order. The general organization of this expansion, and the distinction between the neutral-scalar and scalar-QED cases, are described in Appendix~\ref{ap:quadratic-heat-kernel-recursion}.

\subsection{$\phi\,\sigma^2$ theory at one-loop}
\label{sec:phisigma2}
For a neutral scalar field, $P=1$ and $D^\mu=\nabla^\mu$, and the sphere recursion \eqref{eq:sphere-recursion-generic} reduces to
\begin{align}
    \left(\frac{\theta}{H^2}\nabla^\mu\theta\,\nabla_\mu+j\right)b_{2j}
    = &
    \nabla^2 b_{2j-2}
    + 2(u^{-1}\nabla^\mu u)\nabla_\mu b_{2j-2} \nonumber \\
    & + \left(E+u^{-1}\nabla^2u\right)b_{2j-2} \ ,
    \qquad
    b_0=1 .
    \label{eq:sphere-recursion-scalar}
\end{align}
For the cubic interaction $\frac12\lambda\phi\,\sigma^2$, the quadratic operator for the heavy field is $-\nabla^2+M_\sigma^2+\lambda\phi$, which corresponds to $E(x)=-\lambda\phi(x)$. For the sphere we have
\begin{equation}
  u^{-1}\nabla_\mu u=\ell(\theta)\nabla_\mu\theta,
  \qquad
  u^{-1}\nabla^2u
  =
  H^2\left[
    \ell'(\theta)+\ell(\theta)^2
    +d\cot\theta\,\ell(\theta)
  \right] \ , 
  \label{eq:sphere-blocks}
\end{equation}
where we defined $\ell(\theta) \equiv d\left(1/\theta-\cot\theta\right) /2$.

We can now solve \eqref{eq:sphere-recursion-scalar} recursively and take the coincidence limit, $\theta=0$, to find the heat kernel coefficients, $b_{2j}$. Using those coefficients in \eqref{eq:local-action-from-bj}, we can write the local quadratic contribution to the one-loop effective action as
\begin{align}
    \left.S_{\text{EFT}}^{\rm 1-loop}\right|_{\lambda^2}
    =
    \frac{\lambda^2 M_\sigma^{d-5}}{(4\pi)^{\frac{d+1}{2}}}
    \int \d^{d+1}x\sqrt{g}\,\sum_{k=2} \Gamma\!\left(\frac{2k-d-1}{2}\right) \mathcal{L}_{\rm 1-loop}^{(2k)}
 \ , \label{eq:scalar_one_loop_W}
\end{align}
where the upper-script in $\mathcal{L}^{(2j)}_{\rm 1-loop}$ reflects the $b_{2j}$ coefficient that it came from. Note that the dimensionless coefficient $\lambda^2 M_\sigma^{d-5}$ controls the strength of the coupling. We find that the first terms are given by 
\begin{align}
	\mathcal{L}_{\rm 1-loop}^{(4)}
	&=-\frac{M_\sigma^2}{4}\phi^2 \ ,
	\\
	\mathcal{L}_{\rm 1-loop}^{(6)}
	&=-\frac{1}{24}\phi
	\left[d(d+1)H^2\phi+\Box\phi\right] \ ,
	\\
	\mathcal{L}_{\rm 1-loop}^{(8)}
	&=-\frac{2^{-5}}{45 M_\sigma^2}\phi \left[
	 d(d+1)(5d^2+3d+4)H^4\phi
	 +2d(5d+7)H^2\Box\phi
	 +6\Box^2\phi\right] \ ,  \\
	\mathcal{L}_{\rm 1-loop}^{(10)}
	&=-\frac{2^{-6}}{2835M_\sigma^{4}}
	\phi\Bigl[
	 d(d+1)\left(96+d(d+1)(35d^2-7d+68)\right)H^6\phi \nonumber \\
	& +3d\left(24+(d+1)(35d^2+49d+36)\right)H^4\Box\phi
	 +18d(7d+13)H^2\Box^2\phi
	 +54\Box^3\phi\Bigr] \ ,\\
	\mathcal{L}_{\rm 1-loop}^{(12)}
	&=-\frac{2^{-9}}{42525M_\sigma^{6}}
	\phi \Bigl[d(d+1)\bigl(175d^6+105d^5+289d^4+495d^3+1480d^2+2640d+3456\bigr)H^8\phi \nonumber \\
&+4d\bigl(175d^5+525d^4+901d^3+1491d^2+1948d+1440\bigr)H^6\Box\phi \nonumber \\
&+36d\bigl(35d^3+116d^2+141d+108\bigr)H^4\Box^2\phi+360d(3d+7)H^2\Box^3\phi
	 +360\Box^4\phi\Bigr] \ ,
\end{align}
where $\Box=\nabla_\mu\nabla^\mu$. 
In a file attached to the submission of this paper, we give a Mathematica notebook that includes the heat kernel coefficients through $b_{10}$ at all orders in $\lambda$ and  $b_{12}$ at quadratic order in $\lambda$, similarly we give the corresponding effective action. 
We have checked that these results agree in the flat space limit with Eq.~\eqref{eq:flat_cs} and in the $\lambda=0$ limit, with the sphere case obtained in \cite{Kluth:2019vkg}.

\begin{figure}[!htb]
    \centering
    \includegraphics[width=1\textwidth]{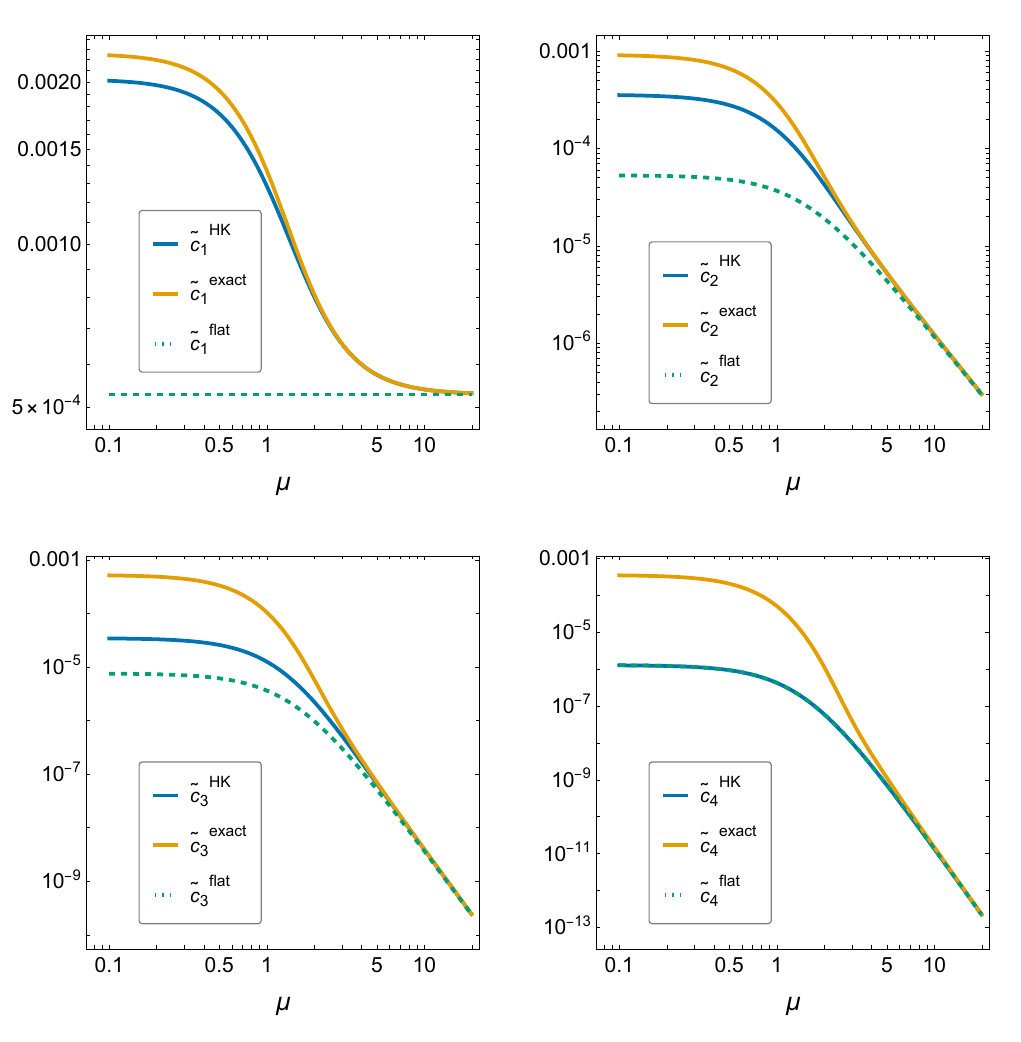}
    \caption{
    Comparison of the dimensionless Wilson coefficients $\tilde c_n$ obtained from the exact one-loop computation in Eq.~\eqref{eq:ck_sum} and from the local heat-kernel expansion, for $d=3$. The four panels show $n=1,2,3,4$ as functions of the principal-series mass parameter
    $\mu=\sqrt{M_\sigma^2/H^2-d^2/4}$. We also show the corresponding flat-space value in dashed green; note that the $\mu$ dependence on these coefficients comes from the normalisation of $\tilde c$ in Eq.~\eqref{eq:dimless_cn_scalar} and is not implying an $H$ dependence on the flat-space Wilson coefficient.
   }
    \label{fig:wilson-coefficients-HK-KL}
\end{figure}

We can further compare the Wilson coefficients corresponding to this local effective action with those obtained from the exact one-loop computation in Section \ref{sec:oneloop_uv}. Matching the heat-kernel effective action above onto the quadratic EFT and defining the dimensionless Wilson coefficients
\begin{align}
    \tilde c_n \equiv \frac{1}{\lambda^2 M_\sigma^{d-5}} \left(\frac{d\,H}{2}\right)^{2n-2}c_n \ ,
\label{eq:dimless_cn_scalar}
\end{align}
gives, through the order determined by $b_{12}$,
\begin{align}
\tilde c_1^{\rm HK}
&=
\frac{1}{(4\pi)^{\frac{d+1}{2}}}
\bigg[
\frac{1}{12}\Gamma\left(\frac{5-d}{2}\right)
+\frac{d(5d+7)}{360}\Gamma\left(\frac{7-d}{2}\right)\frac{H^2}{M_\sigma^2}
\nonumber\\
&\hspace{2.2cm}
+\frac{d A_d}{30240}\Gamma\left(\frac{9-d}{2}\right)\frac{H^4}{M_\sigma^4}
+\frac{d B_d}{2721600}\Gamma\left(\frac{11-d}{2}\right)\frac{H^6}{M_\sigma^6}
\bigg],
\\[0.5em]
\tilde c_2^{\rm HK}
&=
\frac{1}{(4\pi)^{\frac{d+1}{2}}}
\left(\frac{dH}{2M_\sigma}\right)^2
\bigg[
\frac{1}{120}\Gamma\left(\frac{7-d}{2}\right)
+\frac{d(7d+13)}{5040}\Gamma\left(\frac{9-d}{2}\right)\frac{H^2}{M_\sigma^2}
\nonumber\\
&\hspace{2.2cm}
+\frac{d C_d}{302400}\Gamma\left(\frac{11-d}{2}\right)\frac{H^4}{M_\sigma^4}
\bigg],
\\[0.5em]
\tilde c_3^{\rm HK}
&=
\frac{1}{(4\pi)^{\frac{d+1}{2}}}
\left(\frac{dH}{2M_\sigma}\right)^4
\left[
\frac{1}{1680}\Gamma\left(\frac{9-d}{2}\right)
+\frac{d(3d+7)}{30240}\Gamma\left(\frac{11-d}{2}\right)\frac{H^2}{M_\sigma^2}
\right],
\\[0.5em]
\tilde c_4^{\rm HK}
&=
\frac{1}{(4\pi)^{\frac{d+1}{2}}}
\left(\frac{dH}{2M_\sigma}\right)^6
\frac{1}{30240}\Gamma\left(\frac{11-d}{2}\right)\,,
\end{align}
where
\begin{align}
A_d &= 24+(d+1)(35d^2+49d+36),\\
B_d &= 175d^5+525d^4+901d^3+1491d^2+1948d+1440,\\
C_d &= 35d^3+116d^2+141d+108.
\end{align}
This normalization for the dimensionless coefficients makes it clear that our perturbative heat kernel computation gives results at precision $\mathcal{O}\left((H/M_\sigma)^6\right)$. In Fig.~\ref{fig:wilson-coefficients-HK-KL}, we compare these local heat-kernel predictions with the coefficients in Eq.~\eqref{eq:ck_sum} obtained from the exact one-loop computation. As expected, the heat-kernel result approaches the exact result in the large-mass regime, $\mu\gg1$. 

It is worth noting that all the curvature corrections are positive in $d<5$. While the positivity of the complete coefficients $c_n$ is determined by the spectral representation, the positivity of each individual correction is not. Thus, this observation is a non-trivial feature of the one-loop action. 

\begin{figure}[!ht]
    \centering
    \includegraphics[width=0.8\textwidth]{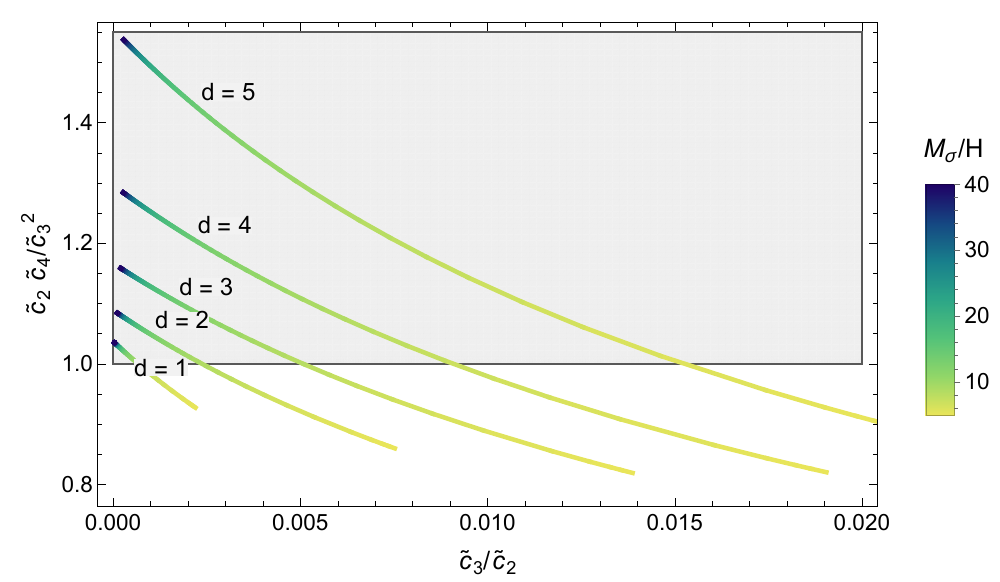}
    \caption{Scalar heat-kernel coefficients in the
    $\bigl(\tilde c_3/\tilde c_2,\,\tilde c_2\tilde c_4/\tilde c_3^2\bigr)$ plane for spatial dimensions
    $d=1,\ldots,5$. The light grey region, given by $0<\tilde c_3/\tilde c_2\leq 1$ and $\tilde c_2\tilde c_4/\tilde c_3^2\geq1$, gives the region where the positivity bounds are satisfied. The colour along each contour denotes the value of $M_\sigma/H$.
    }
    \label{fig:scalar-positivity-hk}
\end{figure}

Having computed the Wilson coefficients, we proceed to analyse whether they satisfy the positivity bounds described in Section \ref{sec:bounds}. In Fig.~\ref{fig:scalar-positivity-hk}, we can observe that, as expected, the positivity bounds are violated by the heat kernel coefficients in the small mass limit. This is the case, since our computation is not valid in such regime. To clarify, this does not say that the $\phi\sigma^2$ interactions lead to an EFT violating positivity. As shown in Fig.~\ref{fig:scalar-positivity-region}, this is always satisfied when using the exact one-loop result. Instead, the breakdown here comes from the breakdown of the validity of the one-loop effective action written in Eq.~\eqref{eq:scalar_one_loop_W}.

\subsection{Scalar QED in de Sitter at one-loop}
\label{sec:scalarqed}
For a heavy complex scalar of charge $q$, we introduce the Abelian covariant derivative $\mathscr D_\mu=\nabla_\mu-\iu qA_\mu$ and take $D=\mathscr D$. For minimally coupled scalar QED, $E=0$. Thus the gauge potential appears in the gauge connection rather than in $E$. The Abelian parallel transport along the geodesic is now given by the Wilson line $P(x,x')=\exp\!\left(\iu q\int_{x'}^x A_\mu\,\d z^\mu\right)$. Then the scalar-QED counterpart of \eqref{eq:sphere-recursion-scalar}, obtained directly from \eqref{eq:sphere-recursion-generic}, is
\begin{align}
    \left(\frac{\theta}{H^2}\nabla^\mu\theta\,\nabla_\mu+j\right)b_{2j}
    ={}&
    \widehat\nabla^2 b_{2j-2}
    + \left(u^{-1}\nabla^2u\right)b_{2j-2}
    + 2u^{-1}(\nabla^\mu u)\widehat\nabla_\mu b_{2j-2},
    \qquad b_0=1 ,
    \label{eq:sphere-recursion-scalar-qed}
\end{align}
where we defined 
\begin{equation}
\widehat\nabla_\mu\equiv\nabla_\mu+{\cal C}_\mu \ , \qquad   {\cal C}_\mu\equiv P^{-1}\mathscr D_\mu P \ . \label{eq:qed_blocks}
\end{equation}
Here $\sigma^\mu{\cal C}_\mu=0$ follows from parallel transport, while the gauge curvature is $\nabla_\mu{\cal C}_\nu-\nabla_\nu{\cal C}_\mu=-\iu qF_{\mu\nu}$. The gauge dependence remains in $\widehat\nabla_\mu$ on the right-hand side.  At coincidence, one can see that $[\nabla^\mu P]=iqA^\mu$, hence $[{\cal C}_\mu]=0$ and $[\nabla_\mu {\cal C}_\nu]=-iq F_{\mu\nu}/2$. Similarly, higher order derivatives of ${\cal C}_\mu$ give covariant derivatives of the gauge curvature. Consequently the coincidence expansion of \eqref{eq:sphere-recursion-scalar-qed} depends on the photon background only through $F_{\mu\nu}$ and its covariant derivatives, as expected. After a bit of algebra, Eq.~\eqref{eq:sphere-recursion-scalar-qed} can be simplified as
\begin{align}
    \left(\frac{\theta}{H^2}\nabla^\mu\theta\,\nabla_\mu+j\right)b_{2j}
     = &
    \nabla^2b_{2j-2}
  +2\left(u^{-1}\nabla^\mu u+{\cal C}^\mu\right)\nabla_\mu b_{2j-2} \nonumber \\
  &+\left(u^{-1}\nabla^2u+\nabla_\mu{\cal C}^\mu +{\cal C}_\mu{\cal C}^\mu \right)b_{2j-2},
  \qquad b_0=1 \, .
\end{align}
When computing the one-loop effective action, this time we have to consider $S_{\text{EFT}}^{\rm 1-loop}=\Tr\log{\cal D}$, since we are working with a complex scalar field. As in the previous case, we can expand the quadratic action in powers of the coupling, in this case given by the charge $q$, and write
\begin{align}
    \left.S_{\text{EFT}}^{\rm 1-loop}\right|_{q^2}
    ={}&
    \frac{q^2 M_\sigma^{d-3}}{(4\pi)^{\frac{d+1}{2}}}
    \int \d^{d+1}x\sqrt{g}\,
    \sum_{k=2}^{\infty}
    \Gamma\!\left(\frac{2k-d-1}{2}\right)
    \mathcal{L}_{{\rm 1-loop},\,{\rm SQED}}^{(2k)}
    \, .
    \label{eq:scalar-qed-local-action}
\end{align}
Through $b_8$, the terms quadratic in the field strength are
\begin{align}
\mathcal{L}_{{\rm 1-loop},\,{\rm SQED}}^{(4)}
={}&
\frac{1}{12}F_{\mu\nu}F^{\mu\nu} \, ,
\label{eq:scalar-qed-W4}
\\
\mathcal{L}_{{\rm 1-loop},\,{\rm SQED}}^{(6)}
={}&
\frac{1}{360M_\sigma^2}
\Bigl[
 (5d^2+25d-12)H^2F_{\mu\nu}F^{\mu\nu}
 \nonumber\\
&\quad
 +24F^{\mu\nu}\nabla_\nu\nabla_\rho F_\mu{}^\rho
 -2(\nabla_\mu F^{\mu\nu})(\nabla_\rho F_\nu{}^\rho)
 +16(\nabla_\nu F_{\mu\rho})(\nabla^\rho F^{\mu\nu})
\Bigr] \, ,  \label{eq:scalar-qed-W6} \\
\mathcal{L}_{{\rm 1-loop},\,{\rm SQED}}^{(8)}
={}&
\frac{1}{30240M_\sigma^4}
\Bigl[
 (35d^4+336d^3+781d^2-252d-252)H^4
 F_{\mu\nu}F^{\mu\nu}
\nonumber\\
&\quad
 +6F^{\mu\nu}\Bigl(
   (56d^2+187d+13)H^2
   \nabla_\nu\nabla_\rho F_\mu{}^\rho
   +36\nabla_\nu\nabla_\rho\Box F_\mu{}^\rho
 \Bigr)
\nonumber\\
&\quad
 +(864-4d-28d^2)H^2
   (\nabla_\mu F^{\mu\nu})(\nabla_\rho F_\nu{}^\rho)
 -48(\nabla_\mu F^{\mu\nu})
   (\nabla_\rho\Box F_\nu{}^\rho)
\nonumber\\
&\quad
 +(224d^2+1568d-192)H^2
   (\nabla_\nu F_{\mu\rho})(\nabla^\rho F^{\mu\nu})
 +576(\nabla_\nu\nabla_\rho\nabla_\sigma F_\mu{}^\sigma)
      (\nabla^\rho F^{\mu\nu})
\nonumber\\
&\quad
 -174(\nabla_\rho\nabla_\sigma F_\nu{}^\sigma)
      (\nabla^\rho\nabla_\mu F^{\mu\nu})
 +150(\nabla^\rho\nabla_\mu F^{\mu\nu})
      (\nabla_\sigma\nabla_\nu F_\rho{}^\sigma)
\nonumber\\
&\quad
 +27(\Box F_{\mu\nu})(\Box F^{\mu\nu})
 +216(\nabla_\nu\nabla_\rho F_{\mu\sigma})
      (\nabla^\sigma\nabla^\rho F^{\mu\nu})
\Bigr] \, .
\label{eq:scalar-qed-W8}
\end{align}
In these expressions, we have used the Bianchi identity, but no integration by parts, so total derivatives have not been discarded. To rewrite this in the canonical basis
$A^\mu[\hat{{\cal D}}^n]_{\mu\nu}A^\nu$, which is better suited for imposing bounds on the Wilson coefficients, we integrate by parts to rewrite (see Appendix \ref{sec:reordering})
\begin{align}
\mathcal{L}_{{\rm 1-loop},\,{\rm SQED}}^{(4)}
={}&
-\frac{1}{6}\,A^\mu\hat{{\cal D}}_{\mu\nu}A^\nu \, ,
\label{eq:scalar-qed-W4} \\
\mathcal{L}_{{\rm 1-loop},\,{\rm SQED}}^{(6)}
=&-\frac{1}{180M_\sigma^2}\, A^\mu
\Bigl[ 3[\hat{{\cal D}}^2]_{\mu\nu} +(d+1)(5d+4)H^2\hat{{\cal D}}_{\mu\nu} \Bigr]A^\nu \, , \label{eq:scalar-qed-W6} \\
\mathcal{L}_{{\rm 1-loop},\,{\rm SQED}}^{(8)}
=&-\frac{1}{15120M_\sigma^4}\,
A^\mu\Bigl[18[\hat{{\cal D}}^3]_{\mu\nu} +6(7d^2+17d+12)H^2 [\hat{{\cal D}}^2]_{\mu\nu}
\nonumber\\
&\hspace{3.7cm}
    +(d+1)(35d^3+77d^2+116d+96)H^4 \hat{{\cal D}}_{\mu\nu}\Bigr]A^\nu \, . \label{eq:scalar-qed-W8} 
\end{align}

\begin{figure}[t]
    \centering
    \includegraphics[width=0.8\textwidth]{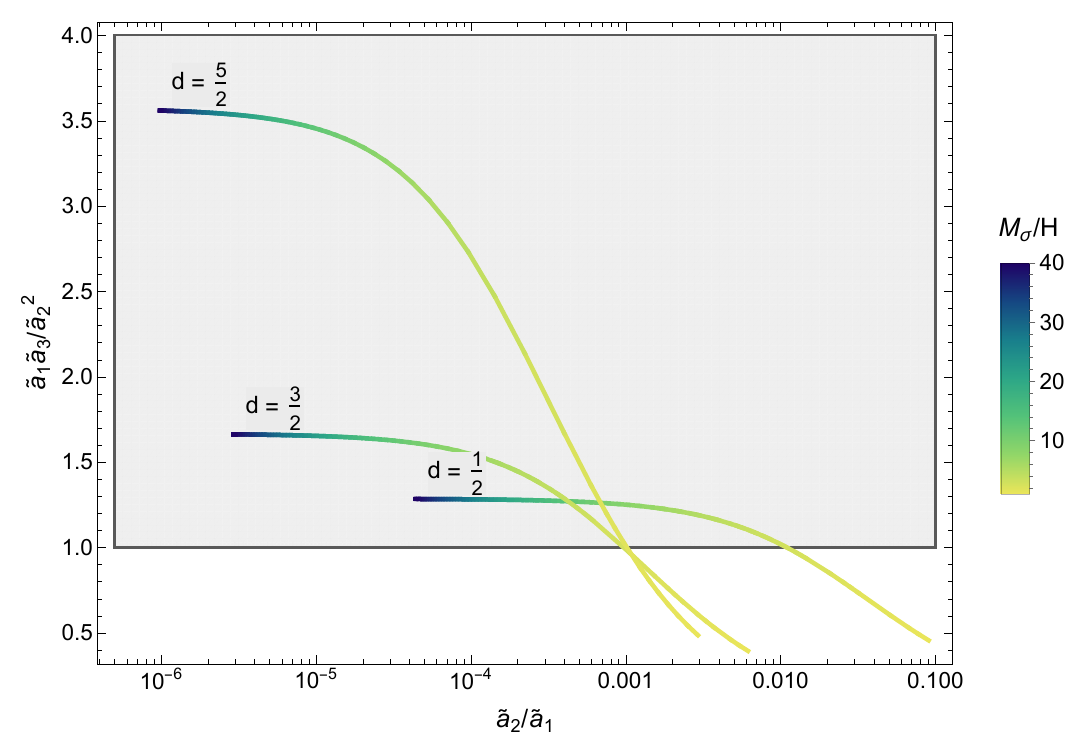}
    \caption{Scalar QED heat-kernel Wilson coefficients in the
    $\bigl(\tilde a_2/\tilde a_1,\,\tilde a_1\tilde a_3/\tilde a_2^2\bigr)$ plane for the half-integer
    spatial dimensions $d$ indicated on the curves. Along each curve,
    the colour denotes the value of $M_\sigma/H$. The light gray shaded region corresponds to
    the positivity region $\tilde a_1\tilde a_3/\tilde a_2^2\geq 1$; where we extended Eq.~\eqref{eq:sumrules} to $n=1$ since for $d<3$ the kinetic term is finite because scalar QED becomes super-renormalizable. We also avoided $d=2$ where the spectral gap for the transverse mode closes.}
    \label{fig:scalar_qed_bounds}
\end{figure}

\begin{figure}[!ht]
    \centering
    \includegraphics[width=\textwidth]{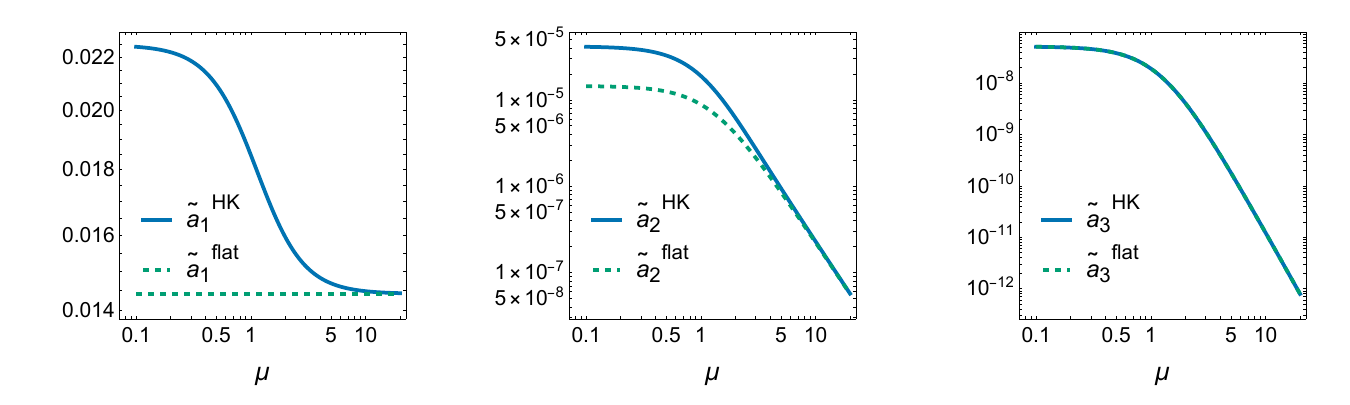}
    \caption{Dimensionless vector Wilson coefficients $\tilde a_n$ for $d=5/2$ as functions of the principal-series mass parameter $\mu=\sqrt{M_\sigma^2/H^2-d^2/4}$. The solid blue curves show the heat-kernel results, while the dashed green curves show their flat-space contributions. At the order currently available, $\tilde a_3^{\rm HK}$ coincides with $\tilde a_3^{\rm flat}$.}
    \label{fig:vector-wilson-coefficients}
\end{figure}

Comparing with Eq.~\eqref{eq:Gauge_action_pref}, we can now read off the one-loop contributions to the Wilson coefficients $a_k$. Defining once again the dimensionless coefficients as
\begin{align}
\tilde a_n\equiv \frac{1}{q^2M_\sigma^{d-3}} \left(\frac{(d-2)H}{2}\right)^{2n-2}a_n \, ,
\label{eq:dimless_an_vector}
\end{align}
through the order determined by $b_8$, we obtain
\begin{align}
\tilde a_1^{\rm HK}&=\frac{1}{(4\pi)^{\frac{d+1}{2}}}\left[\frac{1}{3}\Gamma\!\left(\frac{3-d}{2}\right)+\frac{(d+1)(5d+4)}{90}\Gamma\!\left(\frac{5-d}{2}\right)\frac{H^2}{M_\sigma^2}\right. \nonumber\\[-2pt]
&\hspace{3.2cm}\left.+\frac{(d+1)(35d^3+77d^2+116d+96)}{7560}\Gamma\!\left(\frac{7-d}{2}\right)\frac{H^4}{M_\sigma^4}\right] \,,\\
\tilde a_2^{\rm HK}&=\frac{1}{(4\pi)^{\frac{d+1}{2}}}\left(\frac{(d-2)H}{2M_\sigma}\right)^2\left[\frac{1}{30}\Gamma\!\left(\frac{5-d}{2}\right)+\frac{7d^2+17d+12}{1260}\Gamma\!\left(\frac{7-d}{2}\right)\frac{H^2}{M_\sigma^2}\right] \,,\\
\tilde a_3^{\rm HK}&=\frac{1}{(4\pi)^{\frac{d+1}{2}}}\left(\frac{(d-2)H}{2M_\sigma}\right)^4\frac{1}{420}\Gamma\!\left(\frac{7-d}{2}\right) \,.
\label{eq:scalar-qed-dimensionless-vector-coefficients}
\end{align} 
The plot of these coefficients is given in Fig.~\ref{fig:vector-wilson-coefficients}. This time, we can see that the Wilson coefficients were computed at precision $\mathcal{O}\left((H/M_\sigma)^4\right)$. Interestingly, all the curvature corrections are positive, similar to the phenomena observed for the scalar interaction. 

We can now proceed to analyse whether these coefficients satisfy the positivity bounds from Section~\ref{sec:bounds}. As in the scalar case, failure to do so simply tells us when the validity of the one-loop effective action in Eq.~\eqref{eq:scalar-qed-local-action} breaks down, which is expected when the mass of the complex scalar in Hubble units is small. This is shown in Fig.~\ref{fig:scalar_qed_bounds}.

\section{Conclusions}

The validity of the effective field theory framework is based on a separation of scales. When the underlying UV theory is local, decoupling guarantees that low-energy physics is largely independent of high-energy physics, and the residual dependence can be captured by local operators, which may be treated perturbatively in an expansion in $\Lambda^{-1}$. In a field theory on Minkowski spacetime, conservation of energy prevents the production of heavy states below threshold. At energies well below the threshold $\Lambda$, their effects can be captured by local operators in the EFT suppressed by powers of the same scale. This leads to the classic organisation of the action for an effective field theory summarised by \eqref{eq:derexpan}. In broad terms, this situation extends to stationary spacetimes with a globally timelike Killing vector and a suitable mass gap. However, as we have argued, things change substantially in dS space or, equivalently, on the sphere. How we understand this change depends on whether we work with the Lorentzian or Euclidean theory, but the result is the same. In the Lorentzian picture, the absence of a globally timelike Killing vector allows particle production processes that are forbidden in Minkowski spacetime. The effect of this is that integrating out heavy states can lead to discontinuities in propagators and higher-point correlation functions, which extend down to the Hubble scale, albeit with exponentially small weights there. The same phenomenon is seen in the Euclidean theory, where it can be viewed as arising from finite-volume effects.

The key point is that, in the examples considered here, the derivative expansion of the Wilsonian effective action at quadratic order has a radius of convergence set by the Hubble scale $H$, whereas in Minkowski spacetime it is set by the cutoff $\Lambda$. At a pragmatic
level, since these particle production or finite-volume effects are exponentially suppressed in $\Lambda/H$, they do not completely destroy our ability to use EFT in dS. For simplicity, let us assume that the UV theory is characterised by a single dimensionless coupling $g_*$ at the scale $\Lambda$. For a Euclidean theory on $S^{d+1}$, we then conjecture the following modification of the usual naive dimensional analysis~\cite{Gavela:2016NDA,Burgess:2007pt,Giudice:2007fh},
\begin{align}
\label{eq:sphereNDA}
S_{\rm EFT}&\sim
\int_{S^{d+1}}\!\!\!{\rm d}^{d+1} x\,\sqrt{g}\,
\frac{\Lambda^{d+1}}{g_*^2}\\ \nn
&\qquad \times\sum_{n,p}
\bigg[
d_{n,p}
\left(\frac{\nabla}{\Lambda}\right)^p+
\sum_{w=1}^{\infty}\widetilde d_{n,p,w}
e^{-\frac{w \pi\Lambda}{H}
{\cal F}\left(\frac{\phi}{\Lambda^{(d-1)/2}}\right)}
\left(\frac{2\nabla}{dH}\right)^p
\bigg]
\left(\frac{(4\pi)^{(d+1)/4}\phi}{\Lambda^{(d-1)/2}}\right)^n
\,.
\end{align}
where, restoring $\hbar$ to make the loop counting explicit,
\begin{eqnarray}
 && d_{n,p}=\sum_{L=0}^\infty \sum_{k=0}^\infty
 \left(\frac{\hbar g_*^2}{(4\pi)^{(d+1)/2}}\right)^{L} \left( \frac{H^2}{\Lambda^2}\right)^k d_{n,p,k}^{(L)}\,, \\
 && 
 \widetilde d_{n,p,w}
=\sum_{L=1}^{\infty} \left(\frac{\hbar g_*^2}{(4\pi)^{(d+1)/2}}\right)^L \left(\frac{\Lambda}{H}\right)^{\alpha_{n,p,w}^{(L)}}
\sum_{k=0}^{\infty} \left(\frac{H}{\Lambda}\right)^k \widetilde d_{n,p,k,w}^{(L)}
\,.
\end{eqnarray}
Here $w$ labels the different exponentially suppressed sectors, corresponding in the worldline description to the number of traversals of the closed geodesic on the sphere. The index $w$ is independent of the loop order $L$. The coefficients $d_{n,p}$ admit both a loop expansion and an
ordinary curvature expansion in $H^2/\Lambda^2$. The exponentially suppressed sectors first arise at loop level in the examples considered here. Fluctuations around the corresponding non-trivial saddles may generate expansions in powers of $H/\Lambda$, together with additional algebraic prefactors parametrised by $\alpha_{n,p,w}^{(L)}$ which are assumed to be bounded.
We take the non-vanishing coefficients $d_{n,p,k}^{(L)}$ and $\widetilde d_{n,p,k,w}^{(L)}$ to be of order unity at fixed loop order, up to algebraic prefactors.
The dimensionless order unity function ${\cal F}$
\be
{\cal F}\left(\frac{\phi}{\Lambda^{(d-1)/2}}\right)
=1+\sum_{\substack{n,k\geq 0\\ n+k\geq 1}}
f_{n,k}
\left(\frac{(4\pi)^{(d+1)/4}\phi}{\Lambda^{(d-1)/2}}\right)^n
\left(\frac{H^2}{\Lambda^2}\right)^k
\,,
\ee
encodes the fact that the weight of the non-perturbative corrections can be field dependent. For example, integrating out a heavy field $\sigma$ with effective mass $M_{\sigma}^2+ \lambda \phi+\frac{1}{2} \lambda_1 \phi^2$ generates such behaviour.
The above effective action is designed so that at $H=0$ we recover the normalisation of Eq.~\eqref{eq:derexpan2}.

We have seen this counting both in the EFT propagator and, in Section~\ref{sec:quartic-two-loop}, in the coefficients of quartic interactions $\phi^2\Box^k\phi^2$ at both one and two loops. In the two-loop example the exponential suppression primarily enters only once $w=1$ with additional suppressed contributions $w=2$, since either of the two bubbles can contribute its exponentially suppressed spectral tail whilst the other contributes its flat space value. Generically, we expect the same effect in more general higher-point functions, which is why the above effective action includes corrections to the primary exponential at all loops. A simple way to see this arise is to replace the interaction $\lambda\phi\sigma^2/2$ by $F(\phi)\sigma^2/2$ in our one-loop UV completion. This then gives precisely the same bubble kernel at quadratic order in $F$, and hence generates operators of the form $\phi^r\Box^k\phi^s$. At large $k$, each additional power of $\Box$ generates an
additional inverse power of $H^2$. Once the field-dependent exponential is factored out, additional powers of the field need not generate such enhancements. In this sense, the reduction of the effective cutoff from $\Lambda$ to $H$ is a property of the derivative expansion and need not be reflected in the field expansion.

We expect a similar reorganisation of the local conservative part of the Schwinger--Keldysh effective action in the Lorentzian theory. Indeed, in the Bunch--Davies vacuum, the different contour orderings are obtained by analytic continuation of the same Euclidean correlation functions, as for example made explicit in the two-point function in \eqref{eq:Jtonu} where the same spectral density whose inverse moments determine the Wilson coefficients also determines the Wightman function and time ordered correlation function. This guarantees that in the Bunch-Davies vacuum the conservative parts of the SK effective action admit the same power counting. 

However, we need not assume that the interactions coupling the two branches, \ie, the influence functional, admit a local derivative expansion. Indeed, even in Minkowski spacetime the corresponding kernels can vanish identically below the particle production threshold while remaining non-zero above it.

In the above EFT expansion, the terms proportional to $\widetilde d_{n,p}$ encode the fundamentally non-perturbative corrections which control the higher orders in the derivative expansion. The essential point is that the leading exponential suppression $e^{-\pi\Lambda/H}$ enters only once, whereas the relative enhancement $2\Lambda/(dH)$ accumulates with each derivative. Here
\begin{equation}
N_*\simeq\frac{\pi\Lambda}{2H\ln(2\Lambda/dH)}\nn
\end{equation}
sets the order $p\simeq 2N_*$ at which the $\widetilde d_{n,p}$ terms begin to dominate over the $d_{n,p}$ terms, to leading order in $H/\Lambda$ at fixed $g_*$. Thus, even at weak coupling the spectral tail can dominate the higher orders in the derivative expansion.
\textbf{}

Up to a logarithmic factor, this order $N_*$ is comparable to the optimal truncation order of the asymptotic expansions for correlation functions obtained at tree level at fixed generic kinematics in the examples considered in \cite{DuasoPueyo:2025lmq,Li:2026xhw,Dorigoni:2026mbh}. However, in those examples, the local effective action itself still respects the usual counting \eqref{eq:derexpan}, with the factorial enhancement arising when computing correlation functions on the boundary. In our case, the modification to the usual power counting arises already at the level of the Wilsonian effective action.

In Section~\ref{sec:heat_kernel} we performed explicit calculations of the one-loop contributions to the Wilsonian effective action using the powerful background field heat kernel methods of Schwinger and DeWitt. In the resulting worldline representation of the one-loop effective action, the expansion around the trivial saddle generates the usual local derivative and curvature expansions. The resulting operators are the ones that can be obtained from perturbative computations around Minkowski including graviton scattering. For $M_{\sigma} \gg H$, we find excellent agreement between the first 4 Wilson coefficients computed this way and the exact one-loop answer.

The new feature of dS, or more precisely the sphere, is the existence of additional saddles that correspond to particles traversing closed geodesics on the sphere. Since the shortest such geodesic has length $2\pi/H$, this leads to exponentially suppressed contributions $e^{-2\pi M_{\sigma}/H} = e^{-\pi \Lambda/H}$. The implication is that the heat kernel in real space is itself given by a trans-series. Exactly these exponentially suppressed contributions justify the modified EFT counting with $w \neq 0$ proposed in \eqref{eq:sphereNDA}. One of the non-trivial aspects of the trans-series is that contributions which are invisible at any finite order in the curvature expansion can nevertheless determine the convergence of the derivative expansion itself. Furthermore as we have already emphasized, in general the exponential controlling the trans-series can be field dependent.

The implication of the EFT counting \eqref{eq:sphereNDA}, is that there is a fundamental limit on the usefulness of EFT in dS. For observables probing scales above the radius of convergence of the derivative expansion, but below the cutoff $\Lambda$, the accuracy attainable using the local EFT is generically limited by the order $p\sim2N_*$. Once the $\widetilde d_{n,p}$ terms come to dominate, the scale suppressing successive derivatives descends to the Hubble scale, which is of little use for these observables. In this situation, to do better we would need to know more about the non-local form of the effective action, which in turn requires additional information about the UV theory.

These fundamental limits on locality also restrict our ability to generalise the familiar positivity bounds that arise in Minkowski spacetime to dS. Those positivity bounds we derive in Section~\ref{sec:bounds} that depend on the mass gap, such as \eqref{eq:pbounds}, are equivalent to those of Minkowski with the cutoff $\Lambda$ lowered to a scale of order $H$, which means they become increasingly weaker at higher orders. However, because of the exponential suppression of the discontinuities below $\Lambda$, provided that we restrict ourselves to low-order coefficients in the EFT expansion with $p\ll 2N_*$, we can in effect continue to use, as an approximation, the bounds derived in Minkowski~\cite{Lee:2025kgs}. As shown in Section~\ref{section:curvaturecorrection} (for vector theories), these bounds receive calculable curvature corrections in powers of $H^2/\Lambda^2$ depending on the choice of operator basis.\\

\noindent\textbf{Acknowledgements:} We thank Lorenzo Di Pietro, Scott Melville, Borna Salehian, Kamran Salehi Vaziri and Denis Werth for stimulating discussions. 
The authors acknowledge the use of Anthropic's Claude and OpenAI's ChatGPT for useful general information (such as literature search), final proofreading of the manuscript, and assistance with mathematical and technical aspects of this work, including symbolic manipulations, formulae, Mathematica code, figures (and TikZ code), cross-checks (including on the existence of CDD poles) and typesetting equations. We used Writefull and Grammarly to correct grammar and make minor phrasing adjustments. 
The work of AJT and CdR is supported by the STFC Consolidated Grant ST/X000575/1 and STFC Consolidated Award UKRI4230: Abdus Salam Centre for Theoretical Physics at Imperial College London. 
CdR was also supported by Simons Investigator awards 690508 and is currently supported by the Simons award SFI-MPS-SIP-00017355.
The work of SJ in the Abdus Salam Centre at Imperial has been supported
by the STFC Consolidated Grant ST/X000575/1 and a
Simons Investigator Award 690508. During the final stages of this work, SJ has been supported at the University of Edinburgh by the European Research Council (ERC) under the European Union’s Horizon Europe research and innovation program grant agreement 101163627 (ERC Starting Grant ``AmpBoot''). MCG was supported by the Imperial College Research Fellowship and the
STFC funded Particle Physics Theory Consolidated Grant ST/C004240/1 during the completion of this work.

\appendix
\section{Spherical harmonics in $d+1$ dimensions} \label{ap:spherical_harmonics}
In this appendix, we review the basic properties of scalar and spin-1 spherical harmonics on the Euclidean $(d+1)$-sphere. We will also expand the two-point functions of free scalar and vector fields using these bases. See \eg \cite{Chakraborty:2023qbp, Hui:2020xxx, Marolf:2010zp} for more details. 
\subsection{Scalar spherical harmonics} 
Let us think of the Laplacian operator on the sphere as a linear map acting on the Hilbert space of square-integrable scalar functions $\phi(X)$. This operator is Hermitian with respect to the following positive-definite inner product, 
\begin{align}
    (\phi_1,\phi_2)\equiv H^{d+1}\int \mathrm{d}^{d+1}x\,\sqrt{g(x)}\phi_1^*(x)\phi_2(x)\,
\end{align}
and its eigenvectors can be expressed in terms of the spherical harmonics ${\cal Y}_{J,\textbf{M}}(x)\equiv|J,\textbf{M}\rangle$, \ie, 
\begin{align}
    \Box\,{\cal Y}_{J,\textbf{M}}=-J(J+d)H^2\,{\cal Y}_{J,\textbf{M}}\,,
\end{align}
in which $J$ is the total angular momentum, and $\textbf{M}=(M_1,M_2,\dots\,,M_{d})$ is an array of integers satisfying (see \eg \cite{Taniguchi1978SpectraAE,Higuchi:1986wu}) 
\begin{align}
    |M_{1}|\leq M_2\leq M_3\dots \leq M_{d-1}\leq M_{d}\leq J\,.
\end{align}
We will not use the explicit form of the spherical harmonics, but it's useful to know their inner products
\begin{align}
    \langle J,\textbf{M}|J',\textbf{M}'\rangle=\delta_{JJ'}\delta_{\textbf{M}\textbf{M}'}\,,
\end{align}
as well as their completeness relation
\begin{align}
\sum_{J,\textbf{M}}|J,\textbf{M}\rangle\langle J,\textbf{M}|=\mathbb{1}\,,
\end{align}
from which we get that
\begin{align}
    \int \mathrm{d}^{d+1}x\sqrt{g}\,{\cal Y}^*_{J,\textbf{M}}(x){\cal Y}_{J',\textbf{M}'}(x)=H^{-d-1}\delta_{JJ'}\delta_{\textbf{M}\textbf{M}'}\,,\quad \sum_{J,\textbf{M}}{\cal Y}^*_{J,\textbf{M}}(x){\cal Y}_{J,\textbf{M}}(y)=\dfrac{H^{-d-1}\delta^{d+1}(x-y)}{\sqrt{g(x)}}\,,\nn
\end{align}
\\

\noindent\textbf{Free scalar field two-point.} The two-point of a free massive scalar field of mass $m$ on the sphere satisfies the following partial differential equation (PDE): 
\begin{align}
        (-\Box_x+m_\phi^2)\langle \phi(x)\phi(y)\rangle=\dfrac{\delta^{d+1}(x-y)}{\sqrt{g(x)}}\,,
\end{align}
which can be solved using the spherical harmonic basis to yield: 
\begin{align}
    \langle \phi(x)\phi(y)\rangle=H^{d+1}\sum_{J,\textbf{M}}\dfrac{1}{J(J+d)H^2+m_\phi^2}{\cal Y}^*_{J,\textbf{M}}(x){\cal Y}_{J,\textbf{M}}(y)\,.
\end{align}
The coefficients in the above expansion do not depend on the magnetic number $\textbf{M}$ due to $SO(d+2)$ symmetry. Hence, the RHS can be further simplified using the identity
\begin{align}
    \sum_{\textbf{M}}{\cal Y}^*_{J,\textbf{M}}(x){\cal Y}_{J,\textbf{M}}(y)=\alpha_d\,(2J+d)C_J^{d/2}(\xi)\,, \label{eq:addition_th}
\end{align}
where $C_J^{d/2}(\xi)$ are the Gegenbauer polynomials in $d$ dimensions: 
\begin{align}
   C^{d/2}_J(\xi)=\dfrac{\Gamma(J+d)}{\Gamma(d)\Gamma(J+1)}\,{}_2F_1\left[-J,J+d,\frac{d+1}{2}\Big|\frac{1-\xi}{2}\right]\,,
\end{align}
$\xi$ is the dS invariant distance in Eq.~\eqref{eq:ds_inv_dist}, and 
\begin{align}
     \alpha_{d}=\dfrac{\Gamma(\frac{d}{2})}{4\,\pi^{\frac{d}{2}+1}}\,.
\end{align}
As a result
\begin{align}
    \langle \phi(x)\phi(y)\rangle=H^{d+1}\sum_{J}\dfrac{\alpha_d\,(2J+d)}{J(J+d)H^2+m_\phi^2}C_J^{d/2}(\xi)\,.
\end{align}
\\

\noindent\textbf{Convolution product of biscalars.}
Consider any two $SO(d+2)$-invariant biscalars on the sphere, \ie,
\begin{align}
    F_1(x,y)=\sum_J \alpha_d (2J+d)\,[F_1]_J\,C_J^{d/2}(\xi)\,,\qquad F_2(x,y)=\sum_J \alpha_d (2J+d)[F_2]_J\,C_{J}^{d/2}(\xi)\, .
\end{align}
From the properties of the Gegenbauer polynomials, it follows that the convolution product $F\star G$ satisfies: 
\begin{align}
    (F_1\star F_2)(x,y)&\equiv \int \mathrm{d}^{d+1}z\,\sqrt{g(z)} F_1(x,z)F_2(z,y)\\ \nn
    &=H^{-d-1}\sum_J\,\alpha_d (2J+d)\,[F_1]_J\,[F_2]_J\,C_J^{d/2}(\xi)\,.
\end{align}
This multiplication law follows from expanding the Gegenbauer polynomial as in Eq.~\eqref{eq:addition_th} in terms of spherical harmonics and using the orthonormality of the latter basis. 

\subsection{Vector spherical harmonics}
Similarly to scalars, vector fields on the sphere form a Hilbert space with the positive definite inner product 
\begin{align}
    (A,B)\equiv H^{d+1}\int \mathrm{d}^{d+1}x\,\sqrt{g(x)}g_{\mu\nu}(x)\,(A^\mu(x))^*\,B^\nu(x)\,.
\end{align}
Furthermore, the Laplacian operator acting on vector fields is Hermitian with respect to the above inner product. By decomposing each vector as 
\begin{align}
    A^\mu=\partial^\mu \phi+A^\mu_T\,,\qquad \text{with}\quad \nabla_\mu A^\mu_T=0\,,
\end{align}
the Hilbert space splits into two orthogonal subspaces corresponding to purely longitudinal and transverse vectors. The eigenvectors of the $\Box$ operator in the longitudinal subspace are simply the derivatives of the spherical harmonics, for which we have
\begin{align}
    \Box\,\partial^\mu {\cal Y}_{J,\textbf{M}}=\left(-J(J+d)+d\right)H^2\,\partial^\mu {\cal Y}_{J,\textbf{M}}\,.
\end{align}
Multiplying these with an appropriate normalisation constant, we define a set of orthonormal longitudinal states
\begin{align}
    |J,\textbf{M}\rangle_L\equiv \dfrac{1}{\sqrt{J(J+d)H^{2}}}\partial^\mu {\cal Y}_{J,\textbf{M}}\,,
\end{align}
such that ${}_L\langle J,\textbf{M}|J',\textbf{M}'\rangle_L=\delta_{JJ'}\delta_{\textbf{M}\textbf{M}'}$. The subspace containing transverse vector fields, on the other hand, is furnished by an independent set of spin-1 spherical harmonics (see \eg \cite{Taniguchi1978SpectraAE, Higuchi:1986wu}) 
\begin{align}
    |J,\textbf{K}\rangle_T\equiv {\cal Y}^\mu_{J,\textbf{K}}(x)
\end{align}
which satisfy
\begin{align}
    \Box\,{\cal Y}^\mu_{J,\textbf{K}}=-(J(J+d)-1)H^2{\cal Y}^\mu_{J,\textbf{K}}\,,
\end{align}
and form an orthonormal basis, \ie, ${}_T\langle J',\textbf{K}'|J,\textbf{K}\rangle_T=\delta_{JJ'}\delta_{\textbf{K}\textbf{K}'}$. At fixed total angular momentum $J$, the multiplicities of the scalar and spin-1 spherical harmonics are different, see \cite{Chodos:1983zi}. 
The completeness of the combined longitudinal and transverse bases, namely 
\begin{align}
    \sum_{J,\textbf{K}} |J,\textbf{K}\rangle_T\,\,{}_T\langle J,\textbf{K}|+\sum_{J,\textbf{M}} |J,\textbf{M}\rangle_L\,\,{}_L\langle J,\textbf{M}|=\mathbb{1}\,,
\end{align}
implies that 
\begin{align}
    \sum_{J,\textbf{M}}\dfrac{1}{J(J+d){H^{2}}}\partial^\mu {\cal Y}^*_{J,\textbf{M}}(x)\,\partial^\nu\,{\cal Y}_{J,\textbf{M}}(y)+\sum_{J,\textbf{K}}[{\cal Y}^\mu_{J,\textbf{K}}(x)]^*\,{\cal Y}^\nu_{J,\textbf{K}}(y)={H^{-d-1}}g^{\mu\nu}\dfrac{\delta^{d+1}(x-y)}{\sqrt{g(x)}}\, , 
\end{align}
where the $J$ sums start from $J=1$.
\\

\noindent\textbf{Free Proca field two-point function.} We now consider a Proca field, $A^\mu$, on the sphere with the action
\begin{align}
    S_\text{Proca}=\int \d^{d+1}x\,\sqrt{g(x)}\left[\dfrac{1}{4}F_{\mu\nu}F^{\mu\nu}+\dfrac{1}{2}m_A^2\,A_\mu\,A^\mu\right]\,.
\end{align}
The corresponding two-point function
\begin{align}
    \langle A^\mu(x)A^\nu(y)\rangle=G^{\mu\nu}(x,y)\,,
\end{align}
satisfies the following second-order inhomogeneous linear PDE,
\begin{align}
    \left[g_{\mu\alpha}(-\Box+m_A^2)+\nabla_\mu \nabla_\alpha\right]G^{\mu\nu}(x,y)=\delta^\nu_\alpha\,\dfrac{\delta^{d+1}(x-y)}{\sqrt{g(x)}}\,,
\end{align}
where $m_A$ is the Proca field's mass and derivatives are taken with respect to the propagator's first argument $x$. The solution to the equation of motion in the angular momentum space is given by 
\begin{align}
    G^{\mu\nu}(x,y) &={H^{d-1}}\sum_{J,\textbf{M}}\dfrac{1}{J(J+d)}\dfrac{1}{m_A^2}\partial^\mu {\cal Y}^*_{J,\textbf{M}}(x)\,\partial^\nu {\cal Y}_{J,\textbf{M}}(y)\\ \nn
    &+{H^{d+1}}\sum_{J,\textbf{K}}\dfrac{1}{J(J+d)H^2+(d-1)H^2+m_A^2}\,({\cal Y}^\mu_{J,\textbf{K}}(x))^*\,{\cal Y}^\nu_{J,\textbf{K}}(y)\,.
\end{align}
which was previously computed in \cite{Allen:1985wd}.\\

\noindent\textbf{Convolution product of bivectors.} Similarly to biscalars, the convolution of two bivectors $F_1^{\mu\nu}(x,y)$ and $F_2^{\mu\nu}(x,y)$ defined by
\begin{align}
    (F_1\star F_2)^{\mu\nu}(x,y)\equiv \int \mathrm{d}^{d+1}z\,\sqrt{g(z)}\,g_{\alpha\beta}(z)\,F_1^{\mu\alpha}(x,z)F_2^{\beta\nu}(z,y)
\end{align}
operates as simple multiplication in the angular momentum space. Specifically, setting
\begin{align}
\nn
    F_{1,2}^{\mu\nu}(x,y) &=\sum_{J,\textbf{M}}\dfrac{1}{J(J+d)H^2}[F_{1,2}^{\|}]_J\,\partial^\mu {\cal Y}^*_{J,\textbf{M}}(x)\,\partial^\nu {\cal Y}_{J,\textbf{M}}(y)\\ 
    &+\sum_{J,\textbf{K}}[F_{1,2}^{\perp}]_J\,[{\cal Y}^\mu_{J,\textbf{K}}(x)]^*\,{\cal Y}^\nu_{J,\textbf{K}}(y)\,,
\end{align}
it follows that 
\begin{align}
    [(F_1\star F_2)^{\|}]_J=H^{-d-1}[F_1^{\|}]_J\times [F_2^{\|}]_J\,,\qquad [(F_1\star F_2)^{\perp}]_J=H^{-d-1} [F_1^{\perp}]_J\times [F_2^{\perp}]_J\,,
\end{align}
where $\|$ and $\perp$ stand for the longitudinal and transverse components, respectively. 
\section{Analytic expressions for Wilson coefficients} \label{ap:wilson_coef}
In this appendix, we provide analytic formulae for certain components of the Wilson coefficients corresponding to the scalar UV completion considered in Section \ref{sec:oneloop_uv}. As discussed there, the Wilson coefficients can be obtained by summing over contributions from the poles of the partial wave coefficients $[G_{\sigma^2}]_J$ in angular momentum space; see Eq.~\eqref{eq:ck_sum}. \\

\noindent\textbf{The scalar one-loop example.} In the scalar one-loop theory $\phi\sigma^2$, we already presented the formulae describing contributions from the upper and lower pole-towers to the second and fourth derivative terms in the EFT---see equations \eqref{eq:c1_exact} and \eqref{eq:c2_exact}. Here we start by completing the information needed to evaluate $c_{1,2}$ by specifying the non-perturbative components $c_{1,2}^{\text{non-pert.}}$, which originate from the middle pole-tower in the complex plane of $J$:  
\begin{align}
    c_1^{\text{non-pert.}}&=-\frac{\lambda^2H^{d-5}\,2^{-d-2} \pi ^{\frac{1}{2}-\frac{d}{2}} \sin (\pi  d) \text{csch}(\pi  \mu )}{d^3 \mu  (\cos (\pi  d)-\cosh (2 \pi  \mu ))}\,   \Gamma\left[\bgm
\frac12-\frac d2\\
1-\frac d2-i\mu,\,
1-\frac d2+i\mu
\edm\right]\\ \nn
&  \times {}_6F_5\left[\bgm \frac{1}{2},\frac{d}{2},\frac{d}{2},\frac{d}{2},\frac{d}{2}-i \mu ,\frac{d}{2}+i \mu\\
\frac{d}{2}+\frac{1}{2},\frac{d}{2}+1,\frac{d}{2}+1,1-i \mu ,1+i \mu \edm;1\right]\,,\\ \nn
c_2^{\text{non-pert.}}&=-\frac{\lambda^2H^{d-7}\,2^{-2 (d+4)} \pi ^{2-\frac{d}{2}} \sin (\pi  d)  \text{csch}^2(\pi  \mu ) \left(128 F_1(\mu)+d^3 \left(d^2+4 \mu
   ^2\right)F_2(\mu) \right)}{d^5 (\cos (\pi  d)-\cosh (2 \pi  \mu ))}\\ \nn
   &\times \Gamma\left[\bgm
\frac12-\frac d2,\,
\frac d2+1,\,
\frac d2+1,\,
d+1\\
1-\frac d2-i\mu,\,
1-\frac d2+i\mu
\edm\right]\,.
\end{align}
Within the last line, the mass-dependent functions $F_{1,2}$ are defined as  
\begin{align}
   F_1 &={}_7\tilde{F}_6\left[\bgm \frac{1}{2},\frac{d}{2},\frac{d}{2},\frac{d}{2},\frac{d}{2},\frac{d}{2}-i\mu,\frac{d}{2}+i\mu\\
        \frac{d}{2}+\frac12,\frac{d}{2}+1,\frac{d}{2}+1,\frac{d}{2}+1,1-i \mu ,1+i \mu\edm;1\right]\,,\\ \nn
    F_2 &={}_7\tilde{F}_6 \left[\bgm \frac{3}{2},\frac{d}{2}+1,\frac{d}{2}+1,\frac{d}{2}+1,\frac{d}{2}+1,1+\frac{d}{2}-i\mu,1+\frac{d}{2}+i \mu\\
        \frac{d}{2}+\frac32,\frac{d}{2}+2,\frac{d}{2}+2,\frac{d}{2}+2,2-i \mu ,2+i \mu
   \edm;1\right]\,.
\end{align}
Next, we calculate the coefficients of the six-derivative term: 
\begin{align}
\label{eq:c3_exact}
    c_3 &=-\frac{\lambda^2H^{d-9}\,\pi ^{-\frac{d}{2}-\frac{1}{2}} 2^{-1-d-2 i \mu} \cot \left(\frac{1}{2} \pi  (d+2 i
   \mu )\right)}{2\,  d^5 (d+2 i \mu +2)^5 }\,\Gamma\left[\bgm
-1-i\mu,\,
-i\mu,\,
-\frac12-\frac d2-i\mu\\
-1-\frac d2-i\mu,\,
-\frac d2-2i\mu
\edm\right]\\ \nn
   &\times \Big[\frac{2 (1+i \mu ) (d+2 i \mu +1) \left(5 d^2+12 i \d \mu -8 \mu ^2\right) (d+2 i \mu +2)^4}{(d+2 i \mu )^5 (d+4 i \mu )}G_1(\mu)\\ \nn
   &\quad \,\,+d
   (3 d+4 i \mu )G_2(\mu)  +2 d\,G_3(\mu)\Big]+(\mu\to -\mu)+c_3^{\text{non-per.}}\,.
\end{align}
where
\begin{align}
    G_1 &={}_8F_7\left[\scriptsize\bgm \frac{d}{2},\frac{1}{2}+i \mu ,\frac{d}{2}+i \mu ,\frac{d}{2}+i \mu ,\frac{d}{2}+i \mu
   ,\frac{d}{2}+i \mu ,\frac{d}{2}+i \mu ,\frac{d}{2}+2 i \mu \\
        1+i \mu ,\frac{1}{2}+\frac{d}{2}+i \mu
   ,1+\frac{d}{2}+i \mu,1+\frac{d}{2}+i \mu,1+\frac{d}{2}+i \mu,1+\frac{d}{2}+i \mu,1+2 i \mu\edm;1\right]\,,\\ \nn
    G_2 &= {}_8F_7\left[\scriptsize\bgm \frac{d}{2}+1,\frac{3}{2}+i \mu ,\frac{d}{2}+i \mu +1,\frac{d}{2}+i \mu +1,\frac{d}{2}+i \mu +1,\frac{d}{2}+i \mu
   +1,\frac{d}{2}+i \mu +1,\frac{d}{2}+2 i \mu +1\\
        2+i \mu ,\frac{3}{2}+\frac{d}{2}+i \mu,2+\frac{d}{2}+i \mu ,2+\frac{d}{2}+i \mu,2+\frac{d}{2}+i \mu,2+\frac{d}{2}+i \mu,2+2 i \mu\edm;1\right]\,,\\ \nn
   G_3 &=\, {}_9F_8\left[\scriptsize\bgm 2,1+\frac{d}{2},\frac{3}{2}+i \mu ,1+\frac{d}{2}+i \mu,1+\frac{d}{2}+i \mu,1+\frac{d}{2}+i \mu,1+\frac{d}{2}+i \mu,1+\frac{d}{2}+i \mu,1+\frac{d}{2}+2 i \mu
   \\
  1,2+i \mu ,\frac{3}{2}+\frac{d}{2}+i \mu,2+\frac{d}{2}+i \mu,2+\frac{d}{2}+i \mu,2+\frac{d}{2}+i \mu,2+\frac{d}{2}+i \mu,2+2 i \mu \edm;1\right]\,,
\end{align}
and the purely non-perturbative component of $c_3$ reads 
\begin{align}
    c_3^{\text{non-pert.}}&=\frac{\lambda^2H^{d-9}\,2^{-2 (d+7)} (d+1) \pi ^{2-\frac{d}{2}} \sin (\pi  d) \text{csch}^2(\pi  \mu
   )}{d^7 (\cos (\pi  d)-\cosh (2 \pi  \mu ))}\,\Gamma\left[\bgm
-\frac d2-\frac12,\,
\frac d2+1,\,
\frac d2+1,\,
\frac d2+1,\,
d+1\\
-\frac d2-i\mu,\,
-\frac d2+i\mu
\edm\right]\\ \nn
   & \times \left[\frac{40960 H_1(\mu)}{d^2+4 \mu ^2}+128 d^3 (3 d+2) H_2(\mu)+3 d^3 (d+2)^5 \left((d+2)^2+4 \mu ^2\right)H_3(\mu) \right]\,,
\end{align}
in which 
\begin{align}
    H_1 &=\, {}_8\tilde{F}_7\left[\scriptsize\bgm \frac{1}{2},\frac{d}{2},\frac{d}{2},\frac{d}{2},\frac{d}{2},\frac{d}{2},\frac{d}{2}-i \mu,\frac{d}{2}+i \mu\\
        \frac{d}{2}+\frac12,\frac{d}{2}+1,\frac{d}{2}+1,\frac{d}{2}+1,\frac{d}{2}+1,1-i
   \mu ,1+i \mu \edm;1\right]\,,\\ \nn
   H_2 &=\,
   {}_8\tilde{F}_7\left[\scriptsize\bgm \frac{3}{2},\frac{d}{2}+1,\frac{d}{2}+1,\frac{d}{2}+1,\frac{d}{2}+1,\frac{d}{2}+1,1+\frac{d
   }{2}-i\mu,1+\frac{d}{2}+i\mu\\
        \frac{3}{2}+\frac{d}{2}\,,2+\frac{d}{2},2+\frac{d}{2},2+\frac{d}{2},2+\frac{d}{2},2-i \mu ,2+i \mu \edm;1\right]\,,\\ \nn
    H_3 &=
   {}_8\tilde{F}_7
   \left[\scriptsize\bgm \frac{5}{2},\frac{d+4}{2},\frac{d+4}{2},\frac{d+4}{2},\frac{d+4}{2},\frac{d+4}{2},\frac{1
   }{2} (d-2 i \mu +4),\frac{1}{2} (d+2 i \mu
   +4)\\
    \frac{d}{2}+\frac52,\frac{d}{2}+3,\frac{d}{2}+3,\frac{d}{2}+3,\frac{d}{2}+3,3-i \mu ,3+i \mu \edm;1\right]\,.
\end{align}
We now proceed to the coefficient of the eight-derivative term, 
\begin{align}
\label{eq:c4_exact}
    c_4 &=\frac{\lambda^2H^{d-11} \pi ^{-\frac{d}{2}-\frac{1}{2}} 2^{-d-2 i \mu } \cot \left(\frac{1}{2} \pi  (d+2 i \mu )\right)}{2\,d^7 (d+2 i \mu +2)^6
  }\Gamma\left[\bgm
-1-i\mu,\,
-i\mu,\,
-\frac12-\frac d2-i\mu\\
-1-\frac d2-i\mu,\,
-\frac d2-2i\mu
\edm\right]\\ \nn
   &\times \Big[\frac{2 (\mu -i) (1+d+2 i \mu)
   \left(-7 i d^3+28 d^2 \mu +40 i \d \mu ^2-20 \mu ^3\right) (d+2+2 i \mu)^5}{(d+2 i
   \mu )^6 (d+4 i \mu )}P_1 (\mu,d)\\ \nn
   & \qquad +d \left(-7 d^2-20 i \d \mu +15 \mu ^2\right)P_2(\mu,d)-5 d\,(2 d+3 i \mu )P_3 (\mu)-5 d\,P_4(\mu,d)\Big]\,,\\ \nn
   &+(\mu\to -\mu)+c_4^{\text{non-perturbative}}\,,
\end{align}
where
\begin{align}
   P_1&={}_9F_8\left[\scriptsize\bgm \frac{d}{2},\frac{1}{2}+i \mu ,\frac{d}{2}+i \mu ,\frac{d}{2}+i \mu
   ,\frac{d}{2}+i \mu ,\frac{d}{2}+i \mu ,\frac{d}{2}+i \mu ,\frac{d}{2}+i \mu
   ,\frac{d}{2}+2 i \mu\\
        1+i \mu ,\frac{d}{2}+i \mu +\frac{1}{2},\frac{d}{2}+i \mu
   +1,\frac{d}{2}+i \mu +1,\frac{d}{2}+i \mu +1,\frac{d}{2}+i \mu +1,\frac{d}{2}+i \mu
   +1,1+2 i \mu  \edm;1\right]\,,\\ \nn
P_2&=\, _9F_8\left[\scriptsize\bgm \frac{d}{2}+1,\frac{3}{2}+i \mu ,\frac{d}{2}+i \mu +1,\frac{d}{2}+i \mu
   +1,\frac{d}{2}+i \mu +1,\frac{d}{2}+i \mu +1,\frac{d}{2}+i \mu +1,\frac{d}{2}+i \mu
   +1,\frac{d}{2}+2 i \mu +1\\
        2+i \mu ,\frac{d}{2}+i \mu +\frac{3}{2},\frac{d}{2}+i \mu
   +2,\frac{d}{2}+i \mu +2,\frac{d}{2}+i \mu +2,\frac{d}{2}+i \mu +2,\frac{d}{2}+i \mu
   +2,2+2 i \mu \edm;1\right]\,,\\ \nn
   P_3&=\, _{10}F_9\left[\scriptsize\bgm 2,\frac{d}{2}+1,\frac{3}{2}+i \mu ,\frac{d}{2}+i \mu +1,\frac{d}{2}+i
   \mu +1,\frac{d}{2}+i \mu +1,\frac{d}{2}+i \mu +1,\frac{d}{2}+i \mu +1,\frac{d}{2}+i
   \mu +1,\frac{d}{2}+2 i \mu +1\\
        1,2+i \mu ,\frac{d}{2}+i \mu
   +\frac{3}{2},\frac{d}{2}+i \mu +2,\frac{d}{2}+i \mu +2,\frac{d}{2}+i \mu
   +2,\frac{d}{2}+i \mu +2,\frac{d}{2}+i \mu +2,2+2 i \mu \edm;1\right]\,,\\ 
   P_4 &={}_{11}F_{10}\left[\scriptsize\bgm 2,2,\frac{d}{2}+1,\frac{3}{2}+i \mu ,\frac{d}{2}+i \mu
   +1,\frac{d}{2}+i \mu +1,\frac{d}{2}+i \mu +1,\frac{d}{2}+i \mu +1,\frac{d}{2}+i \mu
   +1,\frac{d}{2}+i \mu +1,\frac{d}{2}+2 i \mu +1\\
       1,1,2+i \mu ,\frac{d}{2}+i \mu
   +\frac{3}{2},\frac{d}{2}+i \mu +2,\frac{d}{2}+i \mu +2,\frac{d}{2}+i \mu
   +2,\frac{d}{2}+i \mu +2,\frac{d}{2}+i \mu +2,2+2 i \mu\edm;1\right]\,,\nn
\end{align}
and finally, the non-perturbative part $c_4^{\text{non-pert.}}$ reads 
\begin{align}
    c_4^{\text{non-pert.}}&=\frac{\lambda^2 H^{d-11} 2^{-d-1} \pi ^{\frac{1}{2}-\frac{d}{2}} \sin (\pi  d) 
   \text{csch}(\pi  \mu )}{d^9 \mu  (\cos (\pi  d)-\cosh (2 \pi  \mu ))}\Gamma\left[\bgm
-\frac{d}{2}-\frac12\\
-\frac{d}{2}+i\mu\,,-\frac{d}{2}-i\mu
\edm\right]\\ \nn
& \times \left[\frac{14 (d+1) Q_1}{d^2+4 \mu ^2}+\frac{7 d^5 Q_2+5 d^3 \left(2 d Q_3+Q_4\right)}{(d+2)^5 \left(\mu
   ^2+1\right)}\right]\,,
\end{align}
in which
\begin{align}
    Q_1&=\,
   {}_9F_8 \left[\scriptsize\bgm \frac{1}{2},\frac{d}{2},\frac{d}{2},\frac{d}{2},\frac{d}{2},\frac{d}{2},\frac{d}{2},\frac{d}{2}-
   i \mu ,\frac{d}{2}+i \mu
   \\
     \frac{d}{2}+\frac{1}{2},\frac{d}{2}+1,\frac{d}{2}+1,\frac{d}{2}+1,\frac{d}{2}+1,\frac{d}{2}+1,1-i \mu ,1+i
   \mu \edm;1\right]\,,\\ \nn
   Q_2 &= \,
   _9F_8\left[\scriptsize\bgm \frac{3}{2},\frac{d}{2}+1,\frac{d}{2}+1,\frac{d}{2}+1,\frac{d}{2}+1,\frac{d}{2}+1,\frac{d}{2}+1,
   \frac{d}{2}-i \mu +1,\frac{d}{2}+i \mu
   +1
   \\
     \frac{d}{2}+\frac{3}{2},\frac{d}{2}+2,\frac{d}{2}+2,\frac{d}{2}+2,\frac{d}{2}+2,\frac{d}{2}+2,2-i \mu
   ,2+i \mu \edm;1\right]\,,\\ \nn
   Q_3 &=\,
   {}_{10}F_9\left[\scriptsize\bgm \frac{3}{2},2,\frac{d}{2}+1,\frac{d}{2}+1,\frac{d}{2}+1,\frac{d}{2}+1,\frac{d}{2}+1,\frac{d}{
   2}+1,\frac{d}{2}-i \mu +1,\frac{d}{2}+i \mu
   +1
   \\
     1,\frac{d}{2}+\frac{3}{2},\frac{d}{2}+2,\frac{d}{2}+2,\frac{d}{2}+2,\frac{d}{2}+2,\frac{d}{2}+2,2-i \mu
   ,2+i \mu \edm;1\right]\,,\\ \nn
   Q_4 &= \,
   {}_{11}F_{10}\left[\scriptsize\bgm \frac{3}{2},2,2,\frac{d}{2}+1,\frac{d}{2}+1,\frac{d}{2}+1,\frac{d}{2}+1,\frac{d}{2}+1,
   \frac{d}{2}+1,\frac{d}{2}-i \mu +1,\frac{d}{2}+i \mu
   +1
   \\
     1,1,\frac{d}{2}+\frac{3}{2},\frac{d}{2}+2,\frac{d}{2}+2,\frac{d}{2}+2,\frac{d}{2}+2,\frac{d}{2}+2,2-i
   \mu ,2+i \mu \edm;1\right]\,.
\end{align}
\section{Heat kernel quadratic recursion computation}
\label{ap:quadratic-heat-kernel-recursion}

In this appendix, we describe how to extract the heat kernel coefficients that are quadratic in the background field from the recursion relation \eqref{eq:heat-kernel-recursion-paper}. First, we set up the construction independently of how that background field enters the Laplace-type operator. To make this explicit, introduce a bookkeeping parameter $g$, which labels the coupling strength of the background field,  and regard the operator on the right-hand side of the recursion as
\begin{align}
    {\cal L}(g)f
    &\equiv
    \Delta^{-1/2}P^{-1}
    \left(D^2+E\right)
    \left(\Delta^{1/2}P f\right)
    =\sum_{p\geq0}g^p{\cal L}_p f,
    \nonumber\\
    b_{2j}&=\sum_{n\geq0}g^n b_{2j}^{(n)}.
    \label{eq:general-background-expansion}
\end{align}
The dependence on $g$ may therefore reside in $E$, in the connection contained in $D$, or in the parallel transport $P$. Thus, the degree in $g$ counts the number of background fields appearing in the expression. Equating equal powers of $g$ gives the general degree recursion
\begin{align}
    \left(\sigma^\mu\nabla_\mu+j\right)b_{2j}^{(n)}
    =
    \sum_{p=0}^{n}{\cal L}_p b_{2j-2}^{(n-p)},
    \qquad
    b_0^{(0)}=\mathbbm{1},
    \qquad
    b_0^{(n>0)}=0.
    \label{eq:general-degree-recursion}
\end{align}
Terms whose degree lies outside the range being retained are set to zero. In particular, the quadratic part of the one-loop effective action is obtained from $[b_{2j}^{(2)}]$, and only the sectors $n=0,1,2$ need to be determined.

To solve the recursion relation at a given order, we need to compute derivatives of the lower-order relations. The recursion must be differentiated before taking the coincidence limit, since the operators ${\cal L}_p$ contain derivatives of lower-order coefficients. A convenient way of stating which derivatives are required is the following. Suppose that ${\cal L}_p$ has differential order $s_p$ when acting on a heat-kernel coefficient. A coefficient $b_{2\ell}^{(n)}$ can contribute to a target $[b_{2j_\ast}^{(N)}]$ only if there is a sequence $p_1,\ldots,p_{j_\ast-\ell}$ for which
\begin{align}
    \sum_i p_i=N-n,
    \qquad
    {\cal L}_{p_i}\neq0.
    \label{eq:general-degree-path}
\end{align}
Along such a sequence, derivatives of $b_{2\ell}^{(n)}$ are needed up to rank $\sum_i s_{p_i}$. Thus, we only compute those derivatives that will contribute to the final desired answer. This simultaneously discards cases that cannot reach the desired field degree and derivatives that are not needed to compute the coincidence limits.

\paragraph{Neutral scalar.}
For the $\phi\sigma^2$ model, $P=1$, $D_\mu=\nabla_\mu$, and the light field enters only through $E=-\lambda\phi$. Taking $g=\lambda$, the operator in \eqref{eq:general-background-expansion} has only two pieces,
\begin{align}
    {\cal L}_0 f
    &=\Delta^{-1/2}\nabla^2\left(\Delta^{1/2}f\right),
    &s_0&=2,
    \nonumber\\
    {\cal L}_1 f
    &=-\phi f,
    &s_1&=0.
    \label{eq:neutral-scalar-operator-split}
\end{align}
Consequently,
\begin{align}
    \left(\sigma^\mu\nabla_\mu+j\right)b_{2j}^{(n)}
    =
    {\cal L}_0 b_{2j-2}^{(n)}
    -\phi b_{2j-2}^{(n-1)}.
    \label{eq:neutral-scalar-degree-recursion}
\end{align}
The light fields only appear linearly, and their insertion does not involve any derivatives.  Hence, $b_{2j}^{(n)}=0$ for $n>j$, and coefficient $b_{2\ell}^{(n)}$, at recursion level $\ell$ and field degree $n$, is required 
to obtain $[b_{2j_\ast}^{(N)}]$ only if  $0\leq n\leq N$ and there are enough remaining recursion steps to reach degree $N$,
\begin{align}
    j_\ast-\ell\ge N-n .
    \label{eq:degree-needed-terms-paper}
\end{align}
All other contributions either have too many powers of $\phi$, or cannot acquire enough insertions of $\phi$ before reaching $b_{2j_\ast}^{(N)}$, and therefore do not contribute. Similarly, for the same target coefficient $b_{2j_\ast}^{(N)}$, one only needs derivatives of $b_{2\ell}^{(n)}$ up to rank
\begin{align}
    r_{\max}
    = 2\left[j_\ast-\ell-(N-n)\right] \ .
    \label{eq:general-degree-rank-cutoff}
\end{align}
The formula simply reflects that each same-degree step in the recursion can add two derivatives, while the remaining $N-n$ steps must be reserved for insertions of $\phi$. For the quadratic action we set $N=2$ and retain only $n=0,1,2$. This is the truncation used to obtain the $\lambda^2$ terms quoted in the neutral-scalar calculation above.

\paragraph{Scalar QED.}
For a charged heavy scalar the organization is different. In scalar QED, $E=0$, while the photon background enters through $D_\mu=\mathscr D_\mu$ and the Wilson line $P$. Expanding the right-hand side of \eqref{eq:sphere-recursion-scalar-qed} in powers of the charge therefore gives
\begin{align}
    {\cal L}_0
    &=\nabla^2+2(u^{-1}\nabla^\mu u)\nabla_\mu+u^{-1}\nabla^2u,
    &s_0&=2,
    \nonumber\\
    {\cal L}_1
    &=2{\cal C}^{\mu}\nabla_\mu
      +\nabla_\mu{\cal C}^{\mu},
    &s_1&=1,
    \nonumber\\
    {\cal L}_2
    &={\cal C}_\mu{\cal C}^{\mu},
    &s_2&=0.
    \label{eq:scalar-qed-operator-split}
\end{align}
Meanwhile, the recursion through quadratic order becomes
\begin{align}
    \left(\sigma^\mu\nabla_\mu+j\right)b_{2j}^{(n)}
    =
    {\cal L}_0 b_{2j-2}^{(n)}
    +{\cal L}_1 b_{2j-2}^{(n-1)}
    +{\cal L}_2 b_{2j-2}^{(n-2)},
    \qquad n=0,1,2.
    \label{eq:scalar-qed-degree-recursion}
\end{align}
Unlike the neutral-scalar case, the field degree can be raised by either one or two in a single recursion step, through ${\cal L}_1$ or ${\cal L}_2$, respectively. Hence $b_{2j}^{(n)}=0$ only for $n>2j$. For a target $[b_{2j_\ast}^{(N)}]$, a coefficient at recursion level $\ell$ and field degree $n$ can contribute only if $0\leq n\leq N$ and there are enough remaining steps to raise its degree from $n$ to $N$,
\begin{align}
    j_\ast-\ell\geq\left\lceil\frac{N-n}{2}\right\rceil.
    \label{eq:scalar-qed-degree-cutoff}
\end{align}
Since ${\cal L}_0$, ${\cal L}_1$, and ${\cal L}_2$ have differential orders two, one, and zero, respectively, the largest derivative rank that can occur along an allowed sequence from degree $n$ to degree $N$ is
\begin{align}
    r_{\max}
    =2(j_\ast-\ell)-(N-n) \ .
    \label{eq:scalar-qed-rank-cutoff}
\end{align}
This time, the formula reflects that each recursion step can add at most two derivatives, while every increase in field degree from $n$ to $N$ reduces this maximum by one: ${\cal L}_1$ raises the degree by one and adds at most one derivative, whereas ${\cal L}_2$ raises it by two without adding derivatives.

As in the neutral scalar case, for the quadratic action one sets $N=2$ and retains only $n=0,1,2$. In this case the degree-two sector can already be generated at the first heat-kernel level. Although its undifferentiated coincidence limit vanishes because $[{\cal C}_\mu]=0$, its derivatives can contribute at higher heat-kernel orders.

\section{Reordering of covariant derivatives}
\label{sec:reordering}
\subsection{Changing the basis from $F_{\mu\nu}\Box^{n-1}\,F^{\mu\nu}$ to $A^\mu\,[\hat{{\cal D}}^n]_{\mu\nu}A^\nu$}
Our first goal is to recast the Euler-Heisenberg effective action on the sphere written as
\begin{align}
\label{maxwellbasis}
   S_{\text{EFT}}= \dfrac{1}{4}\int \d^{d+1}x\sqrt{g}\,\,F_{\mu\nu}\,F^{\mu\nu}+\sum_{n=1}\int \d^{d+1}x\sqrt{g}\,\dfrac{\hat{a}_n}{4}\,F_{\mu\nu}\Box^{n-1}\,F^{\mu\nu}\,,
\end{align}
into the canonical form initially adopted in \eqref{eq:Gauge_action_pref}, namely
\begin{align}
\label{originalform}
   S_{\text{EFT}}=  \dfrac{1}{4}\int \d^{d+1}x\sqrt{g}\,\,F_{\mu\nu}\,F^{\mu\nu}-\sum_{n=1}\int \d^{d+1}x\sqrt{g}\,\dfrac{a_n}{2}\,A^\mu\,[\hat{{\cal D}}^n]_{\mu\nu}A^\nu\,\,.
\end{align}
This rearrangement corresponds to a (linear) map between the two sets of Wilson coefficients, $\hat{a}_n$ and $a_n$, which as discussed in Section \ref{section:curvaturecorrection} encapsulates the Hubble corrections to the positivity bounds on $\hat{a}_n$.  
To compare the two bases of operators, it is convenient to first perform an integration by parts on the second term in \eqref{maxwellbasis}, trading the first factor of $F_{\mu\nu}$ for $A_\mu$ and moving the covariant derivative $\nabla_\nu$ behind $\Box^{n-1}\,F^{\mu\nu}$. Equating the result with the canonical form of the action \eqref{originalform} gives us the following identity: 
\begin{align}
\label{identitycov}
    \sum_{n=1}\hat{a}_n\nabla_\nu \Box^{n-1}\,F^{\mu\nu}+\sum_{n=1}a_n [\hat{{\cal D}}^n]^{\mu}_{\,\,\nu}\,A^\nu =0\,,
\end{align}
solving which, order by order in derivatives, yields the desired relation between $\lbrace\hat{a}_n\rbrace$ and $\lbrace a_n\rbrace$.  

The brute-force way to solve \eqref{identitycov} is to successively commute covariant derivatives until every term in the first block becomes a linear combination of terms in the second block. However, it is slightly more elegant to draw on the spherical harmonic expansion of the gauge field to solve this equation. In fact, it suffices to consider transverse configurations only, $\nabla_\mu A^\mu=0$, which can be written in terms of spin-1 spherical harmonics, \ie, 
\begin{align}
    A^\mu(X)=\sum_{J,\textbf{K}} \mathrm{A}_{J,\textbf{K}}\,\,{\cal Y}^\mu_{J,\textbf{K}}(X)\,.
\end{align}
Inserting this decomposition into \eqref{identitycov} and using the  identities
\begin{align}
    \Box\nabla^\mu {\cal Y}_{J,\textbf{K}}^\nu &=\left[-J(J+d)+d+1\right]H^2\,\nabla^\mu {\cal Y}_{J,\textbf{K}}^\nu+2H^2\,\nabla^\nu {\cal Y}_{J,\textbf{K}}^\mu\,,\\ \nn
    {\cal D}^\mu_{\,\,\nu}{\cal Y}^\nu_{J,\textbf{K}}&=-[J(J+d)+d-1]H^2\,{\cal Y}^\mu_{J,\textbf{K}}\,,
\end{align}
we arrive at
\begin{align}
    &-\sum_{n=1} (-1)^n H^{2n}[J(J+d)+(1-d)]^{n-1}\,[J(J+d)+(d-1)]\,\hat{a}_n\,\\ \nn
    &+\sum_{n=1}(-1)^n H^{2n}[J(J+d)+(d-1)]^n\,a_n=0\,.
\end{align}
Since this identity holds for every integer $J$, it follows that $a_n$ can be algebraically solved in terms of the elements $\hat{a}_{m\geq n}$ as
\begin{align}
    a_n=\hat{a}_n+\sum_{k=1}^\infty [2(d-1)]^k\,H^{2k}\,\binom{n+k-1}{n-1}\hat{a}_{n+k}\,.
\end{align}
The same relation applies if the EFT contains a finite number of derivatives ($n\leq N_{\text{max}}$), in which case the upper limit on the RHS must be replaced by $N_{\text{max}}-n$. 
\subsection{Rewriting $S_{\text{EFT}}^{\rm 1-loop}$ in terms of $A^\mu\,[\hat{{\cal D}}^n]_{\mu\nu}A^\nu$}
The one-loop Euler-Heisenberg effective action \eqref{eq:scalar-qed-local-action}, which was calculated using the heat kernel method for scalar QED, is not manifestly organized into the preferred basis of operators $A^\mu\,[\hat{{\cal D}}^n]_{\mu\nu}A^\nu$ in \eqref{eq:Gauge_action_pref}. Here we set out to rewrite this EFT back in the canonical form of \eqref{eq:Gauge_action_pref}.  Up to sixth order in derivatives, as Eq.~\eqref{eq:scalar-qed-local-action} indicates, we only need to deal with the following set of operators: 
\begin{align}
F_{\mu\nu}F^{\mu\nu}&\equiv A_\mu\times \underbrace{2\nabla_\nu\,F^{\mu\nu}}_{\hat{{\cal O}}^\mu_1}\,,\\ \nn
(\nabla_\mu F^{\mu\nu})(\nabla_\rho F_\nu{}^\rho)&\equiv A_\mu\,\underbrace{\left(-\nabla_\nu \nabla^\mu\,\nabla_\rho F^{\nu\rho}+\Box \nabla_\rho F^{\mu\rho}\right)}_{\hat{{\cal O}}^\mu_2}\,,\\ \nn
-(\nabla_\nu F_{\mu\rho})(\nabla^\rho F^{\mu\nu})&\equiv A_\mu\underbrace{\nabla_\nu \Box\,F^{\mu\nu}}_{\hat{{\cal O}}^\mu_3}\,,\\ \nn
F^{\mu\nu}\nabla_\nu\nabla_\rho\Box F_\mu{}^\rho &\equiv A_\mu\,\underbrace{\left(\Box\,\nabla_\rho\,\Box\,F^{\mu\rho}-\,\nabla^\nu\,\nabla^\mu\nabla^\rho\,\Box\,F_{\nu\rho}\right)}_{\hat{{\cal O}}^\mu_4}\,,\\ \nn
-(\nabla_\nu\nabla_\rho\nabla_\sigma F_\mu{}^\sigma)
      (\nabla^\rho F^{\mu\nu})&\equiv A_\mu\,\underbrace{\left(\nabla^\nu\,\nabla_\rho\,\nabla_\nu\,\nabla^\rho\,\nabla_\sigma F^{\mu\sigma}+ \nabla^\nu\nabla_\rho \nabla^\mu \nabla^\rho \nabla^\sigma F_{\nu\sigma}\right)}_{\hat{{\cal O}}^\mu_5}\,,\\ \nn
      (\nabla_\rho\nabla_\sigma F_\nu{}^\sigma)
      (\nabla^\rho\nabla_\mu\,
      F^{\mu\nu})&\equiv A_\mu\,\underbrace{\left(\nabla^\nu \nabla^\mu \Box \nabla^\sigma F_{\nu\sigma}-\Box^2 \nabla_\sigma F^{\mu\sigma}\right)}_{\hat{{\cal O}}^\mu_6}\,,\\ \nn
      (\nabla^\rho\nabla_\mu F^{\mu\nu})
      (\nabla_\sigma\nabla_\nu F_\rho{}^\sigma)&\equiv A_\mu\,\underbrace{\left(\nabla^\nu\nabla^\mu\nabla^\rho \nabla^\sigma \nabla_\nu F_{\rho\sigma}-\Box\nabla^\rho \nabla^\sigma \nabla^\mu F_{\rho\sigma}\right)}_{\hat{{\cal O}}^\mu_7}\,\\ \nn
      (\Box F_{\mu\nu})(\Box F^{\mu\nu})&\equiv A_\mu \times \underbrace{2\nabla_\nu \Box^2 F^{\mu\nu}}_{\hat{{\cal O}}^\mu_8}\,,\\ \nn
      (\nabla_\nu\nabla_\rho F_{\mu\sigma})
      (\nabla^\sigma\nabla^\rho F^{\mu\nu})&\equiv A_\mu\,\underbrace{\left( \nabla_\nu \nabla^\rho \nabla^\sigma \nabla^\nu \nabla_\rho F^{\mu}_{\,\,\,\sigma}-\nabla_\nu\nabla^\rho \nabla_\sigma \nabla^\mu \nabla_\rho F^{\nu\sigma}\right)}_{\hat{{\cal O}}^\mu_{9}}\,,
\end{align}
which are simplified on the RHS by integration by parts and using the Bianchi identity. 

By switching to angular momentum space, it is straightforward to project the above operators onto the following basis
\begin{align}
    \hat{{\cal P}}^\mu_n=[\hat{{{\cal D}}}^n]^{\mu\nu}A_\nu\,. 
\end{align}
This eventually yields: 
\begin{align}
    \hat{{\cal O}}^\mu_1 &=-2\hat{{\cal P}}^\mu_1\,,\\ \nn
    \hat{{\cal O}}^\mu_2 & =-\hat{{\cal P}}^\mu_2\,,\\ \nn
    \hat{{\cal O}}^\mu_3 &=-2(d-1)H^2\,\hat{{\cal P}}^\mu_1-\hat{{\cal P}}^\mu_2\,,\\ \nn
    \hat{{\cal O}}^\mu_4&=-\hat{{\cal P}}^\mu_3-2(d-1)H^2\hat{{\cal P}}^\mu_2\,,\\ \nn
    \hat{{\cal O}}^\mu_5&=-\hat{{\cal P}}^\mu_3-(2d-1)H^2\hat{{\cal P}}^\mu_2,\\ \nn
    \hat{{\cal O}}^\mu_6 &=\hat{{\cal P}}^\mu_3+d H^2\hat{{\cal P}}^\mu_2\,,\qquad \hat{{\cal O}}^\mu_7=H^2\hat{{\cal P}}^\mu_2\,, \\ \nn
    \hat{{\cal O}}^\mu_8 &=-2\hat{{\cal P}}^\mu_3-8(d-1)H^2 \hat{{\cal P}}^\mu_2-8 (d-1)^2 H^4\hat{{\cal P}}^\mu_1\,, \\ \nn
    \hat{{\cal O}}^\mu_9 &= -\hat{{\cal P}}^\mu_{3}+(4-5d)H^2\hat{{\cal P}}^\mu_2-2(2-5d+3 d^2)H^4\hat{{\cal P}}^\mu_1\,.
\end{align}
We have checked in Mathematica that both sides agree up to total derivatives.

\newpage

\bibliographystyle{JHEP}
\bibliography{Refs}
\end{document}